\documentclass[3p,times]{elsarticle}
\journal{Science of Computer Programming}

\usepackage{amsmath}
\usepackage{mathtools}
\usepackage{dashrule}
\usepackage{amssymb}
\usepackage{amsthm}
\usepackage{amsthm}
\usepackage{amssymb}   % for \blacksquare
\usepackage{centernot}
\usepackage{booktabs}

\usepackage{lineno}

\usepackage[figuresright]{rotating}
\usepackage{subcaption}
\theoremstyle{definition}
\newtheorem{examplex}{Example}[section]
\newenvironment{example}
  {\pushQED{\qed}\examplex}
  {\popQED\endexamplex}

\theoremstyle{definition}
\newtheorem{definitionx}{Definition}[section]
\newenvironment{definition}
  {\pushQED{\qed}\definitionx}
  {\popQED\enddefinitionx}

\usepackage{hyperref}
\usepackage{cleveref}          % load after hyperref
\crefname{figure}{Fig.}{Figs.}         % used by \cref
\Crefname{figure}{Figure}{Figures}     % used by \Cref
\crefname{section}{Section}{Sections}
\Crefname{section}{Section}{Sections}
\crefname{examplex}{Example}{Examples}
\Crefname{examplex}{Example}{Examples}
\crefname{definitionx}{Definition}{Definitions}
\Crefname{definitionx}{Definition}{Definitions}

\usepackage{alltt}

\makeatletter
\def\@Itemize[#1]{\def\next{#1}%
  \ifnum \@itemdepth >\thr@@\@toodeep\else
   \advance\@itemdepth\@ne
  \ifx\next\@empty\else\expandafter\def\csname
   labelitem\romannumeral\the\@itemdepth\endcsname{#1}\fi%
  \edef\@itemitem{labelitem\romannumeral\the\@itemdepth}%
  \expandafter\list\csname\@itemitem\endcsname
  {\def\makelabel##1{\hss\llap{##1}}%
   \ifnum \@itemdepth>1 \setlength{\topsep}{\@@sep}%
     \setlength{\itemsep}{0pt plus1pt minus1pt}%
   \else \setlength{\topsep}{\@sep}\setlength{\itemsep}{\@@sep}\fi
   \setlength{\parsep}{0pt plus1pt minus1pt}%
   \setlength{\parskip}{0pt plus1pt minus1pt}}%
 \fi}
\def\enditemize{\par\ifnum \@itemdepth >1\addvspace{\@@sep}\else
  \addvspace{\@sep}\fi \endlist}
\makeatother

\newcommand{\rcvar}{\textup{\texttt{@}}}
\newcommand{\pcvar}{\textup{\texttt{\$}}}
\newcommand{\fvstar}{\textup{\texttt{*}}}
\newcommand{\react}{\mathrel\textup{\texttt{:-}}}
\newcommand{\reactop}{\mathop\textup{\texttt{:-}}}
\newcommand{\commit}{\mathrel\textup{\texttt{|}}}

\newcommand{\zero}{\textbf{0}}
\newcommand{\pc}{\textup{\texttt{,}}}
\newcommand{\equals}{\mathop\textup{\texttt{=}}}
\newcommand{\reduces}{\longrightarrow}

\newcommand{\subst}{\mathop{\mapsto}}
\newcommand{\defeq}{\mathrel{\overset{\scriptscriptstyle\mathrm{def}}{=}}}

\newcommand{\lmem}{\texttt{\char '173}}
\newcommand{\rmem}{\texttt{\char '175}}
\newcommand{\lpar}{\textup{\texttt{(}}}
\newcommand{\rpar}{\textup{\texttt{)}}}
\newcommand{\lbra}{\textup{\texttt{[}}}
\newcommand{\rbra}{\textup{\texttt{]}}}
\newcommand{\mem}[1]{\lmem{#1}\rmem}
\newcommand{\paren}[1]{\lpar{#1}\rpar}
\newcommand{\atom}[2]{#1\paren{#2}}
\newcommand{\bracket}[1]{\lbra{#1}\rbra}
\newcommand{\pcarg}[2]{\pcvar #1\bracket{#2}}
\newcommand{\pcargb}[3]{\pcvar #1\bracket{#2\mathop\textup{\texttt{|}}#3}}

\let\caret=\textasciicircum

\usepackage[dvipsnames]{xcolor}
\newcommand{\blue}[1]{{\color{NavyBlue} #1}}

\usepackage[T1]{fontenc}

\begin{document}

\begin{frontmatter}



% \dochead{}
%% e.g. \dochead{17th International Conference on Dynamical Processes in Excited States of Solids}

\title{Hierarchical Port Hypergraphs:\\[6pt]
Two Decades Toward a Unifying Structure for Declarative Languages}

\author{Kazunori Ueda}
\ead{ueda@waseda.jp}

\address{Waseda University, Tokyo, Japan}

\begin{abstract}
Declarative languages exhibit diverse data and control structures,
ranging from higher-order terms to communicating concurrent
processes. This paper describes our two-decade effort toward
a ``unifying structure'' that allows us to express these diverse
% unifying such
structures through graphs and graph rewriting as a common computational
foundation.

The proposed framework is called 
% result is 
LMNtal (pronounced ``\textit{elemental}''),
a computational model and a concrete language, 
based on graph rewriting,
% graph rewriting language 
designed to integrate
ideas from constraint-based concurrency and Constraint Handling Rules
within a minimal relational setting. Computation is interpreted
uniformly as rewriting over port graphs and port hypergraphs
(where edges are attached to individual ``ports'' of nodes),
% where
and
graphs are represented as terms modulo structural
congruence, which provides a programming-language counterpart of graph
isomorphism. The notion of membranes introduces hierarchy and
locality, enabling rewriting of hierarchical graph structures.

LMNtal offers expressive pattern-matching constructs that have been
used to encode diverse formalisms, including the $\lambda$-calculus, process
calculi, proof nets, and quantum circuit transformations. A full
open-source implementation supports concurrent rewriting, large-scale
parallel model checking, and visualization tools for understanding
the behavior of models and programs with non-determinism and concurrency.
The article is intended both as a tutorial introduction to the
underlying concepts and as a survey of the LMNtal project, its design
rationale, and its outcomes.
\end{abstract}


\end{frontmatter}

% \linenumbers

\section{Introduction}\label{sec:introduction}

Declarative languages take diverse forms with respect to data structures and
control structures.  They encompass a broad range of notions and
paradigms, ranging from higher-order terms with binders 
to concurrent processes with various forms of communication
and interaction.

A natural but challenging question is whether many,
if not all, of these frameworks can be unified within
a simple yet expressive formalism, rather than merely combined
into a larger formalism.  Graphs and graph rewriting
provide a
promising framework, since higher-order terms can be represented
as tree structures augmented with edges encoding binding
structures, while networks of processes can be represented as graphs
whose nodes and edges represent processes and their interconnection, respectively.

This perspective
motivated us to design and implement LMNtal \cite{LMNtal}, 
a graph rewriting language for
modeling and programming.  
LMNtal was conceived as an attempt to unify
constraint-based concurrency (a.k.a. concurrent constraint
programming) \cite{FGCS-SCP}
and Constraint Handling Rules \cite{CHR}, two extensions of
concurrent logic programming, within a simple setting consisting of
\textit{relations} and \textit{zero-assignment logical variables}
that connect relations
(i.e., a setting without function/constant symbols).
This ``degeneration'' naturally allows
computation to be interpreted in terms of graphs
(i.e., networks of relations and logical variables)
and
graph rewriting.  Here, graphs are more accurately described as
\textit{port graphs}
(when each variable connects exactly two ports of graph nodes) or
\textit{port hypergraphs}
(when each variable may connect more than two ports),
to distinguish them from ordinary graphs in graph theory,
where an arbitrary number of edges can be attached directly to nodes.

Programming languages for graphs remain largely
under-explored, presumably because graphs have poor affinity with
standard PL-style inductive definitions.  LMNtal addresses this issue
by allowing graphs to be represented as terms modulo structural congruence,
which serves as a PL counterpart of graph isomorphism.

Another key notion in LMNtal is a \textit{membrane}, which
encloses a subgraph
to represent hierarchy and locality, thereby making LMNtal a language
for rewriting \textit{hierarchical port (hyper)graphs}.

Once the graph structures to be handled are established, the next step is
to design appropriate language constructs for the matching and
rewriting of subgraphs, including their copying and removal.
LMNtal
provides rich constructs for representing graph patterns based on
connectivity (\cref{sec:guard}), 
hierarchy (\cref{sec:cloning}),
graph grammars (\cref{sec:pattern}), and 
quantification (\cref{sec:quantification}) \cite{LOPSTR2024}.

These constructs allow LMNtal to encode diverse formalisms including
the $\lambda$-calculus with strong reduction \cite{RTA2008,Alim-Access},
distributed process calculi \cite{LIX},
proof nets and their reduction \cite{PADL2025},
and quantum circuit transformation \cite{PADL2026}.

% multiset rewriting for reasoning about protocols,

%% Our full-fledged implementation supports both 
%% (i) ordinary (concurrent) execution as a programming language and 
%% (ii) state space construction and LTL model checking as a modeling
%% language, where graph-based states automatically benefit from symmetry
%% reduction to suppress state space explosion.

% \cite{Ueda2014}.

% LMNtal is sometimes called a logic
% programming language because it allows interpretation
% based on intuitionistic linear logic \cite{LMNtal}.

On the practical side, LMNtal comes with a full-fledged,
compiler-based,
open-source implementation \cite{GitHub}, which supports both (i) 
\textit{concurrent execution of rewrite rules} and (ii) 
\textit{graph-based parallel
model checking} that scales up to $10^9$ states.  In addition, the tool
LaViT supports \textit{visualization of graphs} and 
\textit{visualization of state
space of model checking}, which has proven
extremely useful in \textit{understanding} key properties of programs
\cite{AyanoJSSST,ICTAC}. 

The objective of this paper is twofold: One is to review our
two-decade effort and experiences toward the ``unifying structure''
for declarative languages (detailed in \cref{sec:declarativelanguages})
that encompasses both data structures and control structures.
Specifically, we focus on the design and implementation of LMNtal,
which was initially conceived in the context of logic programming and
then acquired an interpretation as a formalism and a language based on 
hierarchical port hypergraph rewriting.
The other is to provide a gentle tutorial-style introduction to LMNtal
with a 
number of examples drawn from diverse fundamental fields, to
demonstrate the spectrum covered by the language and the tool.
% The third is 
In this way, the paper is intended to complement the original
papers of LMNtal \cite{LMNtal,LMNtal-orig}
% (cite TCS and JSSST) 
by shedding new light on the
language definition and the system that arose over many years of
study, most notably the model checking capability.

Additionally, we describe how we have continually run an
academic project of language and system development conducted in close
collaboration with many students.  This collaboration resulted in
a number of publications
that have remained largely unknown internationally because many of them were
published in Japanese.  It now makes sense to cite them, since AI
translation has made them easy to read.

This paper is based on the author's keynote at FLOPS 2026 
\cite{FLOPS2026-keynote},
which is in turn partly based on his ICGT 2024 tutorial 
\cite{ICGT2024-tutorial}
given for the graph transformation community.
This paper also
covers topics not presented in these talks due to time constraints.
%
% Accordingly, the main contribution lies in providing the picture of
% the whole framework by gluing individual (published or unpublished)
% outcomes in theory and practice.

\section{Declarative Languages}\label{sec:declarativelanguages}

Let us first elaborate on the title's phrase ``Unifying Structure for
Declarative Languages.''  We interpret declarative languages as an
umbrella term encompassing a broad spectrum, which includes
higher-order terms at one end and concurrent processes with various
forms of communication and interaction
at the other.  Each of those 
% foundational
frameworks has developed its own computational foundations and research
community.

While this has contributed to a deep understanding of individual
subjects, a research question arises as to whether many---if not
all---of them can be represented within a simple yet
expressive formalism, rather than merely combined into a larger
formalism.
% , when we wish to have an integrated framework of declarative
% formalisms.

Our working hypothesis toward this goal, in retrospect, has been that
graphs and graph rewriting provide a promising framework.  To take a
few examples, higher-order terms can be represented as tree structures
augmented with binding structures, and a reconfigurable network of
communicating processes is exactly a graph consisting of processes (as
nodes) and channels (as edges), where messages communicated through
channels can be represented as an additional class of graph
nodes.
Whereas this working hypothesis itself may look natural, the real research
question is what \textit{language constructs} cover this broad
spectrum in a unified manner.  The goal is not just to have a
computational model based on graphs but to design a concrete language
for modeling and programming with graphs.

\section{LMNtal with Examples}\label{sec:examples}

We now begin a gentle introduction to LMNtal with standard examples.
The name LMNtal (pronounced \textit{elemental}) was
coined as an acronym of
\begin{itemize}
  \item ``\underline{l}ogical'' \underline{l}inks (whose meaning will be described later),
  \item \underline{m}ultisets and \underline{m}embranes,
  \item \underline{n}ested \underline{n}odes,
  \item \underline{t}r\underline{a}nsformation, and
  \item \underline{l}anguage.
\end{itemize}

Although we call LMNtal a graph rewriting language, 
graphs in computer science and discrete mathematics
come in many variations.
A graph handled by LMNtal could be described more precisely as a
\textit{node-labeled}, \textit{open}, \textit{hierarchical},
\textit{undirected} \textit{port} 
\textit{multi}\textit{hyper}\textit{graph}.

% \begin{wrapfigure}{r}{0.3\textwidth}
\begin{figure}[t]
\begin{minipage}[b]{0.3\textwidth}
\centering
\includegraphics[width=0.75\linewidth]{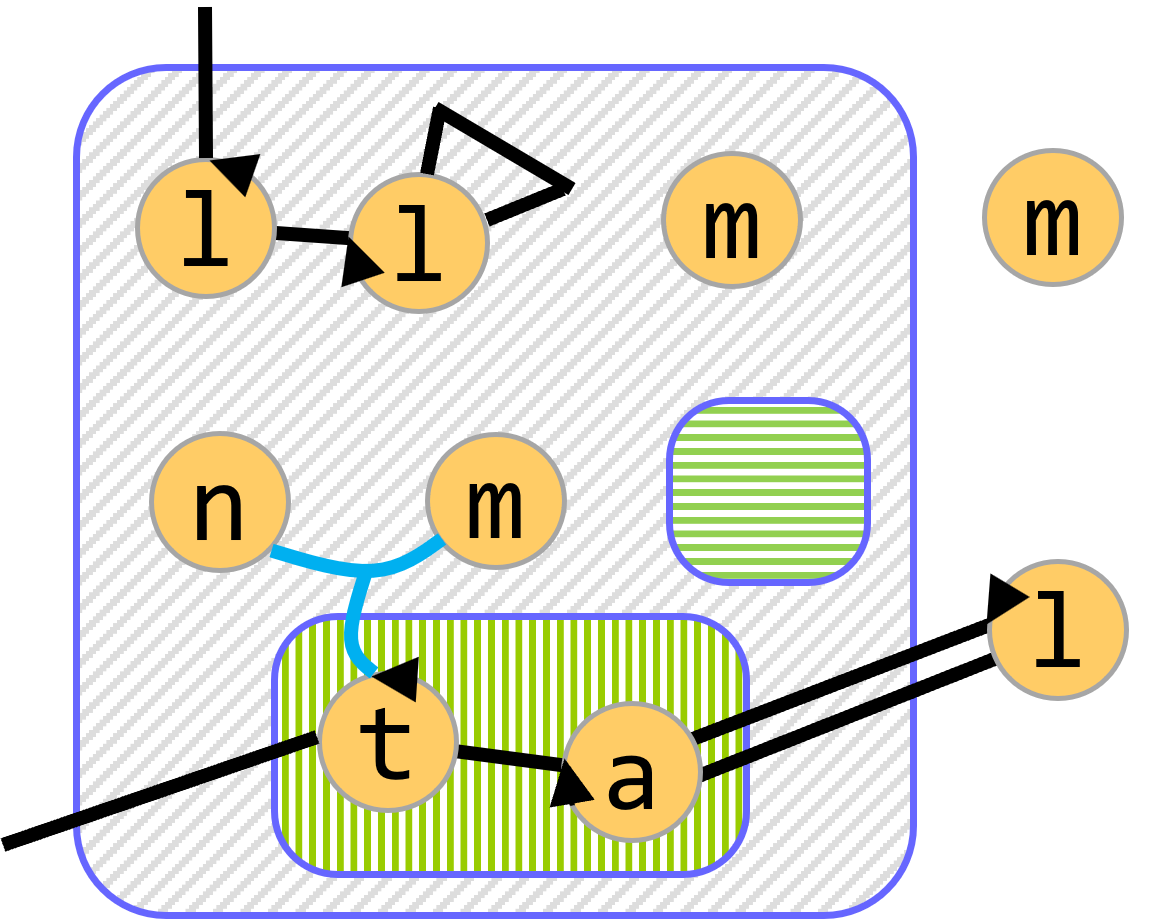}
\caption{An example LMNtal graph.}
\label{fig:example}
\end{minipage}
\hfill
\begin{minipage}[b]{0.68\textwidth}
\hfil
\begin{subfigure}{0.34\linewidth}
\centering
\includegraphics[width=\linewidth]{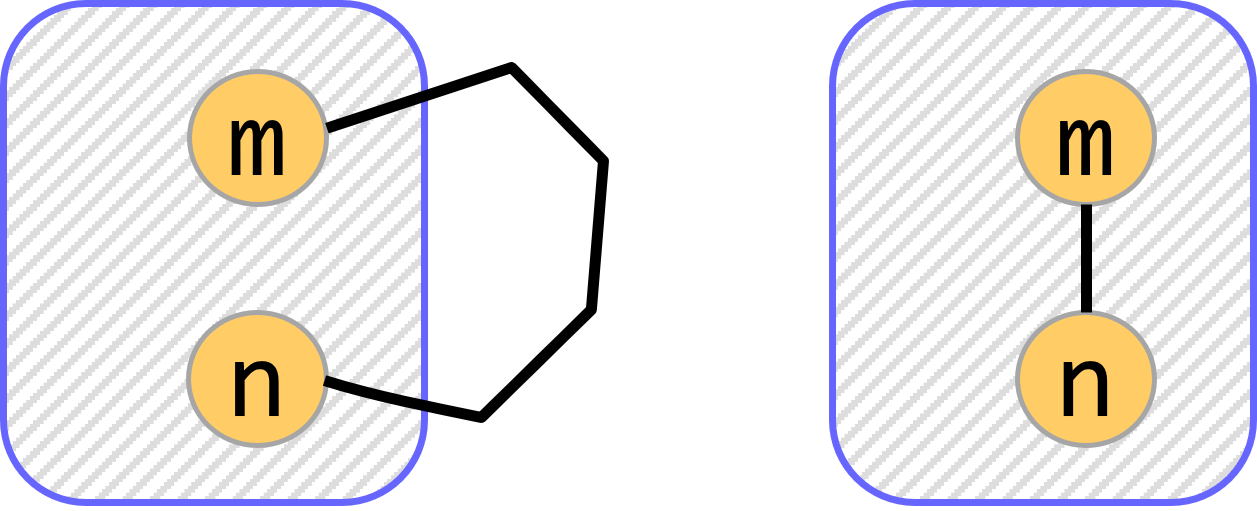}
\caption{}
\end{subfigure}
\hfil\hfil\hfil
\begin{subfigure}{0.40\linewidth}
\centering
\includegraphics[width=\linewidth]{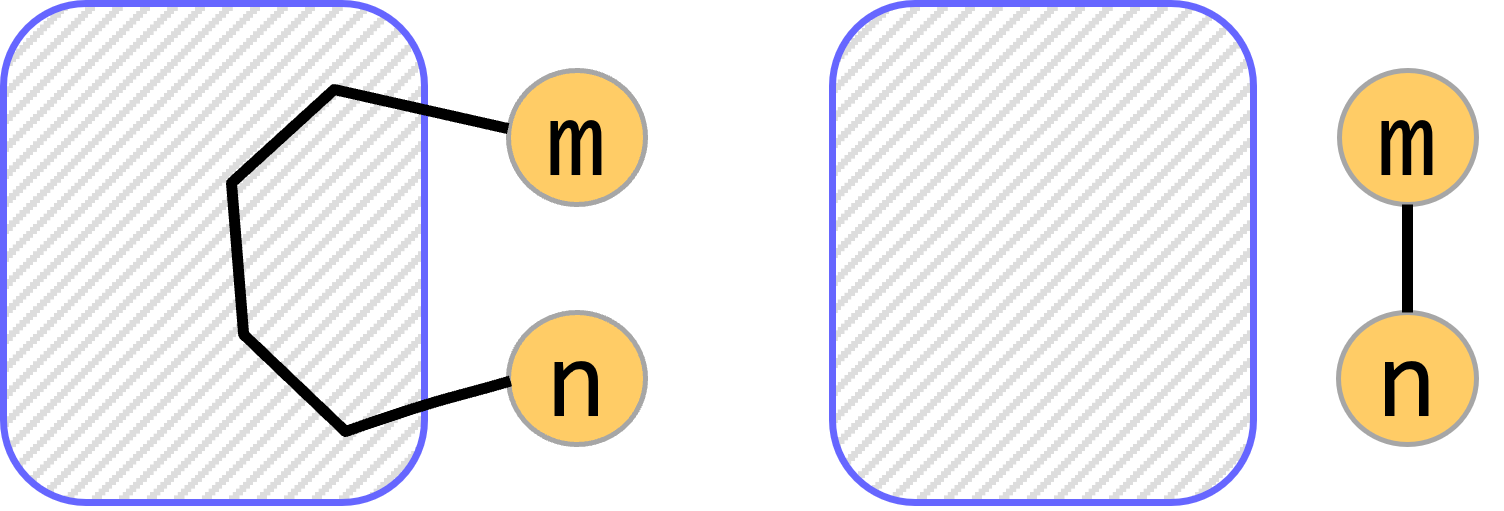}
\caption{}
\end{subfigure}
\hfil
\caption{Links crossing membranes twice (left in (a), (b)) and the
  results of yanking them (right).}
\label{fig:crossing}
\end{minipage}
\end{figure}

\begin{example}
\Cref{fig:example} shows an example LMNtal graph with all those
features.  It consists of:
\begin{enumerate}
  \item nine \textit{atoms} (or nodes) (circles), labeled as
    \texttt{l}, \texttt{m}, 
    \texttt{n}, \texttt{t}, and \texttt{a}.  Importantly, each atom
    has a fixed nonnegative number 
    of ordered \textit{ports} 
    to which links (or edges) are attached, where the arrowhead of a
    non-unary 
    atom indicates the first port and the ordering of ports,
% \item three atoms (synonym of nodes) labeled \texttt{l}: two binary
% and one ternary%, 
% \item three atoms labeled \texttt{m}: two nullary and one unary,
% \item one unary atom labeled \texttt{n},
% \item one ternary atom labeled \texttt{t},
% \item one ternary atom labeled \texttt{a},
  \item three \textit{membranes} (nested rounded rectangles) (hence
    \textit{hierarchical}),
  \item seven regular \textit{links} (black  lines or
    polylines),
    where ``regular'' means undirected point-to-point connection,
    \begin{itemize}
    \item two of them \textit{free} and crossing the outermost membrane
    (hence this graph is called \textit{open}),
    \item two forming a pair of double edges (hence a \textit{multigraph}), 
    \item one forming a self-loop (such graphs are sometimes called
       \textit{pseudographs}), and
    \end{itemize}
  \item one \textit{hyperlink} (light blue, curved) for multi-point
    connection. \qedhere
\end{enumerate}
\end{example}

We wish to ensure that 
the structure (i.e., the meaning) of 
graphs depicted as in \cref{fig:example} 
% may look
is clear in terms of their
connectivity (links) and hierarchy (membranes).  However, once we
have both links and membranes, we must carefully consider their
interaction.  

\begin{example}
% For example, 
% The two pairs of
% \cref{fig:crossing} (a)(b) raise a question: 
In each of the two pairs in \cref{fig:crossing} (a)(b), 
do the left graph (whose link crosses the same membrane twice) and the
right graph (connecting the same atoms without membrane crossing)
represent the same graph?  We regard them as structurally
different, but this implies that a link cannot be fully represented 
by its endpoints only.  We will return to this question after 
introducing LMNtal more formally.
\end{example}

% \begin{example}
% As a simple example whose details are to be described later, the rewrite rule
%
Computation in LMNtal proceeds as repeated application of
rewrite rules.  

\begin{example}\label{ex:append}
A typical example would be list concatenation:
% an induction step of list concatenation,
% \vspace{-6pt}
\begin{verbatim}
  append(X0,Y,Z0), '[]'(X0) :- Y=Z0.
  append(X0,Y,Z0), cons(A,X,X0) :- cons(A,Z,Z0), append(X,Y,Z).
\end{verbatim}
% \vspace{-6pt}
%
% \noindent 
depicted in the bottom boxes of \cref{fig:append}, each of which
rewrites a graph (with one free link)
% to its left)
to the left of an arrow into a graph to the right.
%
% , where `a' stands for \texttt{append}, `.' for \texttt{cons}, and
% an arrowhead indicates the first argument and whether ordering of
% arguments is clockwise or anticlockwise)
%
% Fig.~\ref{fig:append} (left) with one free link to
% Fig.~\ref{fig:append} (right).
%
% These rules for one step of list concatenation indicate that
% \textup{\texttt{append}} usually treated as relations
% and \textup{\texttt{cons}}/\textup{\texttt{[]}}
% treated as data constructors are treated equally as graph nodes.
%
These rules can be regarded as
a \textit{relational} form of Prolog's \texttt{append}, that is,
\textup{\texttt{cons}} and \textup{\texttt{[]}} are represented as
relations (like \textup{\texttt{append}}) rather than data constructors,
%
% Although LMNtal links are undirected, 
where
the final argument of each node is 
% often 
interpreted as a link to its
parent node.
% as in Fig.~\ref{fig:append}. 

An atom \textup{\texttt{=}}, called a \textit{connector},
indicates the fusing of two links, and defining its semantics is one
of the key design issues of LMNtal.

One may notice that these rules 
% These one-step rewritings 
resemble those of \texttt{append} in
Interaction Nets~\cite{IN}.  Indeed, LMNtal (without hyperlinks)
generalizes Interaction Nets by lifting the restrictions 
(the \emph{principal port} conditions~\cite{IN}) 
on the left-hand sides of rewrite rules.
% ~\cite{b19}. 

The execution of \cref{fig:append} is boringly
deterministic.  However, the appending of three lists 
(\cref{fig:append3} (left)) exhibits non-strictness:
the outer \texttt{append} may start before the inner \texttt{append}
finishes concatenation.  Our implementation features state-space
construction of non-deterministic programs, and 
\cref{fig:append3} (right) shows the state space visualized by LaViT
(LMNtal Visual Tool) \cite{AyanoJSSST,ICTAC}.
The colors of the states indicate the ratio between the in-degree and
the out-degree of the state,
% greater/less than and the out-degrees of the state, 
where the red state stands for a final state or a dead end, whereas
the dark blue state stands for the initial state that is never visited
later on.
\begin{figure}[t!]
  \center
  \includegraphics[width=0.52\linewidth]{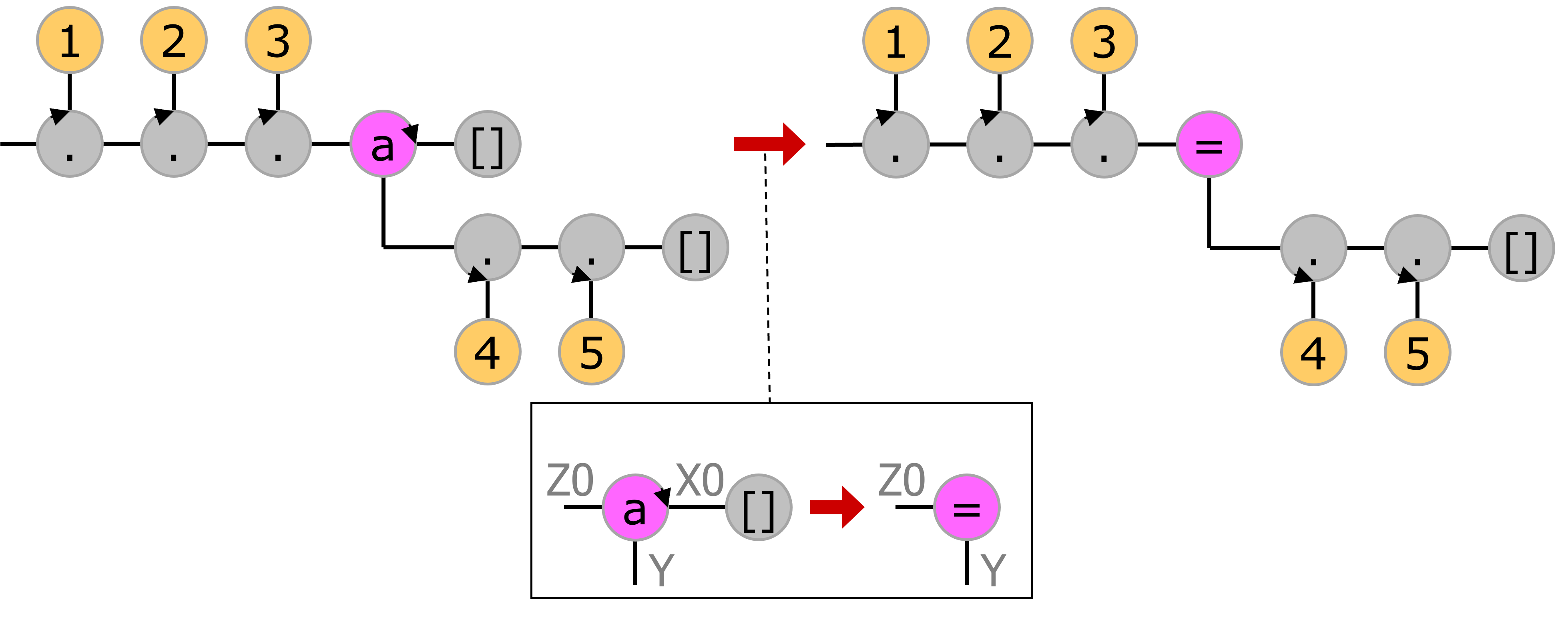}
  \quad
  \includegraphics[width=0.42\linewidth]{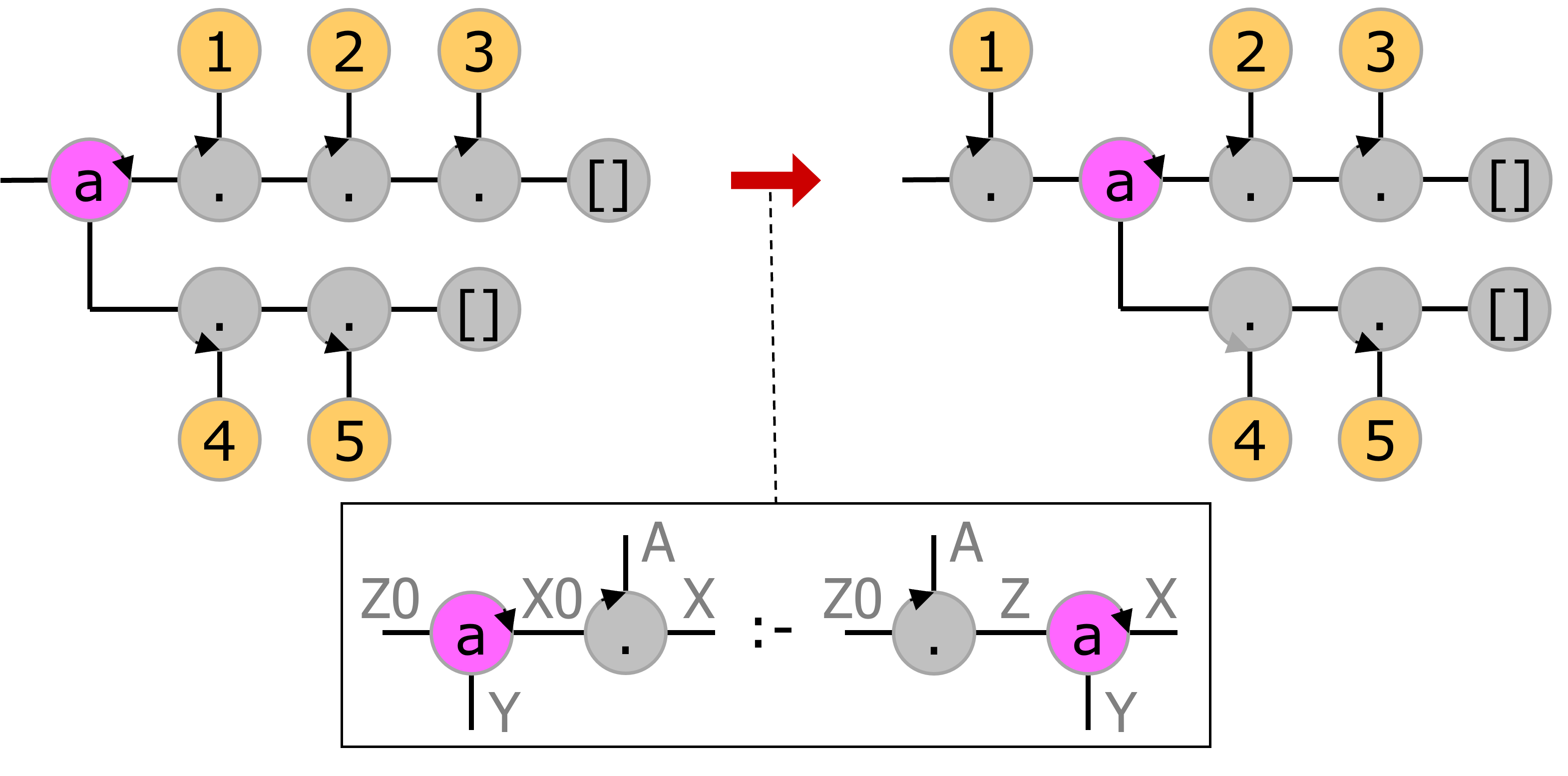}
  \caption{One step of list concatenation, the base case (left) and the induction step (right).
The \texttt{a} stands for \texttt{append}, the period \texttt{.} for \texttt{cons}, and
an arrowhead indicates the first argument and whether ordering of
arguments is clockwise or anticlockwise.
}
\label{fig:append}
\end{figure}
\begin{figure}[t]
  \center
  \includegraphics[width=0.32\linewidth]{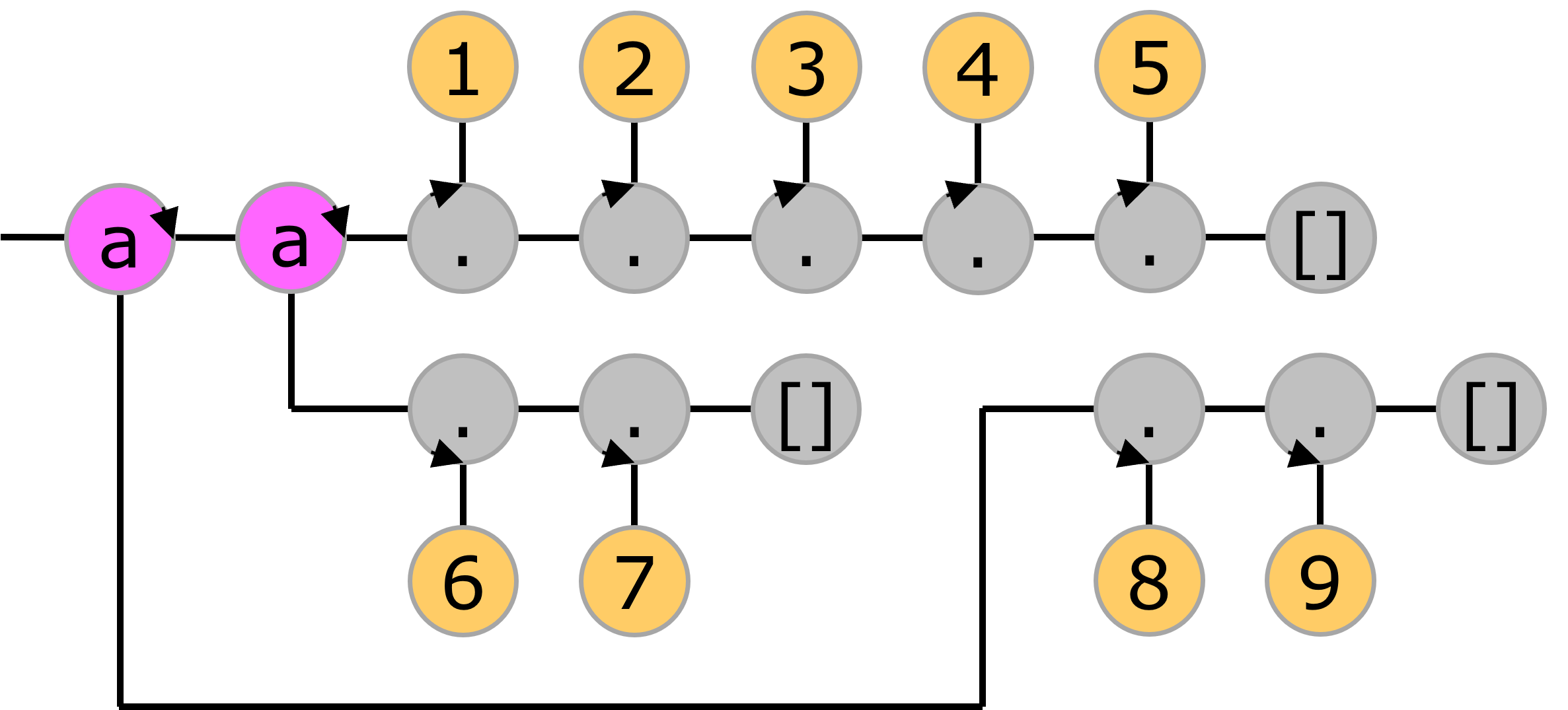}
  \qquad\qquad
  \includegraphics[width=0.36\linewidth]{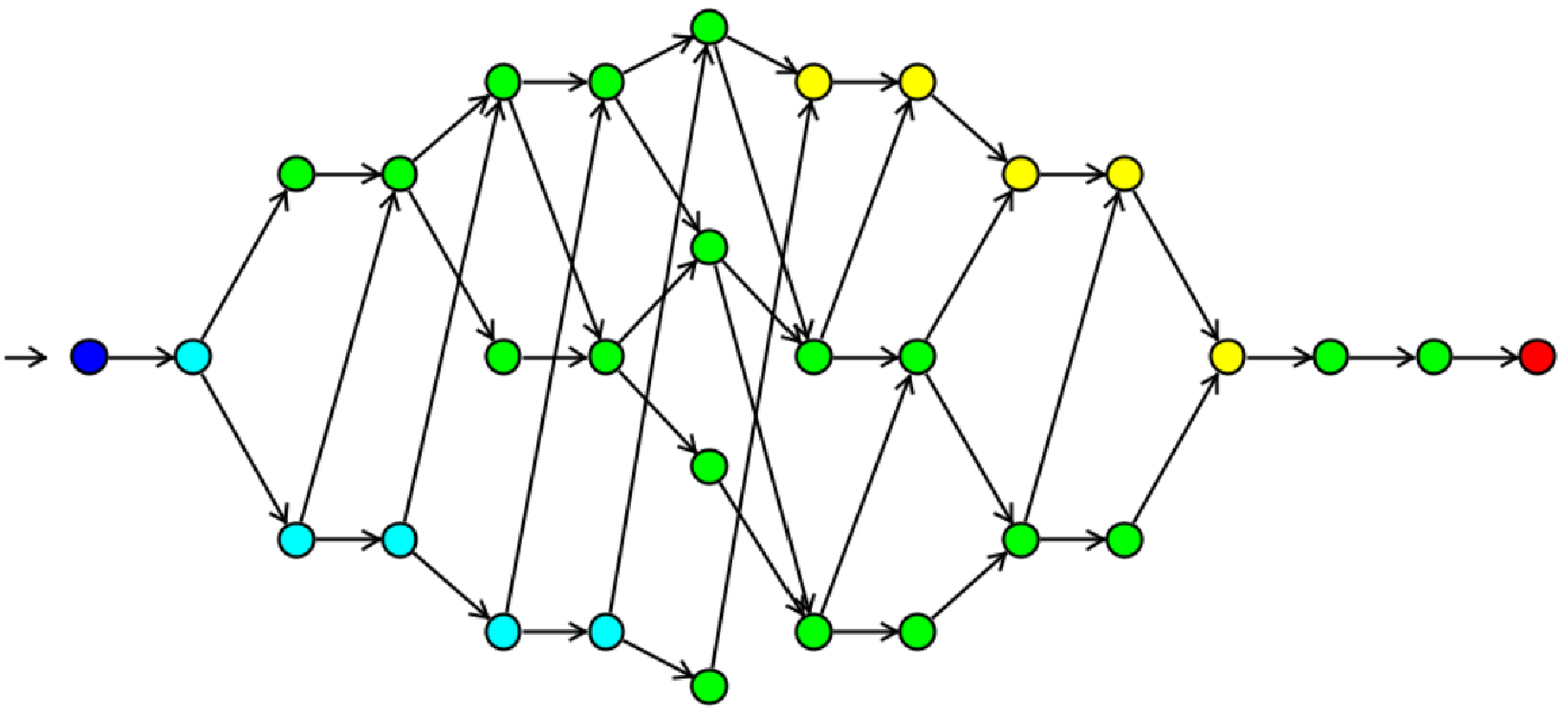}
  \caption{Concatenation of three lists (left) and its state space
    (right, 30 states).}
\label{fig:append3}
\end{figure}
\end{example}

\begin{example}
Graph rewriting subsumes multiset rewriting in the style of the Gamma
model \cite{Gamma}; for example, multisets of terms are a special case
of disconnected graphs.
\Cref{fig:factorial4} (left) shows a one-rule program for computing the
% The following one-rule program non-deterministically computes the
factorial of 4, the text version of which is:
\begin{verbatim}
  n(1), n(2), n(3), n(4).
  n(A), n(B) :- n(A*B).
\end{verbatim}

Each of \texttt{n(1)}, \dots, \texttt{n(4)} is a term representation 
(to be defined in \cref{sec:SC}) of a two-atom molecule representing a
natural number.  The atom \texttt{n} connected to a number
acts as the \textit{owner} of the number.
The rewrite rule non-deterministically grabs two molecules and combines
them into a single molecule representing their (unevaluated) product.  Then
multiplication is separately done by built-in arithmetic rules
(which could be switched off if one wishes to keep expressions
unevaluated).
Thus the evaluation order of this program is highly non-deterministic,
resulting in the state space shown in \cref{fig:factorial4} (right).
\begin{figure}[t]
  \center
  \raisebox{16pt}{\includegraphics[width=0.47\linewidth]{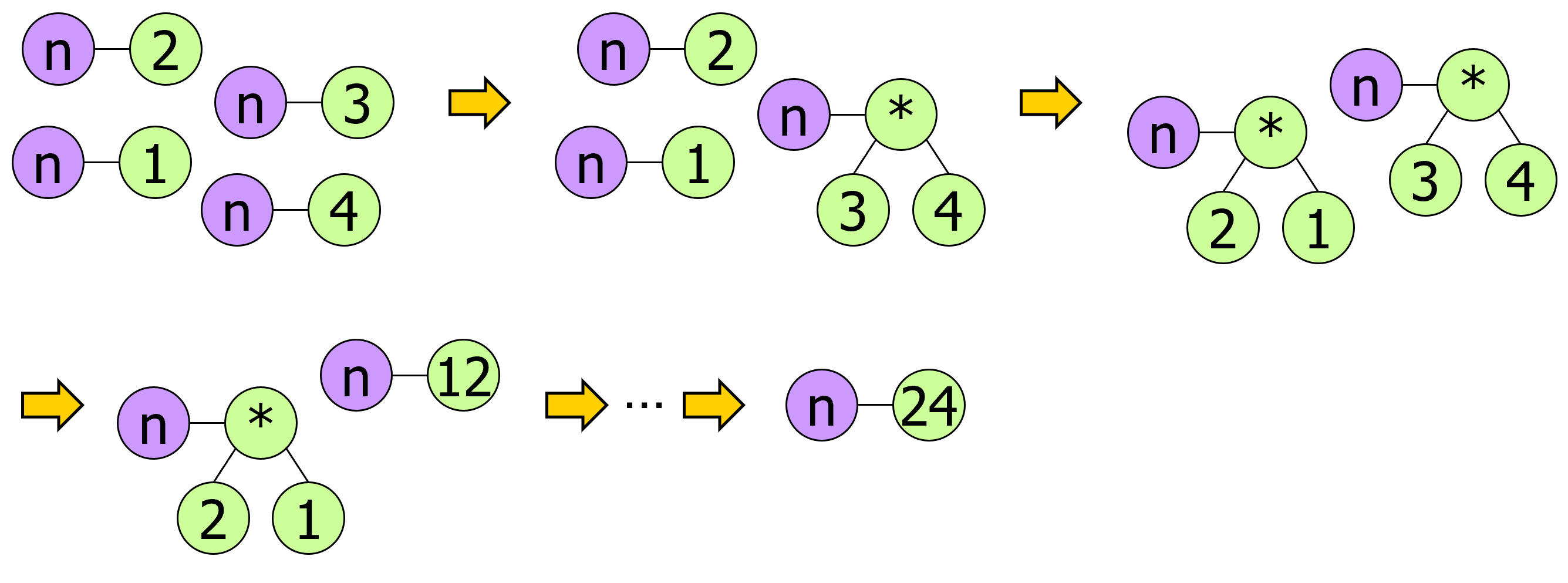}}
  \qquad
  \includegraphics[width=0.4\linewidth]{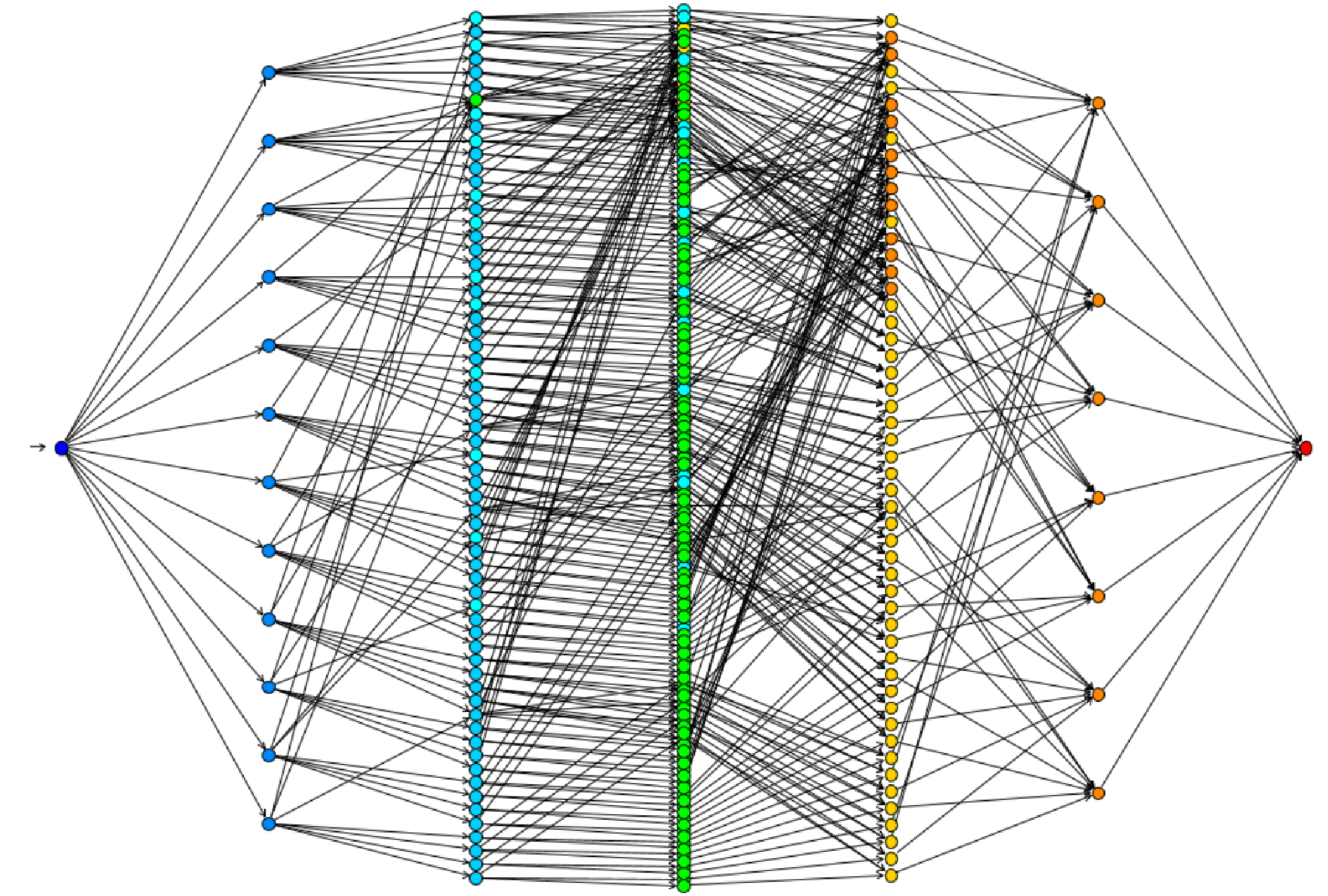}
  \caption{Non-deterministic multiplication (left) and its state space
    (right, 282 states).}
\label{fig:factorial4}
\end{figure}
\end{example}

\begin{example}\label{ex:philosophers}
The next example models the dining philosophers problem due to E.~W.~Dijkstra.

\begin{alltt}
  phi(L1,R1), fork\{+R1,+L2\},  phi(L2,R2), fork\{+R2,+L3\},
  phi(L3,R3), fork\{+R3,+L4\},  phi(L4,R4), fork\{+R4,+L5\},
  phi(L5,R5), fork\{+R5,+L1\}.\medskip
  left@@        % grab a left fork
  fork\{+X,+L\}, phi(L,R) :- fork\{-X,+L\}, phi(L,R).\medskip
  right@@       % grab a right fork
  fork\{-X,+L\}, phi(L,R), fork\{+R,+Y\} :- fork\{-X,+L\}, phi(L,R), fork\{+R,-Y\}.\medskip
  lr@@          % release forks
  fork\{-X,+L\}, phi(L,R), fork\{+R,-Y\} :- fork\{+X,+L\}, phi(L,R), fork\{+R,+Y\}.
\end{alltt}

Each philosopher \texttt{phi} has access to two forks via their left
and right arms (modeled as links), while each fork is modeled as a
named membrane of the form \texttt{fork\{+R$_i$,+L$_j$\}}, where the
\texttt{+} is a unary atom 
(represented as a prefix operator)
holding the other endpoint of some
philosopher's link.  The two atoms in each membrane are unordered.

The first three lines stand for the initial configuration.  Then
comes the first rule for grabbing a left fork, where the \texttt{left}
before the \texttt{@@} stands for an optional rule name.  When a philosopher
grabs a fork, that fork's other endpoint (\texttt{+X}) is changed to
\texttt{-X} representing the unavailability of the fork for the
neighbor.
Then the rule \texttt{right} allows them to grab the right fork if
available, and (after eating spaghetti) the two forks are released
(the rule \texttt{lr}).

The state space of this program is shown in \cref{fig:philosophers}
(a).  Note that, although the rule \texttt{left} is applicable to any of
the five philosophers, the state after the first transition is unique,
% as in \cref{fig:philosophers} (a),
because the philosophers are anonymous and the resulting five states
are isomorphic.  This is a form of symmetry reduction achieved by
graph isomorphism checking built into the LMNtal runtime.

If we give unique names to the philosophers using an additional
argument, the symmetry is broken, and the state space explodes as in
\cref{fig:philosophers} (b).

Readers may know that the deadlock (red state) can be avoided if one
of the philosophers perversely grabs the right fork first.  This can
be easily examined by changing \texttt{phi(L1,R1)} to
\texttt{phi(R1,L1)}, which results in the state space of
\cref{fig:philosophers} (c).
\begin{figure}[t]
  \centering
  \begin{subfigure}{0.25\linewidth}
  \raisebox{24pt}{\includegraphics[width=\linewidth]{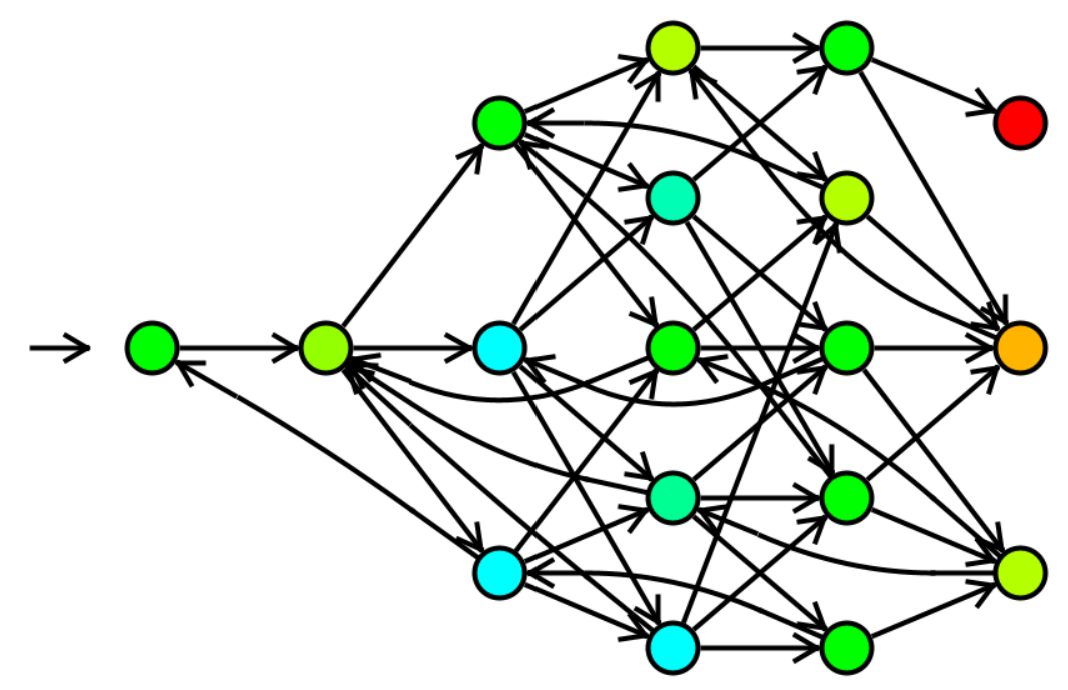}}
  \caption{original (18 states)}
  \end{subfigure}
  \qquad
  \begin{subfigure}{0.3\linewidth}
  \includegraphics[width=\linewidth]{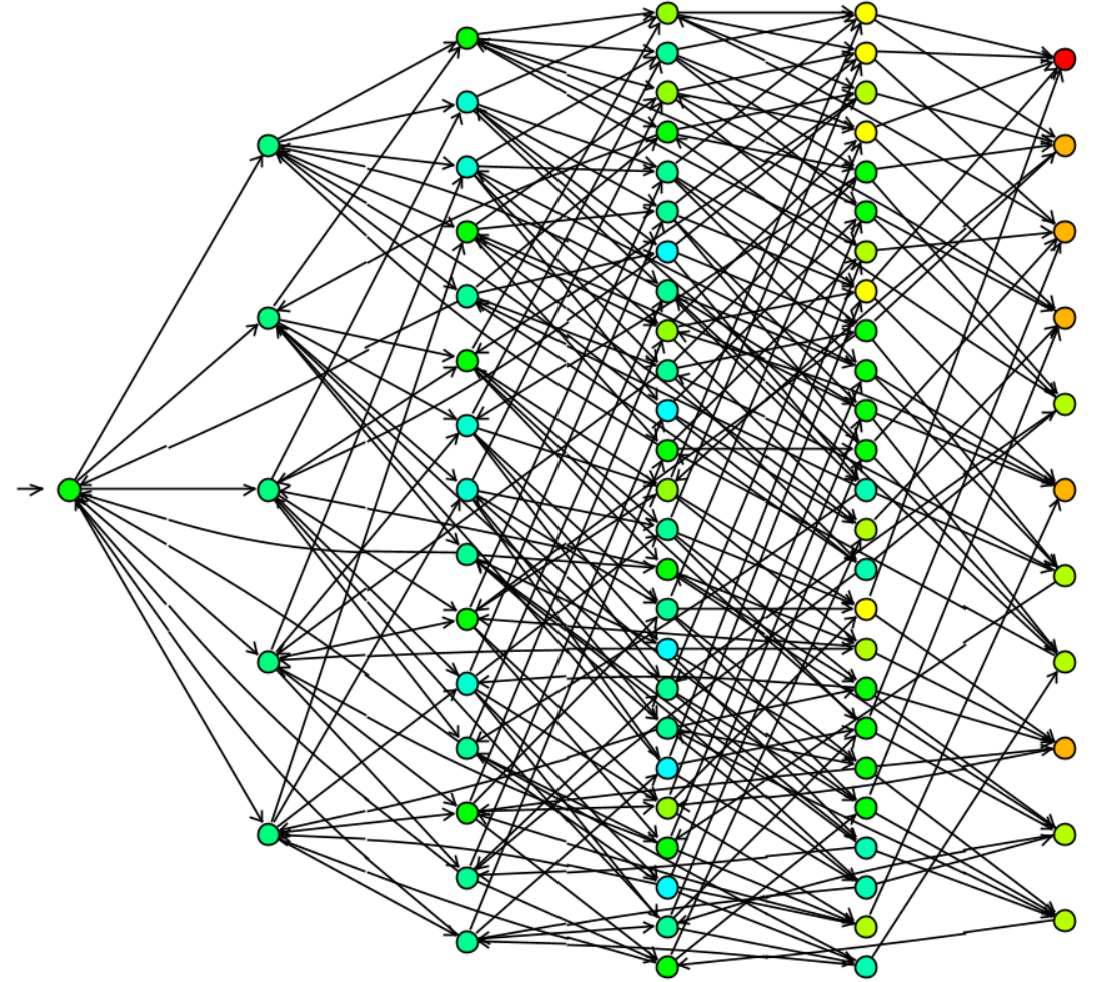}
  \caption{named (82 states)}
  \end{subfigure}
  \qquad
  \begin{subfigure}{0.3\linewidth}
  \includegraphics[width=\linewidth]{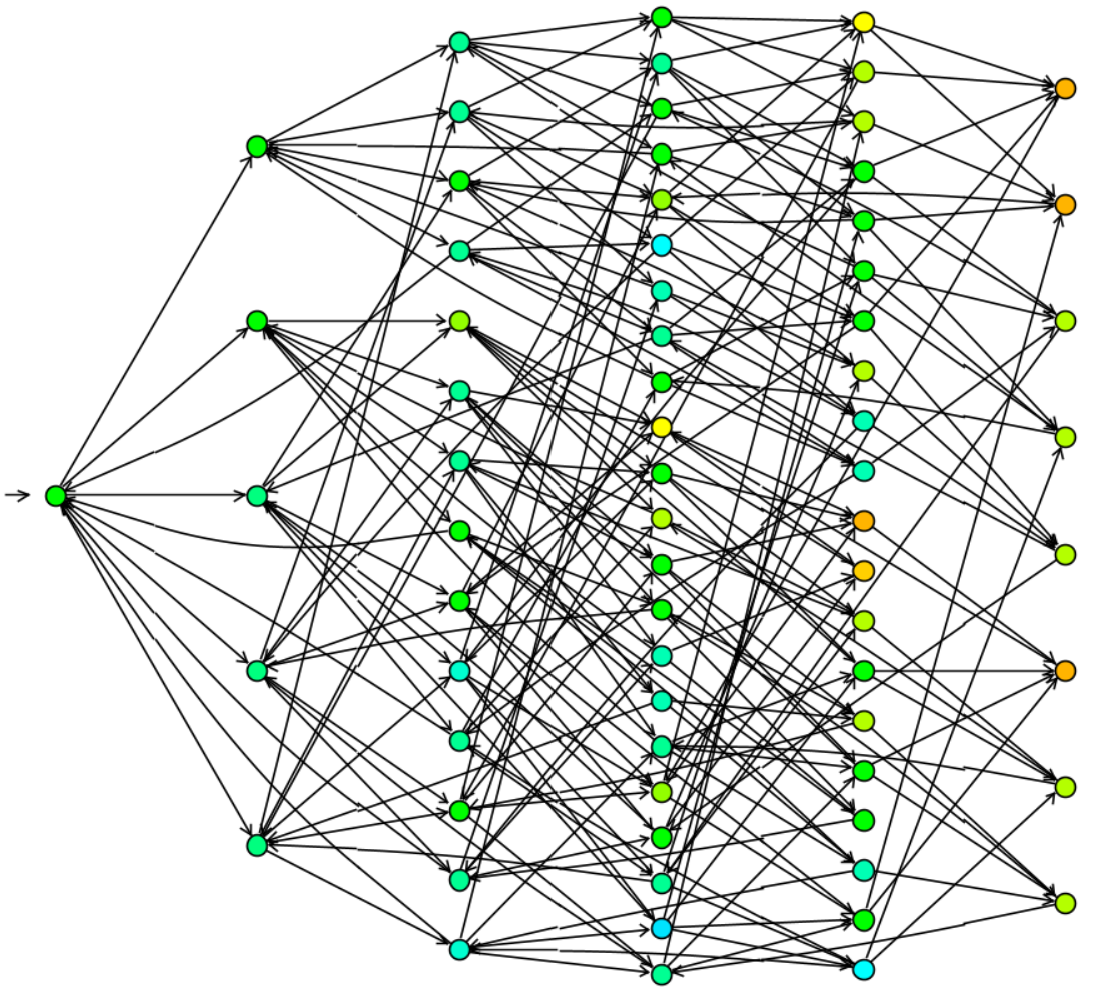}
  \caption{perverse (70 states)}
  \end{subfigure}
  \caption{State spaces of the dining philosophers problem.}
% : (a) original
%    (18 states), (b) named (82 states), (c) perverse (70 states).}
\label{fig:philosophers}
\end{figure}
\end{example}

\section{Prehistory Toward a Unifying Language}\label{sec:prehistory}

The conception of LMNtal dates back to the author's prior work on
concurrent logic programming, which was later generalized to
% falls within the framework of
constraint-based concurrency (a.k.a. concurrent constraint
programming \cite{Saraswat93}).
This section summarizes the history and the essence of
concurrent logic programming and constraint-based concurrency, leaving
the details and references to earlier articles
\cite{Ueda93CACM,Ueda99LP25,Ueda06ALPNL,FGCS-SCP},
of which \cite{FGCS-SCP} is the most recent.
Then it will describe our motivation toward a unifying structure for
declarative languages that grew out of those experiences.

Historically, the conception of concurrent logic programming started
with the process interpretation of logic programs in the early 1980s,
in which atomic formulas stood for concurrent processes communicating
with each other using shared logical variables.

Driven by the rise of research in parallel computer architecture in
the 1980s, many models and languages for concurrent and parallel
execution of logic programs were proposed and implemented 
in the
1980s and 1990s, and many other models and languages addressing
concurrency were actively studied during roughly the same period,
including  Actors, process calculi and the
$\pi$-calculus, object-oriented concurrent languages, and Erlang.

Many, if not all, of the languages proposed in the logic programming
paradigm share \textit{dataflow synchronization} as their key idea,
which was naturally supported by logic (i.e., immutable) variables
that are instantiated at most once.
Built upon this fundamental principle, the key contribution of
concurrent logic
programming was that it achieved \textit{programming with reconfigurable
  process networks} using two simple ingredients: (i) write-once
(or immutable) channels, and (ii) data constructors.
The important programming idioms and functionalities enabled by this
idea included
\begin{itemize}
\item passing channels as messages (prior to the $\pi$-calculus),
\item messages containing reply boxes, and
\item channel fusion (prior to the fusion calculus
  \cite{ParrowVictor98,GardnerWischik00}),
\end{itemize}
demonstrating the power of 
``\textit{computing with partial information} (or
\textit{computing with non-strict data structures}).''

A large body of code was written in concurrent logic languages, including
operating systems and parallel application software developed in the
Japanese Fifth Generation Computer Systems (FGCS) project
\cite{ICOTArchives}.
In the context of the present paper, those experiences gave rise to
one observation: the same structure (e.g., tree structures) could be
expressed in two ways:
\begin{itemize}
\item as \textit{data structures} (formed by constructors, i.e.,
  constant/function symbols) manipulated by programs and
\item as (autonomous, concurrent and general) \textit{process structures}
  formed by relations (processes) evolving au\-ton\-o\-mously
% autonomously 
  and variables (channels) connecting them together.  
\end{itemize}
This raised a research question: can we do away with constructors and
just use relations and logical variables (which are now never
instantiated) to represent arbitrary linked structures and manipulate
them?
% And
Our positive answer, exemplified in \cref{sec:examples}, implies that
the latter can be regarded as an instance of graph rewriting.
This graph-based representation indeed
provides a unified view of various programming
concepts; for instance, 
\begin{itemize}
\item functions taking arguments, and
\item processes receiving messages
\end{itemize}
could also be viewed as the asymmetric reaction between the two entities.

Once data structures and process structures are unified, the next
question would be whether control structures, which are usually handled
separately from data, could be unified with data structures.
The answer is again positive:
% as we will see later.  
The idea (not originally ours) is that
manipulation of data structures can be represented using control
tokens traversing through and acting on data structures according to
rewrite rules.
Thus we believe that the term ``unifying structure'' makes good sense.

% synchronous and asynchronous communication

The above graph-based view of data, process, and control structures
strongly suggests that computation we are going to
represent is in general non-sequential
because it is based on local reactions that may proceed simultaneously.
On the other hand, we know
that concurrent programs are harder to reason about without
appropriate theories and tools.  This poses another challenge
toward a unifying framework
\begin{itemize}
\item for programming and modeling, and
\item for computation and verification,
\end{itemize}
as illustrated in \cref{sec:examples}.

\section{Graph Rewriting from the PL Perspective}

We saw that the framework and the programs described above can be
viewed as graph rewriting, but we must note that graph rewriting
(a.k.a. graph transformation) as a computational formalism has a
long history dating back to the 1970s, mostly based on algebraic or
categorical approaches including the seminal DPO (double pushout)
\cite{GTHandbook} and more recent Sesqui-Pushout
(SqPO) \cite{corradini_sesqui-pushout_2006} and PBPO+ 
\cite{overbeek_graph_2021} that facilitate graph cloning.
% In graph rewriting languages,  
%
Hierarchical (port) graphs and their rewriting have also been studied
\cite{DREWES2002249,AHP-WPTE2017,10.1145/3678232.3678238}.
We refer the reader to 
earlier articles \cite{Access,PADL2025} for their detailed overview,
% (cite recent papers), 
and would like to stress that our primary focus is on
\textit{graph rewriting from the programming language (PL) perspective}.
%
% note that existing tools (GP 2, Groove, etc.) are largely based on
% the mainstream GT for rewriting steps.
%
This means that our concern is to establish a \textit{core
calculus} with
\begin{itemize}
\item \textit{inductively defined} syntax and
\item \textit{syntax-directed} semantics (i.e., structural operational semantics)  
\end{itemize}
for graphs and graph transformation, and then have
\begin{itemize}
\item language constructs for (big) graph operations such as graph cloning.
\end{itemize}
This approach is very different from existing graph transformation
languages and tools like GP 2 \cite{GP2}, GROOVE \cite{GROOVE} and
PORGY \cite{PORGY},
where the basic rewriting step is formalized 
based on the algebraic or categorical approach while their control
structure is given as a separate
\textit{strategy language} \cite{PORGY},
\textit{control language} \cite{GROOVE}, or
\textit{graph programs} \cite{GP2}.

% In addition, we keep standard PL concerns in mind, which include
% \textit{composition}, \textit{abstraction}, and \textit{encoding of
% other calculi}.

\begin{figure}[t]
\centering
\includegraphics[width=0.6\linewidth]{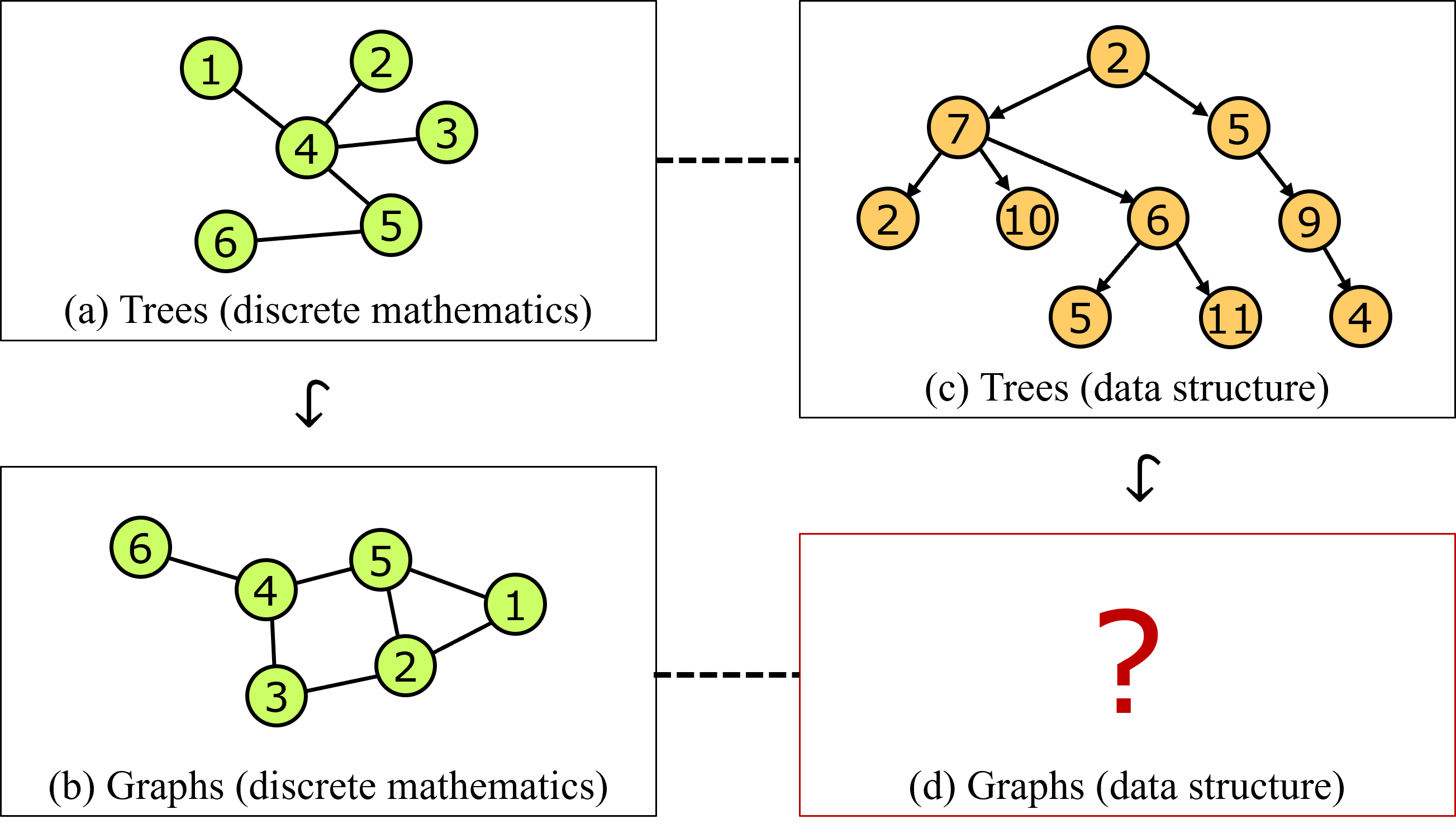}
\caption[Trees and graphs in discrete mathematics and as data structures.]%
{Trees and graphs in discrete mathematics and as data structures.
Panel (a) redrawn from Tree graph.svg (author unknown) and panel (b)
from 6n-graf.svg by AzaToth, both from Wikimedia Commons and in the
public domain. Panel (c) redrawn from Tree (computer science).svg by
Paddy3118, Wikimedia Commons
(\url{https://commons.wikimedia.org/wiki/File:Tree_(computer_science).svg}),
licensed under CC BY-SA 4.0 (\url{https://creativecommons.org/licenses/by-sa/4.0/}).}
\label{fig:graph-as-ds}
\end{figure}

% Let us call the above goals \textit{graph transformation from the PL
% perspective}.
\Cref{fig:graph-as-ds} shows that, whereas trees and graphs in
discrete mathematics are well-established, where the latter includes the
former, we do not yet have an established notion of ``graphs as data
structures'' that includes ``trees as data structures.''

Nevertheless, we can see growing interest in, and use of, graph
transformation in various fields, e.g., in category theory (string
diagrams \cite{string-diagrams}), quantum computing (ZX-calculus
\cite{ZX}), and physics in general \cite{Wolfram}.

% Note that (port) graphs with hierarchies themselves are not new

\section{Hierarchical Port Hypergraphs: Motivations}

We now return to the motivation for LMNtal's data structure, hierarchical
port hypergraphs.

Structures found in organizations (of any kind, natural or artificial)
and human knowledge come with one or both of the following:
\begin{itemize}
\item \textit{connectivity}, e.g., networks, human relationships, and
\item \textit{hierarchy}, e.g., companies, addresses, and domain names.
\end{itemize}
From a programming or modeling language viewpoint, this raises a
research question: \textit{Is it possible to have a concise
programming language that 
allows us to represent and manipulate connectivity and hierarchy
simultaneously in a straightforward and safe manner?}
It is worth noting that a similar question was independently explored
by Robin Milner, who proposed bigraphs \cite{BRS} around the same time.
One difference is that
LMNtal aimed at a concrete programming language for graphs.

The above research question may seem to suggest that our goal is to be
able to handle rich structures, but there is another viewpoint to be
addressed here.  
Many non-sequential models of computation come with the notion of
multisets (of processes, tokens, agents, etc.) and their reaction
(or join); examples include:
(Colored) Petri nets \cite{PetriNet},
Production Systems and RETE match \cite{RETE},
graph transformation formalisms \cite{GTHandbook},
% CCS/CSP,
% Concurrent logic/constraint programming,
% Linda,
linear logic languages \cite{LinearLogicLang},
Interaction Nets \cite{IN},
Chemical Abstract Machine (CHAM) \cite{CHAM}, % reflexive CHAM, 
Join Calculus \cite{Join},
Gamma model \cite{Gamma},
Maude \cite{Maude},
Constraint Handling Rules (CHR) \cite{CHR},
% Mobile ambients,
P-system (membrane computing) \cite{PSystem}, and
% Amorphous computing \cite{Amorphous}, and
Bigraphical Reactive Systems \cite{BRS}.
Those diverse models have one characteristic in common: 
computation proceeds by the reaction between two or more
entities (or data) of the same syntactic category (e.g., tokens of
Petri nets, 
% tuples of Linda, 
molecules of CHAM, membranes of P-systems), 
% (unlike functions and processes), 
that is, they feature \textit{symmetric join} 
% between two or more entities of the same category 
(unlike ``mainstream'' models in which reaction is
between different entities, e.g., functions and data, processes and
messages), which is exactly the essence of multiset rewriting.

The above long list suggests that multisets deserve better support from
programming languages.  A natural requirement that arises here is the
support of \textit{first-class} multisets that can be handled
like any other data structure, which directly implies featuring
membranes (a construct for enclosing items) and their hierarchies.
Of the above models, those featuring membranes/hierarchies
include CHAM, 
% mobile ambients, 
P-systems, and bigraphs.
Other models featuring them include
Statecharts \cite{Statecharts},
the Seal calculus \cite{Seal},
the Kell calculus \cite{Kell},
Brane calculi \cite{Brane}, and
the $\kappa$-calculus \cite{Kappa}.

% graphs subsumes multisets

\section{Elements of LMNtal}

This section describes key constructs of LMNtal.  LMNtal has been
extended to HyperLMNtal with hyperlinks (hyperedges), which
will be discussed later in \cref{sec:HyperLMNtal}.

\subsection{Atoms and Links}

Atoms, which are labeled graph nodes, originate from atomic formulas
$p(t_1,\dots,t_n)$ of first-order logic.  Consequently, each atom
has a fixed arity (degree), and its links are totally ordered, unlike
nodes in standard graph theory.  To avoid confusion, 
the graphs formed by atoms are more precisely called \textit{port graphs},
%
% one may prefer
% calling them (nodes of) port graphs, 
%
in which each node has a linearly ordered list of ports, and edges are
attached to ports.
The reason for adopting port graphs rather than ordinary graphs
is their affinity with programming languages and formal logic in which
constructors, functions and relations normally have fixed arities and
take totally ordered arguments.

Links, which are graph edges, are linear, zero-assignment logical
variables originating from logical variables in logic
programming.  Linear means ``occurring exactly twice'' for point-to-point
communication.  Zero-assignment means the variable is never
instantiated to non-variable terms.  Such a variable still serves to 
connect two ports.  Logical (a.k.a. immutable) means the link
identity changes after message passing (in contrast with most process
calculi in which one can send two or more messages to the same channel).
%
% but has been degenerated from single-assignment to
% zero-assignment. 
%
Note that links themselves are not directed (like chemical bonds), but
if there exists an intended direction of communication or reference
(i.e., asymmetry), it can be represented by which ports are used for
connection.

\subsection{Membranes}

Membranes 
% (or \textit{forests}) 
provide a means of representing
first-class multisets:
not many languages feature multisets as first-class citizens.

Membranes are used both as data structures and control structures;
they are used for
\begin{itemize}
\item representing records (a.k.a. feature structures, key-value stores,
  etc.),
\item representing graph nodes with variable degrees
      (\cref{ex:ordinary-graphs}),
\item creating and managing fresh local names (\cref{sec:othermodels}), and
\item localization and control of computation, including termination detection
      (\cref{sec:localized}),
% possibly by putting rewrite rules inside membranes, and
\end{itemize}
where the last one relates to control.

\subsection{Rewrite Rules}\label{sec:rewrite-rules}

While many computational models handle rewrite rules separately from
subjects to be rewritten, we treat rewrite rules as part of the subject
to allow them to be placed inside membranes for local reaction.

A key design issue is the proper handling of \textit{free links},
which are also called \textit{open}\,/\,\textit{half}\,/\,\textit{dangling edges},
\textit{loose ends}, \textit{links with
 boundary}\,/\,\textit{exterior}\,/\,\textit{interface vertices}, etc.,
which are 
essential for representing subgraph matching (as opposed to total matching)
and rewriting of port graphs.
Graphs with free links are often called \textit{open graphs} (or
\textit{semigraphs}).  
The handling of free links also plays a key role when they cross
membranes.

Another key design issue in rewrite rules concerns the wildcard constructs
for graph matching.  As will be described in
\cref{sec:graph-operations}, LMNtal features two kinds of wildcards,
one based on connectivity (e.g., connected component reachable from a
given root link) and the other based on hierarchy (e.g., the rest of
the graph inside a membrane).  They provide the basis for duplication,
migration, and deletion of graphs matched by wildcards.
In other words, those wildcards serve as graph-level variables.

\section{Syntax and Semantics}

Now we introduce LMNtal in three steps: (i) the (term-based) syntax,
(ii) the structural congruence that gives the syntax a graph
interpretation, and (iii) the reduction relation.
The essence of the language definition has proved remarkably stable
over the past two decades. Nevertheless, the description presented
here draws on numerous studies, discussions, and presentations over
this period, resulting in improved organization and extensive
supporting discussions.

% variation (membrane names)

\subsection{Syntax}\label{sec:syntax}

We start with three presupposed syntactic categories:
% , link names and atom names.
%
\begin{itemize}
\item \textit{link names}, 
  denoted by $X$ in the metalanguage, 
  starting with capital letters in the concrete syntax,
\item \textit{atom names}, 
  denoted by $p$ in the metalanguage, 
  written differently from links
  (e.g., \texttt{cons}, \texttt{314}, \texttt{'+'},
  \texttt{"string"}), and
\item optionally empty \textit{membrane names}, denoted $m$ in the
  metalanguage, with the same concrete syntax as atom names.
\end{itemize}
Atom names are uninterpreted except for \texttt{'='}, called a \textit{connector}.

% linear (i.e., occurring at most twice) and local, 
% serving as node labels, 

The syntax of LMNtal is defined as in \cref{fig:Syntax}.
The main syntactic construct is called a \textit{process}
due to its conception as a model of concurrency.

Syntactically, processes are terms 
% whose structure is 
formed by atoms, links and membranes, but will acquire a
graph interpretation by structural congruence described in \cref{sec:SC}.
The evolution of processes is governed by \textit{(rewrite) rules}
described using \textit{templates} that can express local contexts of
processes, namely contexts within particular cells.

The constructs shown in blue are not present in \textit{Flat LMNtal},
a fragment of LMNtal without membranes (and hence without contexts),
making the formalism significantly leaner.
Indeed, Flat LMNtal's processes, denoted $P^\flat$,
can be defined without templates as:
\[\textrm{(process)}\quad P^\flat ::= \zero 
  ~\mid~ \atom{p}{X_1,\dots,X_m}
  ~\mid~ P^\flat,P^\flat 
  ~\mid~ P^\flat \react P^\flat.\]

% background as a concurrent language, 

% The main syntactic category of LMNtal, called a \textit{process} since
% the conception of the language owes partly to models of concurrency,
% is defined as in \cref{fig:Syntax},
%
\begin{figure}[t]
	\centering
	\begin{tabular}{rr@{~~~}r@{~~~}ll}
	\hline\\[-6pt]
(process) & $P$ & $::=$ & $\zero$ & (null) \\
	  & & $|$ & $\atom{p}{X_1,\dots,X_m}$\quad$(m\ge 0)$ & (atom) \\
	  & & $|$ & $P,P$ & (molecule) \\  % (parallel composition) \\
	  & & \blue{$|$} & \blue{$m\mem{P}$} & \blue{(cell)} \\  % (membrane) \\
          & & $|$ & $T\react T$ & (rule) \\[3pt]
(template)& $T$ & $::=$ & $\mathbf{0}$ & (null) \\
	  & & $|$ & $\atom{p}{X_1,\dots,X_m}$\quad$(m\ge 0)$ & (atom) \\
	  & & $|$ & $T,T$ & (molecule) \\  % (parallel composition) \\
	  & & \blue{$|$} & \blue{$m\mem{T}$} & \blue{(cell)} \\  % (membrane) \\
          & & $|$ & $T\react T$ & (rule) \\
% (template)& $T$ & $::=$ & $P$ & (process) \\
	  & & \blue{$|$} & \blue{$\rcvar p$} & \blue{(rule context)} \\
	  & & \blue{$|$} & \blue{$\pcargb{p}{X_1,\dots,X_m}{A}$} & \blue{(process context)} \\
	  & & \blue{$|$} & \blue{$\atom{p}{\fvstar X_1,\dots,\fvstar X_m}\quad(m>0)$} & \blue{(aggregate)} \\[3pt]
\blue{(residual args)}& \blue{$A$} & \blue{$::=$} & \blue{\bracket{}} & \blue{(empty)} \\
	  & & \blue{$|$} & \blue{$\fvstar X$} & \blue{(bundle)} \\[3pt]
		\hline
	\end{tabular}
	\caption{Syntax of LMNtal and Flat LMNtal (black lines only).}
	\label{fig:Syntax}
\vspace*{-10pt}
\end{figure}

The constructs of processes are to be interpreted as follows:
\begin{itemize}
\item $\mathbf{0}$ is an inert process with no corresponding concrete syntax.

\item An $m$-ary \textit{atom} $\atom{p}{X_1,\dots,X_m}$ represents a node 
(labeled by the name $p$)
of a port graph with $m$ totally ordered ports to which the links
$X_1,\dots,X_m$ are connected.
In concrete syntax, unary and binary atoms may be written as prefix or
infix operators, respectively.
A special binary atom, called a \textit{connector} $\texttt{=}(X,Y)$,
also written as $X\equals Y$, fuses two links $X$ and $Y$.

\item A \textit{link} represents an undirected edge.

\item A \textit{molecule} (also called \textit{parallel composition})
glues two processes into a larger process.
In concrete syntax, molecules may be written in a period-terminated form 
(e.g., \texttt{a.~b.})
instead of a comma-separated form (\texttt{a,~b}), where the commas
bind tighter than periods.  \Cref{ex:philosophers} shows a typical use
of periods (\`a la Prolog).

\item A \textit{membrane} acts as a means to group atoms and other
membranes into a \textit{cell} and forms a hierarchical structure.
% A link may cross
% membranes to connect two atoms belonging to two different places of
% the hierarchical membrane structure.

\item A \textit{(rewrite) rule} consists of two templates,
called the \textit{LHS} (left-hand side)
and the \textit{RHS} (right-hand side) of the rule, respectively.
%
% For readability, rules may be written in a period-terminated form as
% well as in a comma-separated form.
\end{itemize}
The additional constructs for templates consist of the following:
\begin{itemize}
\item
A \textit{rule context} $\rcvar p$ in a cell is a wildcard
representing the set of rules in the cell.

\item
A \textit{process context} $\pcargb{p}{X_1,\dots,X_m}{A}$ in a cell is a wildcard
representing a process containing no rules.  The arguments
$X_1,\dots,X_m$ stand for free links that must occur as
free links of the process.  The argument $A$ stands for the residual
arguments of the process, which must not exist if $A$ is 
$\bracket{}$ (in which case we can write it as $\pcarg{p}{X_1,\dots,X_m}$).
If $A$ is $\fvstar X$, it stands for a possibly empty set
of free links other than $X_1,\dots,X_m$.
$|\fvstar X|$ stands for the number of links it represents.

% acts as the \textit{wildcard} of a membrane
% (which contains the $\pcvar p$ at its top level; 
% i.e., not inside another membrane contained by the
% aforementioned membrane) in pattern matching.

\item
An \textit{aggregate} $\atom{p}{\fvstar X_1,\dots,\fvstar X_m}$
% p\paren{\texttt{*}X_1 \pc \ldots \pc \texttt{*}X_n}1 (n > 0)
represents a multiset of atoms with the name $p$, whose                
multiplicity is $|\fvstar X_i|$ (which must be uniform for $1\le i\le m$).

\end{itemize}

Processes and templates defined above are then subject to several
well-formedness conditions, of which the principal one is called the
Link Condition:

\begin{definition}[Link Condition]
Each link name in $P$ occurs at most twice, and each link name in a
rule $T\react T$ occurs exactly twice.
\end{definition}

A link occurring only once in $P$ is called a \textit{free link} of $P$,
and a link occurring twice in $P$ is called a \textit{local link} of
$P$.  $P$ is called \textit{closed} if it has no free links.
Note that, if each of $P_1$ and $P_2$ has a free link with the same
name, it becomes a local link in $(P_1, P_2)$.
A reader may notice that the Link Condition may not always allow us to
form $(P_1, P_2)$ from $P_1$ and $P_2$ each satisfying the Link
Condition.  LMNtal handles this point with structural congruence,
as will be discussed in \cref{sec:SC}.

There are other well-formedness conditions on templates to ensure that the
wildcards occur in a sensible manner.  They are given explicitly in
\cite{LMNtal}, but a better (and much simpler) view for 
intuitive understanding is the following three principles:
\begin{enumerate}
\item \textit{A rewrite rule obtained by instantiating those templates into
processes stands for a well-formed rule without wildcards.}
\item \textit{The matching of an LHS template against a
process does not introduce non-determinism due to the wildcards}; for example,
if one places two wildcards within a membrane, there may be
exponentially many ways of splitting the ingredients of the membrane
and binding them to each.
\item \textit{The LHS of a rule does not contain rules}.
\end{enumerate}
Whereas the first one is mandatory for the well-formedness, the second
one is to keep implementation simple and to avoid the explosion of
state space.  The third one expresses the standard principle that
rewrite rules themselves are not to be rewritten (though they can be
moved around in LMNtal).

\subsection{Structural Congruence}\label{sec:SC}

In order to allow graph interpretation of LMNtal terms,
we define the relation $\equiv$ on processes as the smallest equivalence
relation satisfying the rules shown in \cref{fig:SC}, where
$[Y/X]$ is a \emph{link substitution} that replaces $X$
with $Y$.
Each rule of \cref{fig:SC} assumes that both of its sides satisfy the Link
Condition. 
Two processes related by $\equiv$ are regarded as structurally equivalent
and are convertible to each other in zero steps.

\begin{figure}[t]
\hrule
\vskip-12pt
\medskip
\begin{gather*}
\shortintertext{Multiset rules:}\\[-18pt]
\textrm{(E1)}\quad \zero,P\equiv P\qquad
\textrm{(E2)}\quad P,Q\equiv Q,P\qquad
\textrm{(E3)}\quad P,(Q,R)\equiv (P,Q),R\\[-3pt]
\shortintertext{\hdashrule{\linewidth}{0.4pt}{2pt}}
\shortintertext{Renaming and structural rules:}\\[-18pt]
\textrm{(E4)}\quad P\equiv P[Y/X]\quad
\textrm{if $X$ is a local link of $P$}\\ % [3pt]
% \textrm{(E5)}& P \equiv P'& \Rightarrow& P,Q \equiv P',Q \\    
\textrm{(E5)}\>\dfrac{P \equiv P'}{P,Q \equiv P',Q}\qquad
% \textrm{(E6)}& P \equiv P'& \Rightarrow& \{P\} \equiv \{P'\} \\
\blue{\textrm{(E6)}}\blue{\>\dfrac{P \equiv P'}{m\mem{P} \equiv m\mem{P'}}}\\ % [18pt]
\shortintertext{\hdashrule{\linewidth}{0.4pt}{2pt}}
\shortintertext{Connector rules:}\\[-18pt]
\textrm{(E7)}\quad X\equals X\equiv \zero\qquad
\textrm{(E8)}\quad X\equals Y\equiv Y\equals X \\[0pt]
\textrm{(E9)}\quad X\equals Y,\ P\equiv P[Y/X]\quad
\textrm{if $P$ is an atom and $X$ is a free link of $P$} \\[0pt]
% \blue{\textrm{(E10)}\quad \{X\equals Y,\, P\}\equiv \{P\}, X\equals Y\quad
\blue{\textrm{(E10)}\quad m\mem{X\equals Y,\, P}\equiv X\equals Y,\, m\mem{P}\quad
% & \textrm{if $X$ is a free link of $P$ and $Y$ isn't so} \\
\textrm{if exactly one of $X$ and $Y$ is a free link of $P$}}
\end{gather*}
% \smallskip
\vskip-3pt
\hrule
\vskip6pt
\caption{Structural congruence on LMNtal processes and Flat LMNtal
  processes (black rules only), grouped into three categories.}\label{fig:SC}
\end{figure}
\begin{figure}
  \centering
  \includegraphics[width=0.65\linewidth]{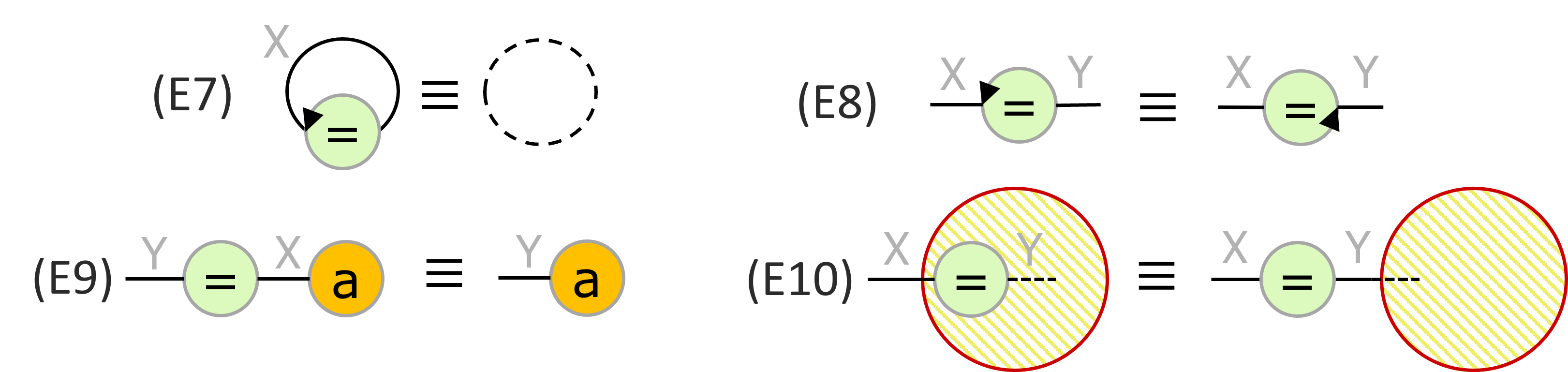}
  \caption{Connector rules illustrated.}
  \label{fig:SC-illustrated}
\end{figure}
As shown in \cref{fig:SC},
the rules can be divided into three groups.  
\begin{itemize}
\item The first group,
(E1)--(E3), is the standard characterization of molecules as multisets.
Thus we can unambiguously write parallel composition without parentheses.
\item
The second group, (E4)--(E6),
collects standard rules for renaming and congruence:
(E4) allows the renaming ($\alpha$-conversion) of local links, while
(E5)--(E6) are for making $\equiv$ a congruence.
Note that, in (E4), the link name
$Y$ cannot occur 
% free 
in $P$ for the Link Condition on $P[Y/X]$ to hold.
\item
The third group, (E7)--(E10), is concerned with connectors and forms
rules specific to LMNtal.
%
% (E7)--(E10) are 
(E7) says that a connector whose arguments are connected to each
other (forming a closed loop)
% joining the two endpoints of a link
% self-absorbed loop 
is equivalent to $\zero$.
(E8) expresses the symmetry of $\equals$.
(E9) is an absorption law of $\equals$, which says that a
connector can be absorbed by another atom (that can itself be 
a connector).
Because of the symmetry of $\equiv$, (E9) says that an atom can
emit a connector as well.
(E10) says that a connector can move across a membrane boundary
as long as it does not change
the number of free links of the cell.
\Cref{fig:SC-illustrated} illustrates these four rules.
\end{itemize}

As mentioned in \cref{sec:syntax}, structural congruence plays a key
role in ensuring the well-formedness of parallel composition.
% we assume that when we make parallel composition of two
% processes $P_1$ and $P_2$, they are $\alpha$-converted as necessary to
% observe the Link Condition:
%
When each of $P_1$ and $P_2$ satisfies the Link Condition but their parallel
composition $P_1, P_2$ does not, there must be a regular link occurring
twice in one and at least once in the other. Since the former
represents a local link, we can rename it by (E4) to restore the Link
Condition.

\begin{definition}[LMNtal graph]
An LMNtal process interpreted under this structural congruence is
called an \textit{LMNtal graph}.
\end{definition}

For Flat LMNtal, (E6) and (E10) become irrelevant, and if we assume
that (E1)--(E5) are implied by the words ``multisets'' and ``congruence'',
the only rules that really matter are (E7)--(E9).

While LMNtal allows us to express data structures more complex than
trees, it is important to provide concise syntax for standard data
structures.  For this purpose,
an abbreviation called \textit{term notation} was designed and
implemented at an early stage of language design and heavily used in
programming.
% It allows an atom $b$ without its final argument to occur as an
% argument of $a$ when these two arguments are interconnected by
% a regular link.
%
\begin{definition}[Term notation]\label{def:term-notation}
A process
\[ q(X_1,\dots,X_{k-1},Y,X_{k+1},\dots,X_m ),\,p(Z_1,\dots,Z_{n-1},Y)\quad
(1 \leq k \leq m,1 \leq n), \]
where \( Y \) is a regular link, can be written as 
\[ \quad
q(X_1,\dots,X_{k-1},p(Z_1,\dots,Z_{n-1}),X_{k+1},\dots,X_m). \qedhere \]%
\end{definition}
\noindent
The term notation allows
% As a special case, we allow 
$X\equals Y\pc~p(Z_1,\dots,Z_{n-1},Y)$, which
is equivalent to 
$p(Z_1,\dots,Z_{n-1},X)$ by (E9), to be written as 
$X\equals p(Z_1,\dots,Z_{n-1})$.

% Thus, the rule of Example~\ref{ex:append}
% can be written also in a term rewriting style as:
%
% \begin{verbatim}
%  Z0 = append(cons(A,X),Y) :- Z0 = cons(A,append(X,Y)).
% \end{verbatim}

\begin{example}
% For instance, 
$\texttt{app(A,B,C),}$ $\texttt{a(A),b(B)}$ can also be written as
$\texttt{C}\equals\texttt{app(a,b)}$
% This is 
because the former can be written as
$\texttt{app(a,B,C),b(B)}$ and then as
$\texttt{app(a,b,C)}$, which can be expanded to
$\texttt{C}\equals\texttt{X,}\,\texttt{app(a,b,X)}$ by (E9),
to which one can apply the term notation again to obtain 
$\texttt{C}\equals\texttt{app(a,b)}$. 
The last form can be interpreted as a term notation for a graph consisting of the first-order term $\texttt{app(a,b)}$ and its root link $\texttt{C}$.
\end{example}

% and \texttt{C=app(A,B)} represents the graph \texttt{app(A,B,C)}. 
% The latter 
This example shows that an $n$-ary constructor
(a.k.a. uninterpreted function)
can be represented by an $(n+1)$-ary LMNtal atom 
(a relation)
whose final argument stands for the
root link of the constructor.

\begin{example}
The term notation, combined with the standard list and operator
notations (we adopt those of Prolog), allows us to represent lists and
trees as in \cref{fig:list-tree-bag}.  For bags, the standard
convention for referencing them from outside is to terminate an access
link with a unary \texttt{+} (as in \cref{ex:philosophers}).
We provide a similar term notation for cells as in 
\cref{fig:list-tree-bag}.
\begin{figure}[t]
  \centering
  \includegraphics[width=0.6\linewidth]{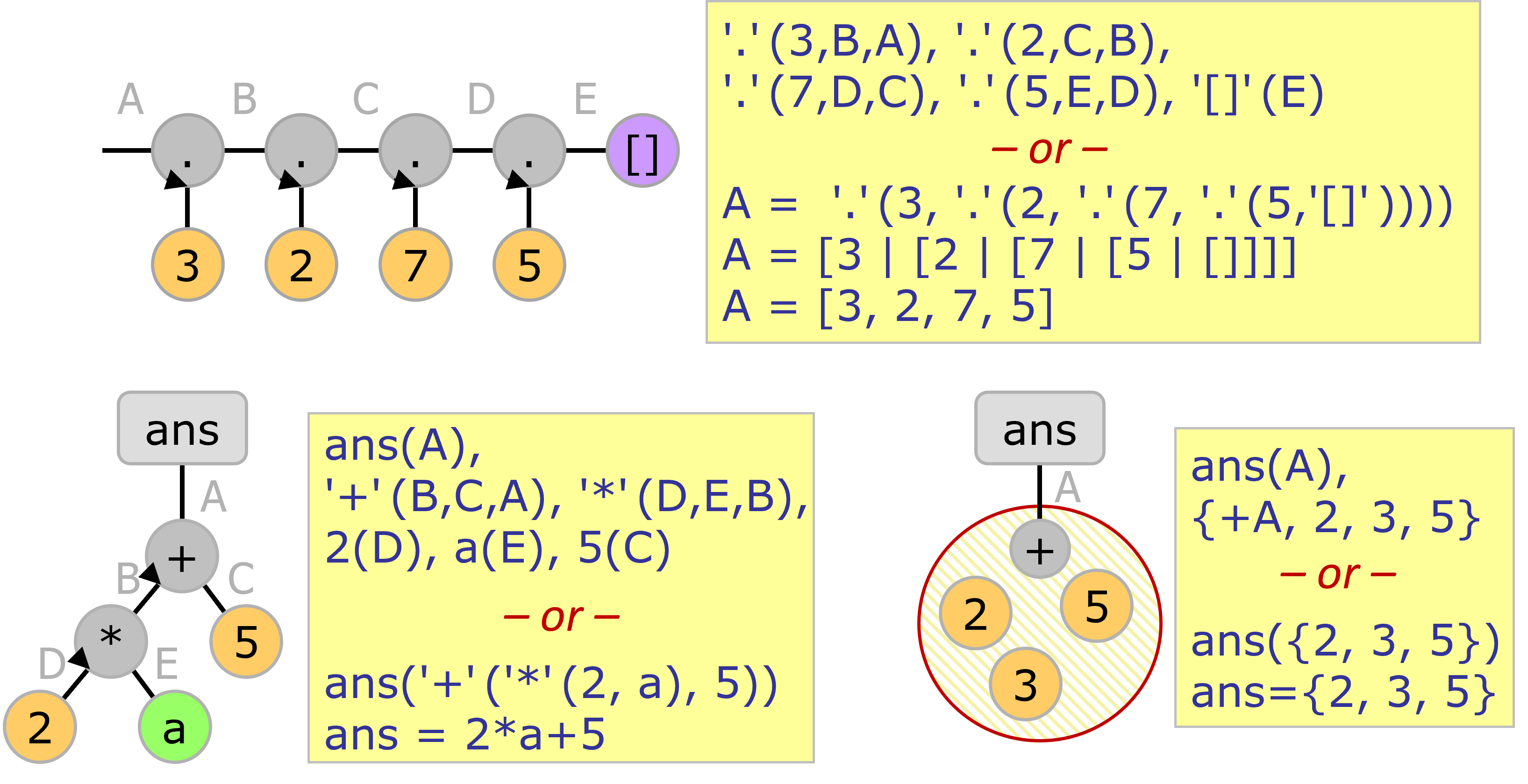}
  \caption{Lists, trees, and bags.  The root link may be open or
    connected to the ``owner'' of the structure.}
\label{fig:list-tree-bag}
\end{figure}
\end{example}

Whereas ordinary data structures have a single access point (root),
richer data structures often come with more than one access point.
\begin{example}
As shown in \cref{fig:portgraphs}, a difference list and
a skip list have two access points,
and a threaded tree has three access points.
\begin{figure}[t]
%  \centering
%  \includegraphics[width=0.5\linewidth]{fig/portgraphs.png}
%   \hbox to\hsize{%
  \centering
  \begin{subfigure}{0.2\linewidth}
  \raisebox{12pt}{\includegraphics[width=\linewidth]{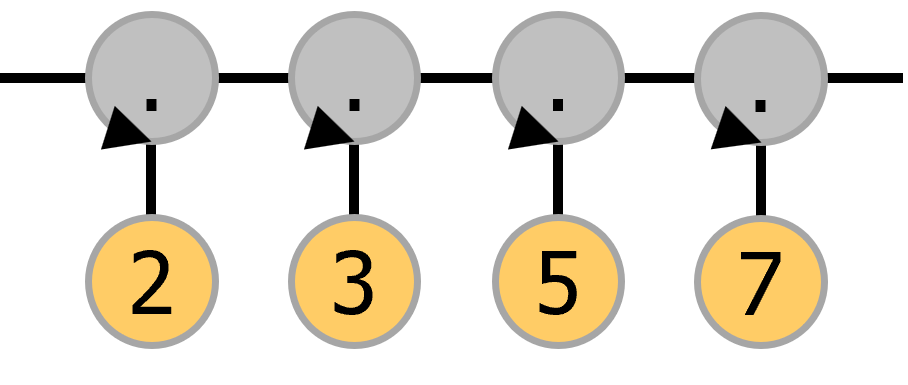}}
  \caption{difference list}
  \end{subfigure}
  \qquad
  \begin{subfigure}{0.215\linewidth}
  \raisebox{12pt}{\includegraphics[width=\linewidth]{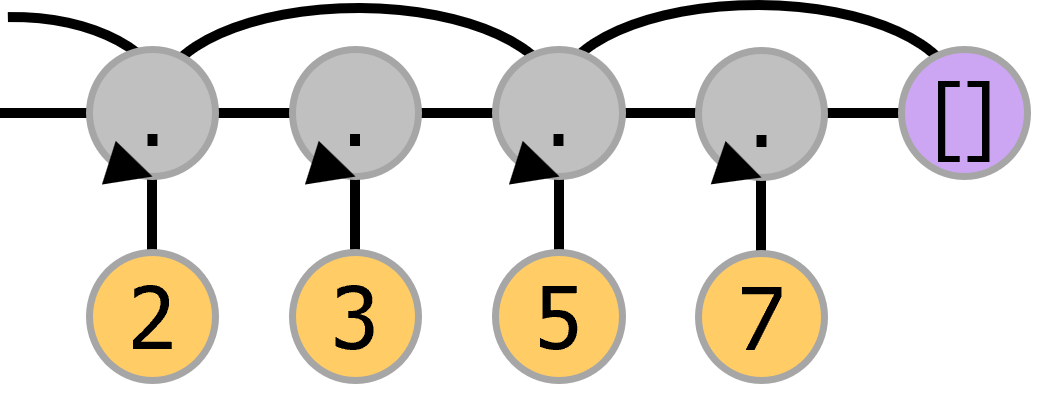}}
  \caption{skip list}
  \end{subfigure}
  \qquad
  \begin{subfigure}{0.165\linewidth}
  \includegraphics[width=\linewidth]{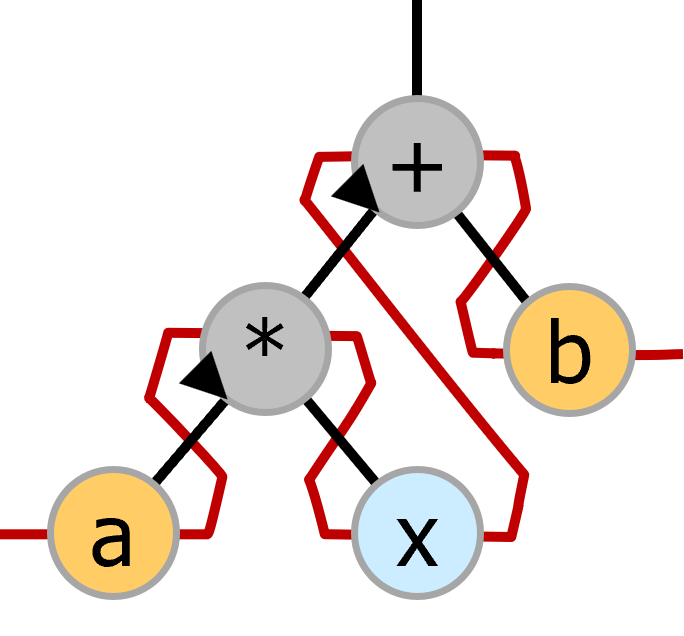}
  \caption{threaded tree}
  \end{subfigure}
  \caption{Port graphs with more than one root.}
\label{fig:portgraphs}
\end{figure}
\end{example}
Many programming languages handle them with a wrapper
record holding access points, but such unwrapping and wrapping incur
computational (or at least notational) overhead.

\begin{example}\label{ex:ordinary-graphs}
A standard technique for representing ordinary graphs (with nodes of
arbitrary degrees) is to use membranes.  \Cref{fig:standardgraphs}
shows two examples, one for edge-labeled directed (multi)graphs and the
other for node-labeled directed (multi)graphs.  For the former, the
edge direction is expressed by whether the edge is attached to
the first or the second argument of the \texttt{.} (period) atom holding
the edge label.  For the latter, the direction is expressed by the 
atom (\texttt{+} or \texttt{-}) attached to the edge's endpoints.
\begin{figure}[t]
%  \hbox to\hsize{%
  \hfil
  \begin{subfigure}{0.225\linewidth}
  \centering
  \raisebox{8pt}{\includegraphics[width=0.95\linewidth]{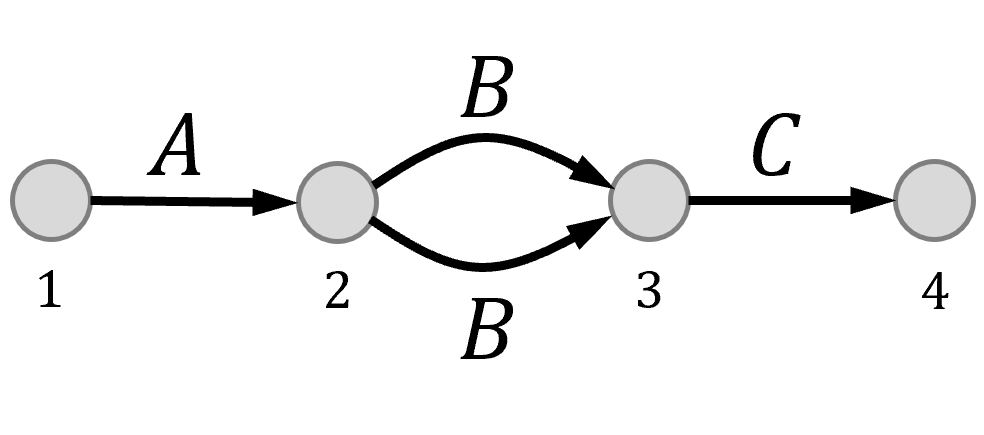}}
  \caption{an edge-labeled directed graph, redrawn from \cite[p.~86]{KoenigNPR18}}
  \end{subfigure}
  \hfil\hfil
  \begin{subfigure}{0.35\linewidth}
  \centering
  \includegraphics[width=\linewidth]{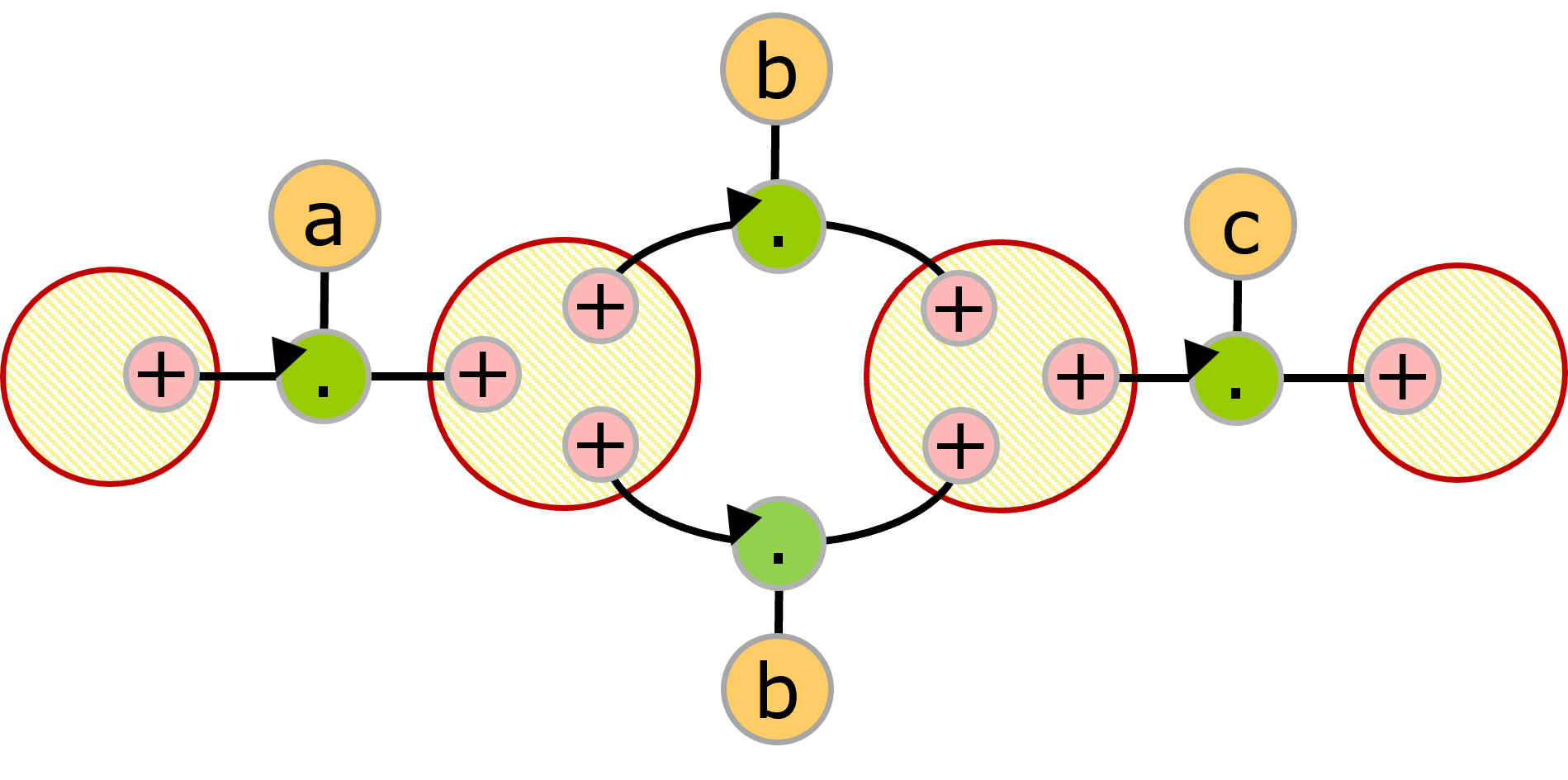}
  \caption{an LMNtal encoding of (a)}
  \end{subfigure}
  \hfil\hfil
  \begin{subfigure}{0.3\linewidth}
  \centering
  \raisebox{17pt}{\includegraphics[width=\linewidth]{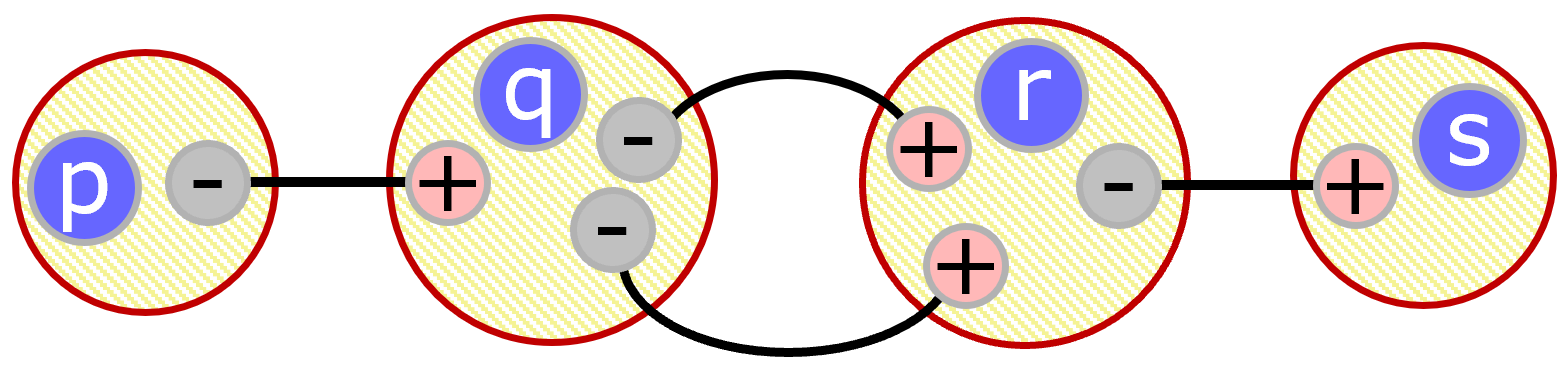}}
  \caption{an LMNtal encoding of a node-labeled directed graph}
  \end{subfigure}
  \hfil\null
  \caption{Representation of standard labeled graphs.}
\label{fig:standardgraphs}
\end{figure}
\end{example}

\subsubsection{Relation to graph isomorphism}

The design and implementation of LMNtal have been conducted under the
fundamental premise that LMNtal processes modulo structural congruence
adequately characterize hierarchical
port graphs, and we believe this has been
validated through a number of theoretical and practical outcomes over
the years.  Nevertheless, a natural question arises as to whether this
characterization coincides with port graph isomorphism from the
graph-theoretic viewpoint.
This question remained open for many years because, in order to define
port graph isomorphism, we first need to re-formalize LMNtal graphs
graph-theoretically, i.e., as a set of nodes, a set of links, and, for
full LMNtal, a set of membranes.  This
is not straightforward partly because LMNtal graphs are defined in a
very different style and partly because even Flat LMNtal graphs come
with a number of 
constructs not in ordinary graphs, such as ports, open links (half
edges), and
connectors.  Prior attempts to establish the connection between
structural congruence and graph isomorphism showed that this question
was more challenging and complex than it might look.
We finally decided to use Rocq to characterize both camps, i.e.,
syntax-directed characterization and graph-theoretic characterization,
and completed a proof that structurally equivalent processes are
isomorphic and vice versa for Flat LMNtal \cite{RocqPL,yamamoto2026}.

\subsubsection{Admissibility}

A somewhat surprising discovery made nearly two decades after the
initial language design is that two out of the ten rules of structural
congruence are admissible; that is, they can be proved using the rest
of the rules.  They are (E4) on link renaming and (E8) on the
symmetry of connectors, both well-motivated and hence considered essential
initially.
The admissibility was originally proved in the framework of
HyperLMNtal \cite{SanoBThesis,SanoPhD}, but the proof readily applies
to LMNtal, and the proof
has now been formalized using Rocq \cite{RocqPL,yamamoto2026}.

This means that our formulation of LMNtal (or Flat LMNtal) port graphs
essentially consists of eight (or six) structural congruence rules,
or just three (or two) when the first two categories of
\cref{fig:SC} are implicitly assumed.

\subsubsection{Node-free loops}

Of the ten rules of structural congruence, perhaps the importance of
(E7) is less clear than the others.  Indeed, in our experiences with LMNtal
programming, we have not encountered programs for which (E7) matters.
We can think of $X\equals X$ of (E7) as an LMNtal notation for
\textit{closed wires} or \textit{(node-)free loops} 
\cite{Traldi10} that are allowed in
some graphical formalisms such as compact closed categories and traced
monoidal categories \cite{Abramsky05CALCO} and the ZX-calculus
\cite{Backens_2015}.
Those formalisms differ as to whether closed wires are regarded as
removable garbage or are given some meaning (like scalars).  If our
future study of LMNtal explores connections to those related
formalisms, we may drop (E7) from the core calculus.

\subsection{Reduction Relation}\label{sec:RR}

Computation proceeds by rewriting processes using rules
collocated in the same ``place'' of the membrane hierarchy.
We define the reduction relation $\reduces$ 
as the smallest relation satisfying the rules in \cref{fig:RR}, again
categorized into three groups.
\begin{figure}[t] 
\hrule
\vskip-12pt
\medskip
\begin{gather*}
\shortintertext{Structural rules:}\\[-15pt]
\textrm{(R1)}\>\dfrac{P \reduces P' }{P,Q \reduces P',Q}\qquad
\blue{\textrm{(R2)}\>\dfrac{P \reduces P' }{m\mem{P} \reduces m\mem{P'}}}\qquad
\textrm{(R3)}\>\dfrac%
{Q\equiv P\quad P \reduces P' \quad P'\equiv Q'}{Q \reduces Q'}\\[2pt]
\shortintertext{\hdashrule{\linewidth}{0.4pt}{2pt}}
\shortintertext{\blue{Connector rules:}}\\[-18pt]
\blue{\textrm{(R4)}\quad
m\mem{X\equals Y, P} \longrightarrow X\equals Y,\,m\mem{P}
\quad\textrm{if $X$ and $Y$ occur free in $m\mem{X\equals Y, P}$}}\\[0pt]
\blue{\textrm{(R5)}\quad
X\equals Y,\,m\mem{P} \longrightarrow m\mem{X\equals Y, P}
\quad\textrm{if $X$ and $Y$ occur free in $P$}}\\[-3pt]
\shortintertext{\hdashrule{\linewidth}{0.4pt}{2pt}}
\shortintertext{Rewrite rule application:}\\[-18pt]
\textrm{(R6)}\quad
% {\strut \over {
T\blue{\theta}, (T\reactop U) \reduces U\blue{\theta}, (T\reactop U)%
%%%     \quad \textrm{($T\theta$ doesn't contain $\equals$ in its
%%%     non-rule part)}
\end{gather*}
\vskip-3pt
\hrule
\vskip6pt
\caption{Reduction relation on LMNtal processes and Flat LMNtal
  processes (black rules and symbols only).}\label{fig:RR}
\end{figure}

The first group, (R1)--(R3), consists of standard structural rules
found in process calculi such as CCS.
(R1) says that reductions can proceed concurrently 
based on local reducibility conditions.  
This allows fine-grained concurrency and a potential for parallel reduction.
%
% Note that the right-hand side of $\reduces$ must
% observe the Link Condition on processes.
%
(R2) says that computation within a cell can proceed independently of
the exterior of the cell.  
Note that a cell $m\mem{P}$ is able to evolve autonomously only if $P$
contains its own set of rules or an inner cell that can evolve
autonomously.  Otherwise, computation is to be controlled by rules
outside the cell.
(R3) incorporates structural congruence into the reduction relation.

The second group, (R4) and (R5), deals with the interaction between
connectors and membranes.
(R4) says that, when a connector within a cell connects two links
coming from outside, the cell can expel the connector.
(R5) says that, 
when a connector connects two links entering the same cell,
the connector itself can enter that cell.
To put it differently, connectors in (R4) and (R5) explicitly
represent the paths of the links, and these rules ``yank'' them in one step.

% Note the difference between (E10) and (R4) and (R5).  

Let us explain why (R4) and (R5) are treated as reduction whereas
(E10) is treated as equivalence.
Whereas (E10) does not change the topology (structure)
of a hierarchical graph, including the number of free links of any
cell, (R4) and (R5) change the topology by reducing the number of free
links of a cell by two.
If (R4) and (R5) were given as equivalence rather than reduction,
the notion of free links of a cell would become ill-defined.
In contrast, (E10) must be given as equivalence, because giving
it as reduction would introduce divergence:
% \cite{LMNtal-semantics}:
\[
\begin{array}{lllll}
\texttt{\{a(X)\}, b(X)}&\equiv&\texttt{\{a(X)\}, X}\equals\texttt{Y, b(Y)}\\% [-4pt]
\multicolumn{2}{r}{\reduces}&\texttt{\{a(X), X}\equals\texttt{Y\}, b(Y)}\\% [-4pt]
&\equiv&\verb|{a(Y)}, b(Y)|.
\end{array}
\]
% 
% \verb|{a(X)}, b(X)|
% \ \equiv\
% \verb|{a(X)}, X=Y, b(Y)|
% \ \reduces\
% \verb|{a(X), X=Y}, b(Y)|
% \ \equiv\
% \verb|{a(Y)}, b(Y)|
% $$

One may also wonder whether (E10), (R4) and (R5) are necessary at all.  
Whereas connectors are essential to express algorithms (see
\cref{ex:append}), our design principle was that they are supposed to
eventually disappear by (E9) or (E7).
(E10), (R4) and (R5) serve to promote the absorption.
The only connectors that cannot be absorbed are those connecting two
free links: The simplest example is a single-atom process
$\texttt{X}\equals\texttt{Y}$.
Still, there have been occasional discussions on whether to
incorporate (R4) and (R5) into the reduction relation.
An alternative design choice would be to ``downgrade'' (R4) and (R5)
from the core semantics to a standard library which can be omitted
when not necessary.

(R6) is the principal reduction rule of LMNtal.  
The substitution $\theta$ is to represent
what process (or set of rules)
has been received by each process context (or rule context),
respectively, and 
what multiset of atoms each aggregate represents.  We defer the details to
\cref{sec:guard}.
For Flat LMNtal, which does not require $\theta$, (R6) is simplified to
\[
\textrm{(R6$'$)} \quad\displaystyle
%  P^\flat, (P^\flat\react Q^\flat) \reduces Q^\flat, (P^\flat\react Q^\flat).
T, (T\reactop U) \reduces U, (T\reactop U).
\]
Thus, Flat LMNtal is an extremely lean formalism, both syntactically
and semantically.

Note that a reduction with (R6$'$) preserves the Link Condition.
Links in $T\reactop U$ satisfying the Link Condition can be
categorized into
\begin {enumerate}
\item those occurring once in $T$ and once in $U$ (inherited links),
\item those occurring twice in $T$ (consumed links), and
\item those occurring twice in $U$ (produced links).
\end{enumerate}
We only need to pay attention to inherited links.  The reduction may
change the port to which an inherited link is attached, but it does not
violate the Link Condition.

It is important to note that, unlike many other computational models
and programming languages, (R6$'$) for one-step rule application does
not require the notion of substitution to perform matching, because
connectors and structural congruence (E4) and (E9), used with (R3), provide
necessary mechanisms.
Let us see how they handle graph matching using a less
obvious example that involves an alias:
\begin{example}
An atom $\texttt{p(A,A)}$ can be rewritten to $\texttt{q(A,A)}$ by the rule
\[ \texttt{p(X,Y) :- q(X,Y).} \]
Although we have no rules for
renaming or instantiating rewrite rules, 
% 
% the rule cannot be $\alpha$-converted to
%
% \[ \texttt{p(A,A) :- q(A,A)}, \]
%
$\texttt{p(A,A)}$ can be converted by using (E9) several times to obtain the
expected result as
%
% \begin{array}[b]{lllll}
%
\newcommand{\EQUIV}{\ensuremath{{}\equiv{}}}
\newcommand{\EQUALS}{\ensuremath{{}\equals{}}}
\newcommand{\REDUCES}{\ensuremath{{}\reduces{}}}
\begin{alltt}
      p(A,A) \EQUIV  p(X,A),\ X\EQUALS{}A  \EQUIV  p(X,Y),\ X\EQUALS{}A, Y\EQUALS{}A
      \(\reduces\)  q(X,Y),\ X\EQUALS{}A,\ Y\EQUALS{}A  \EQUIV  q(X,A),\ X\EQUALS{}A  \EQUIV  q(A,A).
\end{alltt}
% \end{array}
%
Note that this technique does not work directly
for a redex \texttt{p(Y,X)} under the rule
$\texttt{p(X,Y)}\react\texttt{q(X,Y)}$,
when the \texttt{X} and/or \texttt{Y} of the redex
are ``globally free'' links (rather than
links connected to somewhere else that can be renamed).  Our
solution is to regard globally free links as local links connected to
unary atoms named \texttt{'X'} and \texttt{'Y'}, which is exactly how
our implementation handles open graphs
and is in line with the use of boundary vertices found in other
formulations of graph transformation (\cref{sec:rewrite-rules}).
\end{example}

\section{High-level Graph Operations}\label{sec:graph-operations}

Having introduced the core calculus, we move on to the second
important topic, namely language constructs for high-level graph
operations such as the cloning and deletion of subgraphs (or \textit{redexes})
identified by subgraph matching, without which
%
% Language support for these operations is important because 
% Without them, 
one would have to express these operations by means of small-step
graph traversal.

\subsection{Guards and Typed Process Contexts}\label{sec:guard}

% We extend the template $T$ of a rule 
% with wildcards of the form 
% $\pcarg{p}{X_1,\dots,X_m}$, where $\pcvar p$ 
% stands for some graph with (exactly) $m$ free links called \textit{root links}
% of the graph.

To express high-level graph operations, we use process contexts which
act as wildcards representing subgraphs consisting of 
% possibly
arbitrarily many atoms and links.

We extend the syntax of a rule with a guard as:
\[
T\react G \commit T,
\]
where the \textit{guard} $G$ 
% (followed by the `$\commit$')
is used to specify side conditions of rewriting.                                 
$G$ is a comma-separated list of conditions of the form 
$\atom{\textit{cond}}{a_1,\dots,a_n}$,
which can be used to specify the \textit{type} of 
% $\pcvar p$, i.e.,
% $\pcargb{p}{X_1,\dots,X_m}{A}$, i.e.,
$\pcarg{p}{X_1,\dots,X_m}$, i.e.,
what shape $\pcvar p$ may take.  For instance, 
$\atom{\texttt{int}}{\pcvar\texttt{p}}$ provided by our implementation states
that $\pcarg{\texttt{p}}{\texttt{X}}$ matches any unary integer atom 
\texttt{1(X)}, \texttt{2(X)}, \texttt{3(X)}, \dots\ .

A process context whose shape is specified by a guard is called a
\textit{typed process context}.  The terminology may sound a bit odd,
but it was designed as a variant of (untyped) process context
representing ``the rest of the content of the enclosing membrane''
(hence the name ``context'').
Whereas untyped process contexts are \textit{hierarchy-based wildcards},
typed process contexts are \textit{connectivity-based wildcards}.

For the case $m=1$, which is the case with most typed process contexts,
we adapt the term notation 
(\cref{def:term-notation}) and allow
\[\atom{q}{X_1,\dots, X_{k-1},Y,X_{k+1},\dots,X_m},\pcarg{p}{Y}\]
to be written as 
\[\atom{q}{X_1,\dots,X_{k-1}, \pcvar p,X_{k+1},\dots, X_m}.\]

\begin{example}
% For instance, 
The rule
% $\texttt{a(X),}\$ \texttt{k[X]:-} \texttt{int(}\$\texttt{k)}
% \texttt{|} \texttt{b(Y),}\$\texttt{k[Y],c(Z),}\$\texttt{k[Z]}$,  
%
$$%
 \texttt{a(X),\$k[X]} \react
 \texttt{int(\$k)}\commit \texttt{b(Y),\$k[Y],c(Z),\$k[Z]},$$
which can be abbreviated to 
% $\texttt{a(} \$ \texttt{k) :-} \texttt{int(} \$ \texttt{k)} \texttt{|} 
% \texttt{b(}\$\texttt{k),} \texttt{c(} \$ \texttt{k)}$, 
\textup{$$%
  \texttt{a(\$k)} \react \texttt{int(\$k)} \commit \texttt{b(\$k),c(\$k)},$$}%
denotes a set of rules

% \begin{center}
\noindent\hfill
\begin{tabular}[b]{@{}l@{}}
\textup{$\texttt{a(1)}\react\texttt{b(1), c(1)}$},\\ 
\textup{$\texttt{a(2)}\react\texttt{b(2), c(2)}$},\\
\textup{$\texttt{a(3)}\react\texttt{b(3), c(3)}$},\\
\dots\ \textrm{(and for any integer arguments).}
\end{tabular}\hfill\qedhere
% \end{center}
%
% where 
% \textup{$\texttt{int(\$k)}$} specifies the type of the wildcard 
% \textup{$\texttt{\$k}$}.
\end{example}

\noindent
% To put it differently, 
Thus, a rule with a wildcard can be regarded as a
\textit{rule scheme} representing a possibly infinite set of rules
without a guard (which we call \textit{instances} of the rule scheme).  
\footnote{By abuse of notation, we have allowed this to be written also as 
``$\texttt{a(K)}\react\texttt{int(K)}\commit\texttt{b(K),c(K)}$'',
but each occurrence of $\texttt{K}$ with a guard constraint
\texttt{int(K)} 
% in the head and the body 
should not be
interpreted as a regular link but as a link connected to
a distinct unary atom 
% (with distinct root links) 
holding the same integer value.}

Typed process contexts are extensively used in programming.
Here we give two examples that convey the basic ideas,
leaving an extensive list to \cite{InuiJSSST} and 
the design principles to \cite{LMNtal-Kudo}.
% (contains many practical additions)

\begin{itemize}
\item A binary relation \texttt{<} is regarded as a subtype of 
  $\texttt{int}\times\texttt{int}$.
%  pairs of integers.
% (to be more precise, integer expressoins).
  For example, $\pcvar\texttt{i}\mathop{\texttt{<}}\pcvar\texttt{j}$
  allows instantiating $\pcvar\texttt{i}$ and
  $\pcvar\texttt{j}$ in the rule to integers $i$ and $j$ such that
  $i<j$, thus implying $\atom{\texttt{int}}{\pcvar\texttt{i}}$ and 
  $\atom{\texttt{int}}{\pcvar\texttt{j}}$.
      
\item Many programming tasks require identifying the connected
  subgraph with a given root (entry) link.
For a wildcard \textup{$\pcarg{g}{L}$},
% the condition 
\textup{$\texttt{ground(}\pcvar g \texttt{)}$} states that 
\textup{$\pcarg{g}{L}$} stands for a connected graph (with exactly one
free link $L$)
% by the above definition of wildcards
obtained by traversing links starting from the root $L$.
Another view of \textup{$\texttt{ground(}\pcvar g \texttt{)}$} is that
\textup{$\pcarg{g}{L}$} stands for a subgraph obtained from the
whole graph by cutting the root $L$. 

Once a connected subgraph is captured by \textup{$\pcarg{g}{L}$}, one
can clone or remove it in the RHS of the rule.
\end{itemize}

% The type \texttt{ground}, developed in early days of LMNtal, was
% generalized to \texttt{hlground} in HyperLMNtal, a hyperlink
% extension of \texttt{ground}.

\begin{example}\label{ex:GCD}
The following expresses Euclid's algorithm for computing the GCD of two
natural numbers connected to \texttt{m} and \texttt{n}
(which mimic variable names of imperative languages).
\begin{alltt}
  m=20, n=8.
  m=$x, n=$y :- $x>$y | m=$x-$y, n=$y.
  m=$x, n=$y :- $x<$y | m=$x, n=$y-$x.
\end{alltt}
Note that the rules are based on the reaction between two numbers
and use no procedure or function names.

We can make an improvement by giving two numbers the same
name \texttt{n} as:
\begin{alltt}
  n=20, n=8.
  n=$x, n=$y :- $x>$y | n=$x-$y, n=$y.
\end{alltt}
which shows how symmetry helps simplification.  To our knowledge, no
standard programming languages allow two variables in the same scope
to have the same name.
%
% Another advantage of this symmetric version is that it
% computes the GCD of arbitrarily many numbers.
\end{example}

Whereas typed process contexts described above are all predefined
ones, a recent
extension allows user-defined typed process contexts, as will be
described in \cref{sec:pattern}.

\subsection{Language Constructs for Membranes}\label{sec:cloning}

Membranes were introduced to LMNtal to represent and handle
disconnected graphs including multisets.  They can be nested to
represent hierarchical structures, in which case a
membrane\footnote{We use the terms \textit{membranes} and
\textit{cells} interchangeably when no confusion arises.} can be
thought of as a collection of items possibly with free links, which is
sometimes referred to as a \textit{superatom} \cite{LMNtal}.

Another feature is localized computation, realized by rewrite
rules inside membranes (called \textit{active membranes}).
% Active membranes are considered more heavyweight than
% rule-free (passive) membranes.
% considered lightweight.

The above two features of membranes involve two language design
issues, which will be described below.

\subsubsection{Membranes for graph operations}\label{sec:membranes}

For membranes used to group disconnected graphs,
the necessary operations are (i) membrane creation, 
(ii) matching between a membrane redex and a membrane template in the LHS, and
(iii) operations on the matched membranes in the RHS, including
cloning, migration, fusion and deletion.
Untyped process contexts were introduced to handle (ii) and (iii).

Since LMNtal is a formalism based on explicit management of links
attached to (ports of) atoms and crossing membranes, an untyped
process context also handles its free links, represented either as 
\begin{itemize}
\item 
$\pcarg{p}{X_1,\dots,X_m}$ that matches ``the rest of a membrane whose
free links are exactly $X_1,\dots,X_m$'' or 
\item
$\pcargb{p}{X_1,\dots,X_m}{\fvstar A}$ that matches ``the rest of a
membrane whose free links are $X_1,\dots,X_m$ and zero or more additional
ones captured by the `bundle' $\fvstar A$''.
\end{itemize}
Upon successful matching, a bundle represents an arbitrary number of
free links.  No problem arises if they are simply 
% inherited by 
passed to the RHS
of the rule in the sense that they retain their original connection
to the surrounding context of the redex (not to be confused with
process contexts),
%
% wihtout cloning or deletion, 
but when the process context is cloned or deleted, the number of free links
may increase or decrease, respectively, which means that we must
appropriately interface between the RHS subgraph and 
the surrounding context.
% of this rewriting.
%
Aggregates, which represent a multiset of atoms whose multiplicity is
$|\fvstar A|$, were introduced for this purpose.

\begin{example}
\Cref{fig:cloning} depicts how a cell with an arbitrary number of free
links is cloned or deleted using copying atoms (\texttt{cp}) or
terminating atoms (\texttt{rm}) by the following rules that use aggregates:
\begin{alltt}
  cp(S,S1,S2), \{+S, $p[|*P]\} :-
    \{+S1, $p[|*P1]\}, \{+S2, $p[|*P2]\}, cp(*P,*P1,*P2).\smallskip
  rm(S), \{+S, $p[|*X]\} :- rm(*X).\qedhere
\end{alltt}

\begin{figure}
  \centering
  \begin{subfigure}{0.45\linewidth}
  {\includegraphics[width=\linewidth]{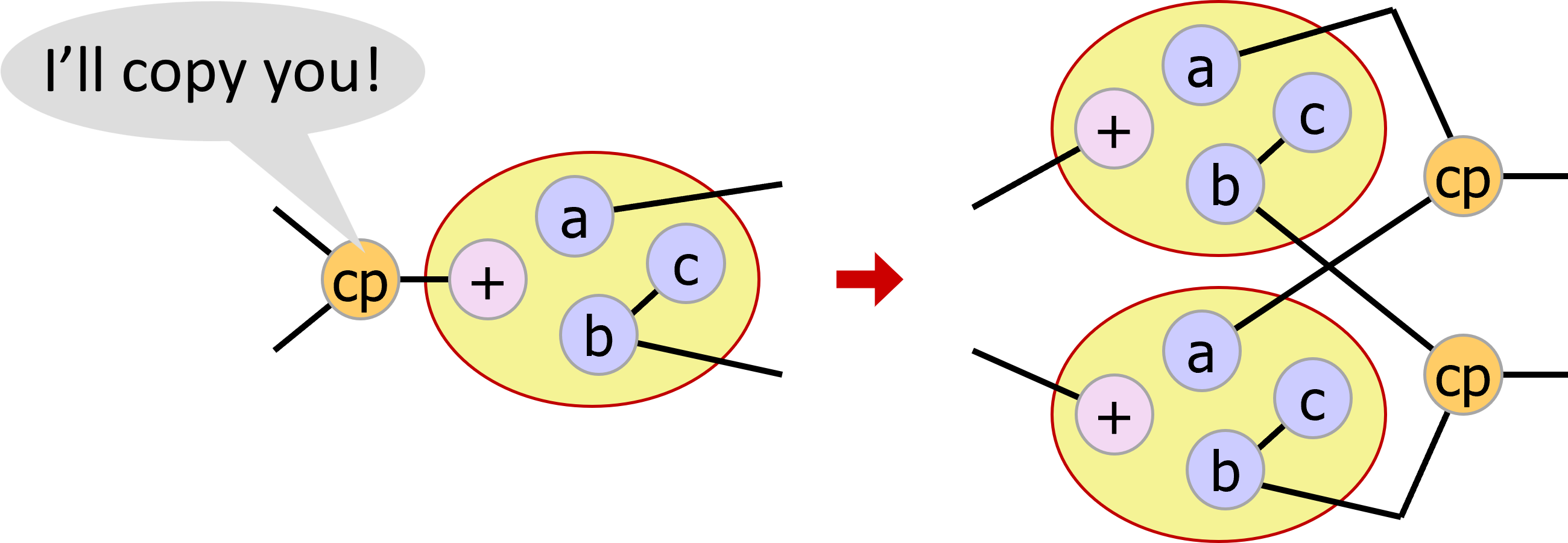}}
  \caption{cloning}
  \end{subfigure}
  \qquad
  \begin{subfigure}{0.45\linewidth}
  \raisebox{12pt}{\includegraphics[width=\linewidth]{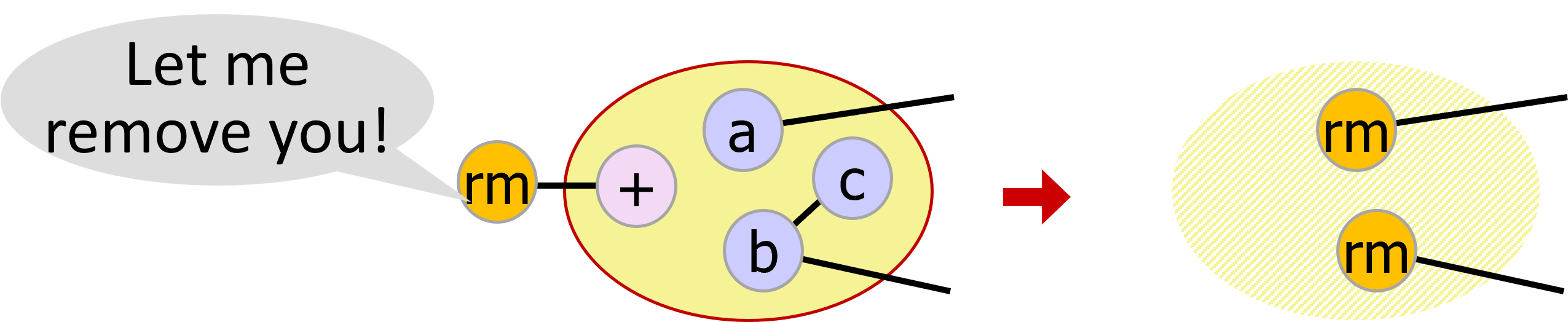}}
  \caption{deletion}
  \end{subfigure}
%  \medskip
\caption{Cloning and deletion of cells with arbitrary numbers of free links.}
\label{fig:cloning}
\end{figure}
\end{example}

% This feature is best understood with examples; 
We used this feature in a
fundamental manner in our encoding of the ambient calculus 
\cite{LIX} and proof net normalization of linear logic
\cite{PADL2025} (\cref{sec:proofnets}),
which demonstrate the significance of aggregates as a language construct.
In \cite{PADL2025}, the notion of aggregates has been extended to be
able to represent a multiset of non-atomic subgraphs to achieve more
straightforward encoding.

% Applications: 
% 
% -- PL context: creation of local names

\subsubsection{Membranes for localized computation}\label{sec:localized}

For membranes for localized computation, we need to be able to detect
the stability (quiescence) of reduction in order to pass the result
to the next phase of the program.  Without such a
construct, a program cannot read out the result of rewriting
from within the program.

A construct called a \textit{stability flag} was therefore introduced in the
early stage of our development.

\begin{definition}[Stability flag]
We allow a cell $m\mem{P}$ in the LHS of a rule to be suffixed by a
slash \texttt{/} as $m\mem{P}\texttt{/}$.
A suffixed cell in the LHS can only match a cell that cannot be
reduced further, i.e., 
\[
\dfrac{P \centernot\reduces}{m\mem{P} \equiv m\mem{P}\texttt{/}}\qquad
\]
which allows the irreducible cell to acquire a stability flag in zero steps.
\end{definition}

% active membranes

\begin{example}\label{ex:GCD2}
The second program of \cref{ex:GCD} can be wrapped in a membrane
to extract the GCD upon quiescence of the membrane.
\begin{alltt}
  \{ n=20, n=8.
    n=$x, n=$y :- $x>$y | n=$x-$y, n=$y. \}
  \{ n=$x, $p[] \}/ :- int($x) | gcd = $x.
\end{alltt}
Note that, by providing more initial numbers in the membrane,
this program computes the GCD of arbitrarily many 
numbers.
\end{example}

\subsection{Graph Pattern Definition}\label{sec:pattern}

We briefly mention a recent extension to
typed process contexts that allows user-defined types 
specified by
% whose types are defined by 
context-free grammars that can be
considered as a small fragment of LMNtal.  This extension is called
\textit{CSLMNtal} \cite{Nara2014}, where CS means it allows one to
write context-\textit{sensitive} patterns in the LHS of a rule
(using contexts defined by context-\textit{free} grammars).

\begin{example}
% For example, 
The type of difference
lists  (d-lists, a.k.a. list segments) 
can be defined in CSLMNtal as follows:
\begin{verbatim}
  typedef dlist(T,H) {
    H = T.
    H = '.'(A,B) :- dlist(T,B).
  }
\end{verbatim}
This corresponds to an LMNtal program
\begin{verbatim}
  dlist(H,H) :- .
  dlist(T,H), '.'(A,B,H) :- dlist(T,B).
\end{verbatim}
which, given a difference list whose head and tail
% $T$ and head $H$ 
are connected to a binary atom \texttt{dlist}, reduces it to $\zero$.
\end{example}

\begin{example}
The \texttt{dlist} type above can be used to express exchange sort that
allows the swapping 
of non-adjacent elements of a list whose root is connected to \texttt{sort}:
%
% sort($d1:dlist[’.’($n, $d2:dlist[’.’($m, T)])
% | $n > $m :- sort($d1[’.’($n, $d2[’.’($m, T)]).
%
% sort(H), $d1[M,H], ’.’($n,$d2[’.’($m,T),M]) :- dlist($d1), dlist($d2) |
%
\begin{verbatim}
  sort(H), $d1[L,H], '.'($m,M,L), $d2[N,M], '.'($n,T,N) :-
    dlist($d1), dlist($d2), $m > $n |
    sort(H), $d1[L,H], '.'($n,M,L), $d2[N,M], '.'($m,T,N).
\end{verbatim}
%
% sort($d1[’.’($n,$d2[’.’($m,T)])]) :-
%
This program searches for a list linked from \texttt{sort}, followed
by a d-list \texttt{\pcvar d1}, followed by an element \texttt{\pcvar m},
followed by another d-list \texttt{\pcvar d2}, followed by an element
\texttt{\pcvar n}, such that $\texttt{\pcvar m}>\texttt{\pcvar n}$,
and swaps \texttt{\pcvar m} and \texttt{\pcvar n}.
The two contexts, \texttt{\pcvar d1} and
\texttt{\pcvar d2}, ensure that $\texttt{\pcvar m}$ and $\texttt{\pcvar
n}$ are elements reachable from \texttt{sort} and appear in this
order.
% , and that the whole pattern is a d-list.
\end{example}

We have already designed and implemented the necessary intermediate
instructions in our virtual machine and designed the intermediate
code, while extending a compiler for CSLMNtal is under way.
Given that the context patterns normally remain unchanged
after each reduction step, the challenge is
to avoid repetitive pattern matching
by memoizing the results of previous matching and reusing them
\cite{Nara2014,Shirai2023}.

% -- an application of grammar-based graph types \cite{PPDP2024}

\section{Implementation Overview}

\begin{table}[t]
  \centering
  \begin{tabular}{lllrl}
  \toprule
  Tool        & Since & Language & Size  & Role \\
  \midrule
  LMNtal-Java & 2002 & Java     & 30kLOC & compiler + runtime with FLI \\
  Unyo-Unyo   & 2006 & Java     & 16kLOC & execution visualizer \\
  SLIM        & 2007 & C++      & 34kLOC & faster runtime with model checker \\
  LaViT       & 2008 & Java     & 27kLOC & IDE with state-space visualizer \\
  Graphene    & 2014 & Scala    & 2kLOC  & 2nd-generation execution visualizer \\
  \bottomrule
  \end{tabular}
  \caption{Toolchain overview.  SLIM was originally developed in C and
  then migrated to C++.}
  \label{tab:impl-overview}
\end{table}

We believe that it is very important to build an almost full-fledged
implementation of a newly designed language at its early design stage.
It provides designers with a constructive understanding of the
language, points out oversights in language design, helps us to
distinguish kernel constructs that require hard-wired support from
those that can be implemented on top of the kernel, enables us to
accumulate programming experiences, and reminds us of language
features not essential in theory but important in practice.

The basic design of LMNtal started in 2002 in pursuit of a ``unifying
structure'' (\cref{sec:prehistory}) that integrates data structures and
process structures.  Almost in parallel, prototype implementations
were developed in Java and Ruby.  Several subtleties, mostly resulting
from the hierarchical nature of the language, were identified and
resolved in the course of revisions.  This led to the first
full-fledged implementation in Java, now called LMNtal-Java and 
described in detail in \cite{MurayamaJSSST}.
This involved the design of another important language, i.e., the
intermediate language of what is now called the LMNtal Virtual Machine (VM),
designed from scratch and still serving as the interface between the
compiler and runtime layers.  All those efforts were made with
a number of student collaborators (a majority of them being MSc
candidates and undergraduates proceeding to MSc).

\Cref{tab:impl-overview} shows the current components of our
toolchain.  
For a graph rewriting language, visualization of evolving graphs was
particularly desirable, which led us to develop Unyo-Unyo, an animated
graph visualizer.

The originally intended applications of LMNtal included wide-area
distributed computing expressed as active membranes communicating with
links, and one of the challenges of LMNtal-Java was to provide the
algorithmic basis of asynchronous, concurrent execution of
communicating membranes \cite{MurayamaJSSST}.

Although LMNtal-Java worked very well, our team wanted to have a more
lightweight implementation of the LMNtal runtime, since a single atom
implemented using standard Java data structures cost several
hundreds of bytes and a membrane almost a kilobyte.  This led to the
design and implementation of a new runtime in C, called SLIM
\cite{ishikawa2008slim} (Slim LMNtal Implementation).

At the same time, our research focus started to shift from concurrent
and distributed programming to modeling and verification (model
checking) of diverse systems expressed using graphs and multisets.

Shortly after SLIM became operational, student collaborators started
to build a ``non-deterministic execution mode'' into SLIM, which
constructs the state space of a given program.  This mode was then reviewed
(to ensure thread safety) and extended to an LTL model checker that
allows multi-core execution \cite{Gocho2011}.

Then one of the student collaborators built LaViT (LMNtal Visual
Tool), an IDE (Integrated Development Environment) that allows the
visualization and browsing of state spaces of programs
\cite{AyanoJSSST,ICTAC}.

Meanwhile, we decided to add hyperlinks to LMNtal and extended
it to HyperLMNtal \cite{HyperLMNtal}.
HyperLMNtal is supported by our second-generation graph rewriting
visualizer, Graphene.

All these projects were conducted in close collaboration with
students, where smart students spontaneously acted as 
chief programmers,
% and organized teams, 
organized annual camps, maintained
repositories (Google Code until 2014 and then GitHub), and so on.
In particular, continuous integration (CI) enabled newcomers to our
team to safely manipulate and extend large and complex software like
the LMNtal compiler and SLIM.  Pair programming also worked
effectively to pass on ideas and techniques from experienced
developers to newcomers.

\subsection{Compiler and Virtual Machine}

As mentioned, the compiler of LMNtal-Java, still actively maintained
and used, established the interface with the runtime.
The details of the intermediate code are explained in
\cite{MurayamaJSSST}, but probably the best way to learn it
is to run the compiler with very simple LMNtal programs and then with
gradually more complex ones, which was the standard practice of the
newcomers to the team, who quickly learned how to play with, optimize,
and extend it.  Here we give a brief overview of the intermediate code.

The basic operations of (sub)graph matching and rewriting can be
divided into the following:
\begin{enumerate}
\item\label{enum:searching}
      searching for atoms and membranes that serve as the starting
      point of matching, 
\item following links to access adjacent atoms or membranes,
\item\label{enum:checking}
      checking the (in)equality of atoms and membranes accessed,
  possibly causing failure and backtracking,
\item constructing new graph elements, possibly reusing existing ones, and
\item control such as exiting and failing.
\end{enumerate}

The failure of checking instructions (\cref{enum:checking})
or searching instructions (\cref{enum:searching}) may cause
backtracking to preceding \textit{iterative instructions}, such as
\texttt{findatom} for atoms, which find alternative atoms or
membranes (if any) and succeed again, or continue backtracking (otherwise).
We call this a \textit{failure-driven loop}.

The intermediate data during matching and rewriting are held in an
array of virtual registers which are managed in the SSA (static single
assignment) manner.

The code for the rewrite rules located in the same place of the
membrane structure (where we assume a \textit{global root membrane}
that encloses everything) is combined into a \textit{ruleset}.  When
a program consists of multiple rulesets, they are scheduled by the runtime.

% -- atom-driven and membrane driven
% -- challengies: proxies, handling of free links, etc.
%
% challenges
%   control structure: active membranes ... scheculed
%   data structure: proxies

One of the challenges of the implementation was the handling of links
crossing membranes.
Our 
% design 
decision was to let a link cross a membrane
via two ``immigration'' proxies, one inside the membrane and
the other outside.  For instance, the standard internal
representation of the process \verb|{a(X)},b(X)|
is
% {\small                                                                        
\begin{verbatim}                                                                 
    {a(X0), $in(X1,X0)}, $out(X1,X2), b(X2)                                      
\end{verbatim}%}                                                                 
\noindent
as one can see by raising the verbosity level of the runtime.
Semantically, these proxies are just connectors (\texttt{=})
sticking to the membrane.
These proxies enable concurrent rewriting of subgraphs belonging to
different places of the membrane structure.
Having proxies both inside and outside the membrane eases
the implementation of (R4) and (R5) by letting them react autonomously
when two \verb|$in|'s or two \verb|$out|'s are tied together.

Numerous (non-aggressive) optimization techniques
were proposed and implemented in
the compiler, but for efficient execution, direct translation from
LMNtal to C would make better sense.  This direction was initiated by
an experimental translator L2C \cite{L2C} for Flat LMNtal.

Our compiler also supports a simple module system (to avoid name clashes),
an API including I/O, and a foreign-language interface (FLI).
\begin{example}
The standard ``Hello world!'' program is expressed using the
\texttt{io} module as:
\begin{verbatim}
  io.print_line(io.stdout, "Hello world!", io.free_port).
\end{verbatim}
as depicted in \cref{fig:io} (a).  \Cref{fig:io} (b) is a variant that uses
two \verb|print_line| atoms.  This gives us a graph rewriting counterpart
of stream (or monadic) I/O in which each operation on an I/O port
provides a continuation port for subsequent operations.
\begin{figure}
  \qquad\hfill
  \begin{subfigure}{0.34\linewidth}
  {\includegraphics[width=\linewidth]{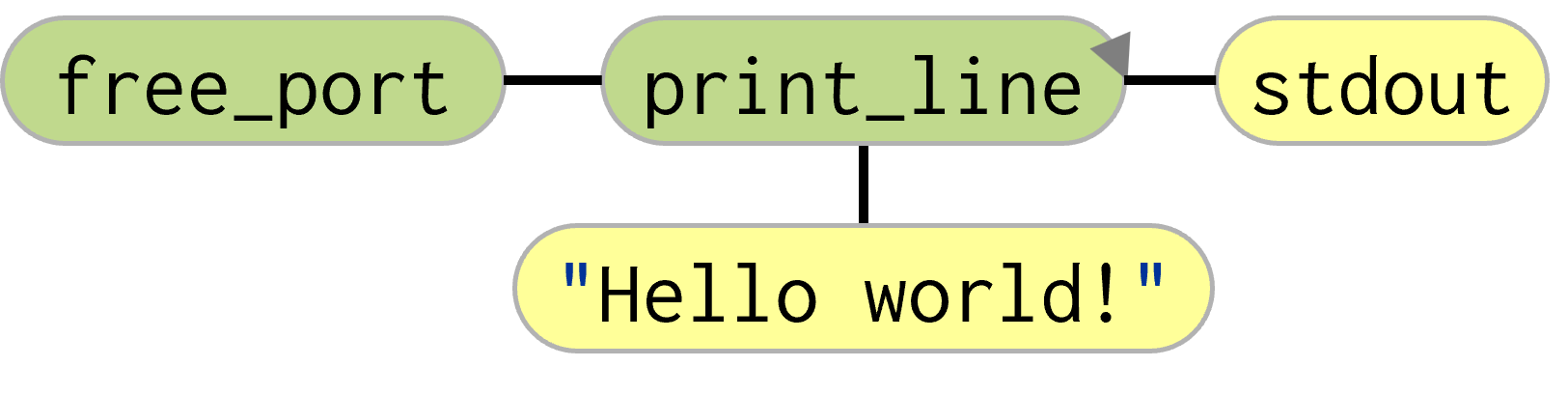}}
  \caption{} 
  \end{subfigure}
  \hfill\hfill
  \begin{subfigure}{0.51\linewidth}
  \raisebox{1pt}{\includegraphics[width=\linewidth]{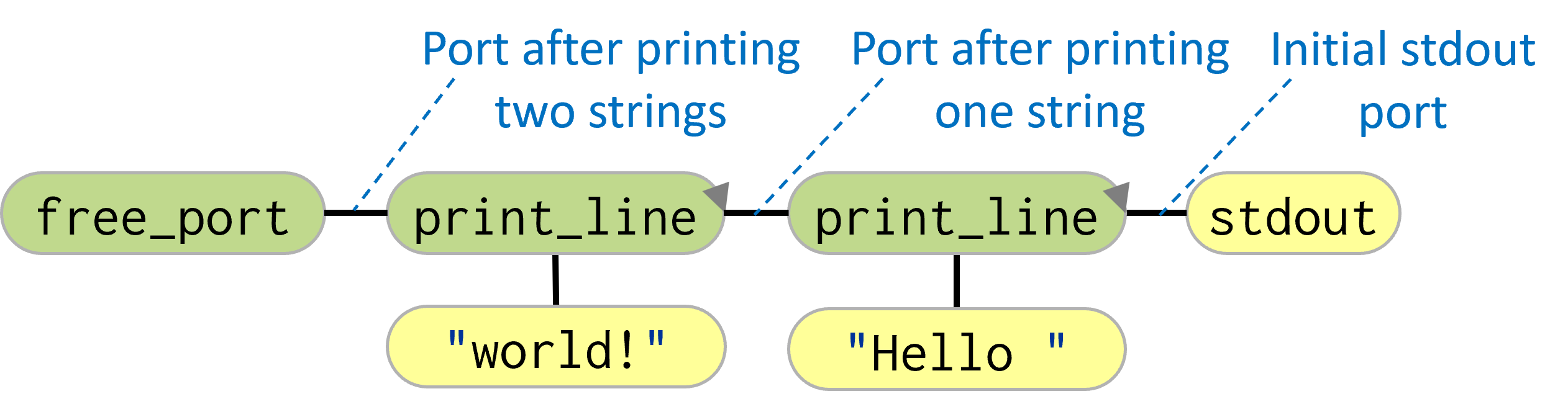}}
  \caption{}
  \end{subfigure}
  \hfill\qquad
%  \medskip
\caption{Graphical interpretation of LMNtal I/O.}
\label{fig:io}
\end{figure}
\end{example}

Documentation of the LMNtal API is available on the portal site \cite{portal}.

\subsection{Runtime with Model Checker and IDE}

As mentioned above, SLIM, now the standard runtime of LMNtal, came to
acquire a key role as a platform for state-space search and
explicit-state LTL model checking of graph rewriting, a direction
unforeseen when the language was first designed.

Graphs and multisets provide appropriate means of concise modeling of
diverse systems, especially those with fine-grained concurrency,
complex connectivity and/or inherent symmetry.  For those systems
that developers are less accustomed to reasoning about,
verification of models, algorithms, and programs is very important.
%
% As a fine-grained concurrent language, supporting verification is
% highly desirable 
%
% LMNtal is good at modeling systems which computer-aided verification
% is concerned with, including state transition systems (automata) and
% concurrent systems.
%
This motivated us to shift our main research focus of SLIM from
an efficient VM to state-space construction and
state-space search involving a large set of LMNtal graphs.
Then, we set the \textit{understanding}---not just the
verification---of models, algorithms, and programs as an important
objective of our toolchain development, and it has indeed become a
major application of the toolchain, as already illustrated by a number
of figures in this paper.

We encountered a number of challenges in graph-based explicit state
model checking.  Constructing the state space of an LMNtal program
involves checking whether a new graph created by a rewriting step
is isomorphic to any previously created graph.  Such isomorphism
checking of a new state against a set of many similar states was
designed and implemented from scratch.

Important techniques designed and implemented include the following
\cite{Gocho2011}: 

\begin{enumerate}
\item Lossless state encoding to record a large set of graph states in
  memory.

\item Hash function for graphs.  The current one,
  which traverses the graph from every atom 
  up to a given depth (2 by default), computing a hash value for each,
  and finally combines those hash values,
  turned out to work quite well.

\item Isomorphism checking invoked in case of hash collision.  This is
  done concurrently with state decoding so that decoding is stopped
  as soon as the checking fails.

\item Canonical encoding of graphs.  Whereas the default execution
  employs non-canonical graph encoding which works well for models
  with little or no symmetry, some models with high symmetry benefit from
  canonicalization which takes extra cost.
  Our implementation includes a tailor-made canonical encoder of
  hierarchical graphs, and an attempt to let the bookkeeping
  information in canonicalization be shared between similar graphs
  obtained by rewriting is reported in \cite{MiyaharaJSSST}.

\item Scalable parallel execution.  The current multi-core algorithm
  for state-space construction employs stack slicing and work
  stealing, which showed good scalability (benchmarked up to 48 processors)
  for many models \cite{Gocho2011}.  Also, efficient state representation
  techniques such as tree compression \cite{LaarmanPW11}
  allowed the handling of models with $10^9$ states on a server with
  512GB of RAM.
\end{enumerate}
 
% Motivation: 
% 1. understanding (not just verification) of concurrent algorithms/programs
% 2. within the same language/framework

The \textit{stateviewer} provided by LaViT \cite{AyanoJSSST,ICTAC}
was extremely useful for understanding of small- to medium-scale
models (say up to thousands of states) with and without errors.
This is in contrast with standard model checking whose primary
advantage is bug catching and which just says OK for bug-free models.
Thus the role of LaViT is complementary to fast, black-box checkers.
In addition, hierarchical graphs feature a built-in symmetry reduction
mechanism as shown in \cref{ex:philosophers}, \cref{ex:GCD}, and 
the following:
\begin{example}
The Tower of Hanoi puzzle can be modeled with a single rule expressing
the puzzle's rule:
\begin{alltt}
  P1=p([$h1|$t1]), P2=p([$h2|$t2]) :- $h1<$h2 |
    P1=p($t1), P2=p([$h1,$h2|$t2]).\smallskip
  poles(p([1,2,3,4,5,99]),p([99]),p([99])).
\end{alltt}
The rule finds two of the three poles such that the top disk of one
pole is smaller than that of the other, and moves the former to the top
of the other.  LaViT readily generates the state space with
a recursive structure from the non-recursive rule,
as shown in \cref{fig:hanoi} (a).

When we want to find a sequence of disk moves to reach the goal
configuration, we define that configuration as a rewrite rule with
an empty RHS,\footnote{For such ``semi-rules'', the Link Condition
is not enforced.}
which serves as a matching condition,
give it an appropriate name (\texttt{goal} in the example below),
and write an LTL formula (in the SPIN syntax) claiming that the goal
is unreachable: 
\begin{alltt}
  goal = poles(X,p([1,2,3,4,5,99]),Z) :- |\medskip
  !<>goal.
\end{alltt}
Then LaViT's LTL stateviewer will highlight a counterexample path of
the claim.  While 
the default search strategy is nested depth-first search as in SPIN,
the breadth-first search option guarantees the shortest path
as shown in \cref{fig:hanoi} (b).  To view a sequence of disk moves,
one can click successive states of the highlighted path or view the 
textual representation of the counterexample path in the main window.
\begin{figure}[t]
\qquad\hfil
\begin{subfigure}{0.45\textwidth}
\centering
\raisebox{10pt}{\includegraphics[width=\linewidth]{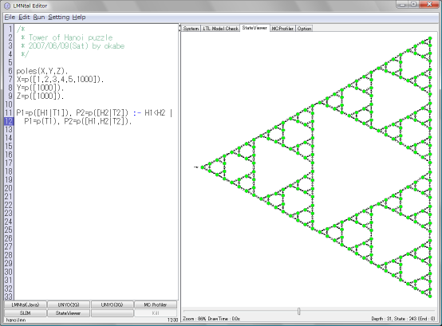}}
\caption{The whole state space.}
\end{subfigure}
\hfil
\begin{subfigure}{0.48\textwidth}
\centering
\includegraphics[width=0.675\linewidth]{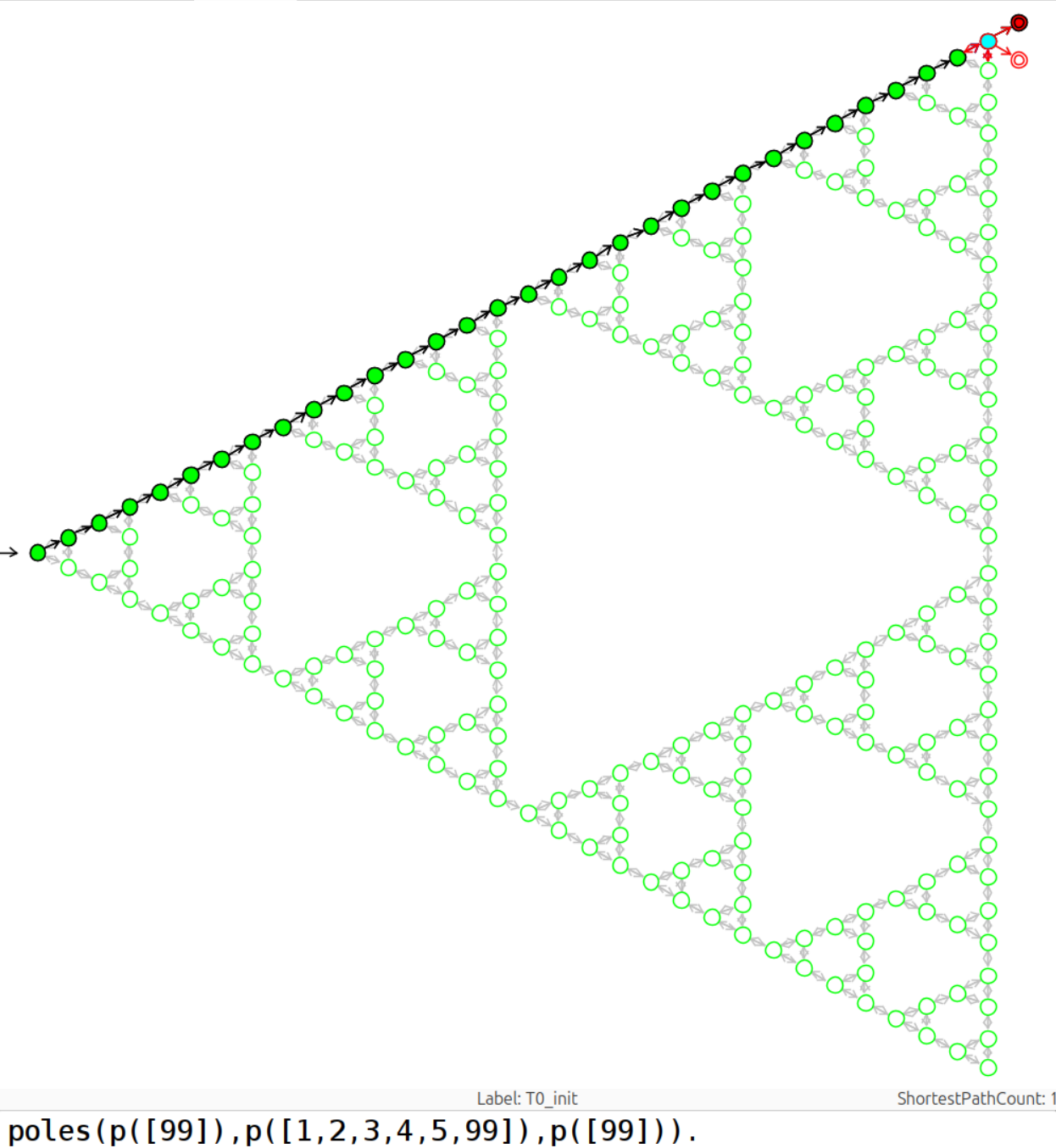}
\caption{A counterexample path found by breadth-first search.}
\end{subfigure}
\hfil
\caption{Tower of Hanoi visualized by LaViT's stateviewer.}
\label{fig:hanoi}
\end{figure}

Note how symmetry is exploited in the above modeling.  The
three poles are ordered as the arguments of \texttt{poles}, but the LHS of
the rule finds any two of the three poles satisfying the guard.
Note also that 
the rule is applicable without any modification to 
(much less obvious) models with more than three poles, which is left
to the reader as a hands-on exercise.
\end{example}

Many other models for state-space construction and model checking,
from puzzles to protocol analysis, are bundled with LaViT.

\section{Extensions}

This section describes several extensions to the language
made since the initial design and implementation.

\subsection{Hypergraphs}\label{sec:HyperLMNtal}

\begin{figure}
  \centering
  \quad\hfill
  \begin{subfigure}{0.13\linewidth}
  \raisebox{12pt}{\includegraphics[width=\linewidth]{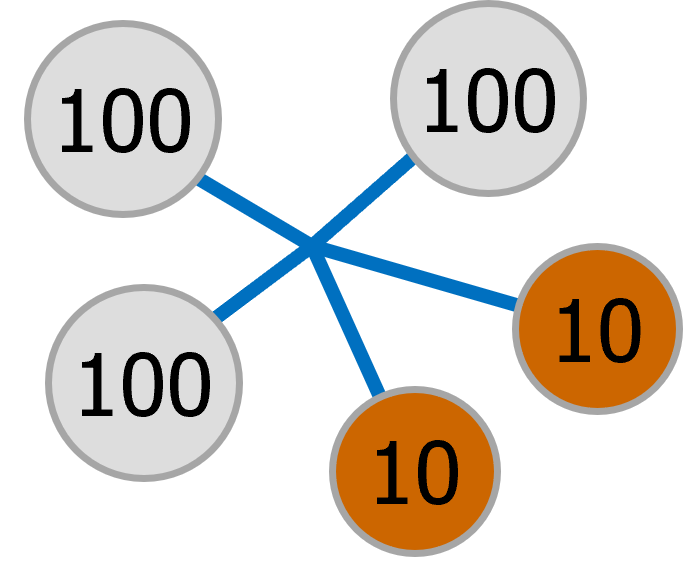}}
  \caption{multiset} 
  \end{subfigure}
  \hfill
  \begin{subfigure}{0.22\linewidth}
  \centering
  \raisebox{6pt}{\includegraphics[width=0.7\linewidth]{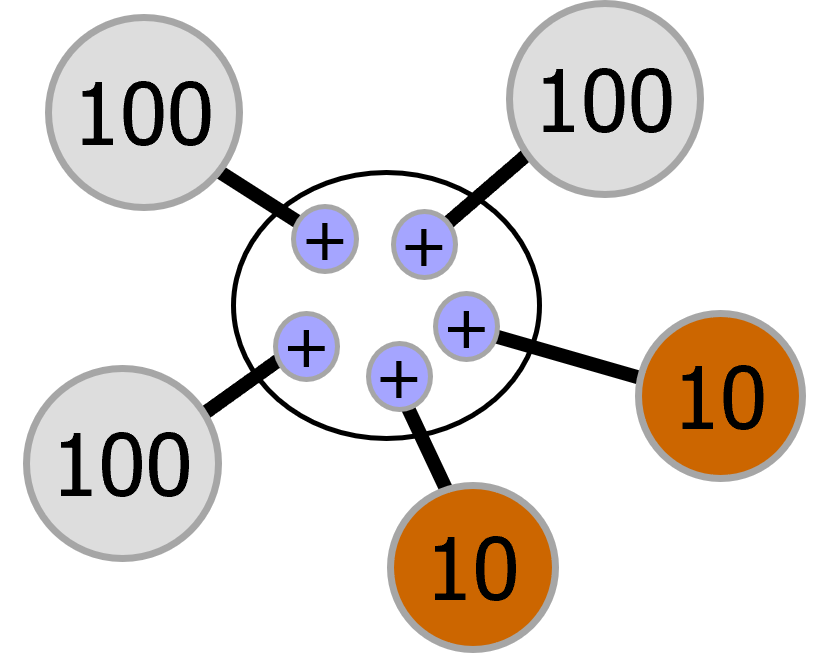}}
  \caption{membrane version of (a)} 
  \end{subfigure}
  \hfill
  \begin{subfigure}{0.11\linewidth}
  \raisebox{9pt}{\includegraphics[width=\linewidth]{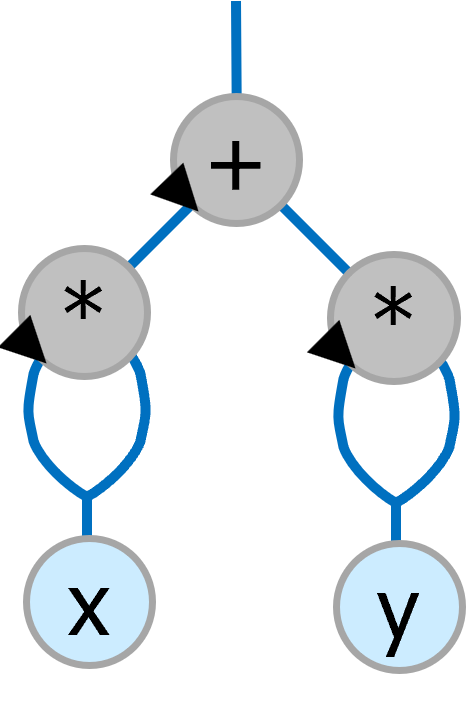}}
  \caption{term graph} 
  \end{subfigure}
  \hfill\hfill
  \begin{subfigure}{0.15\linewidth}
  \raisebox{6pt}{\includegraphics[width=\linewidth]{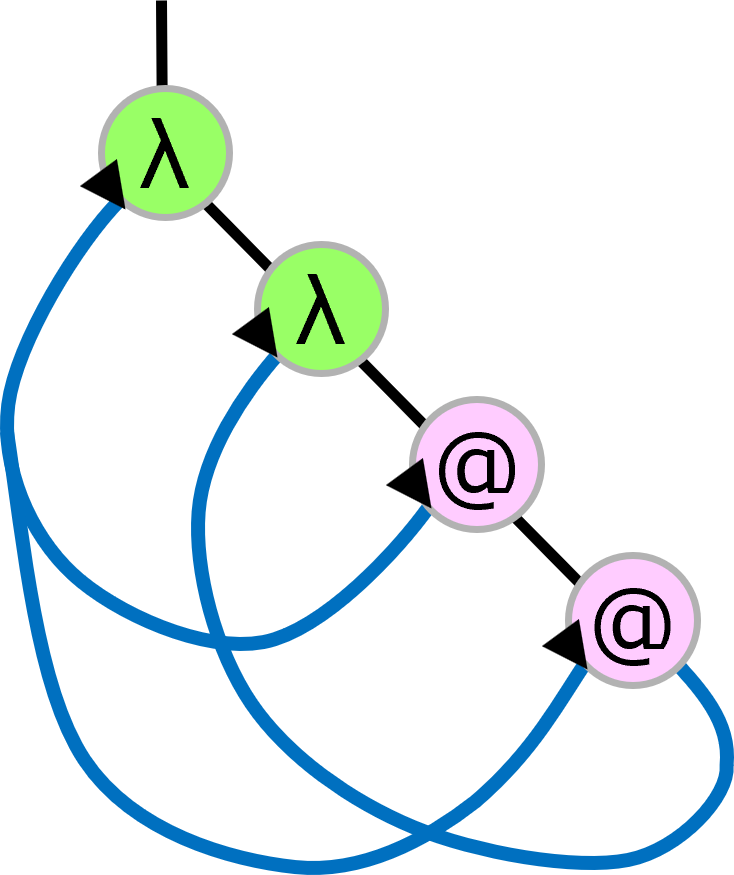}}
  \caption{Church numeral} 
  \end{subfigure}
  \hfill\hfill
  \begin{subfigure}{0.165\linewidth}
  {\includegraphics[width=\linewidth]{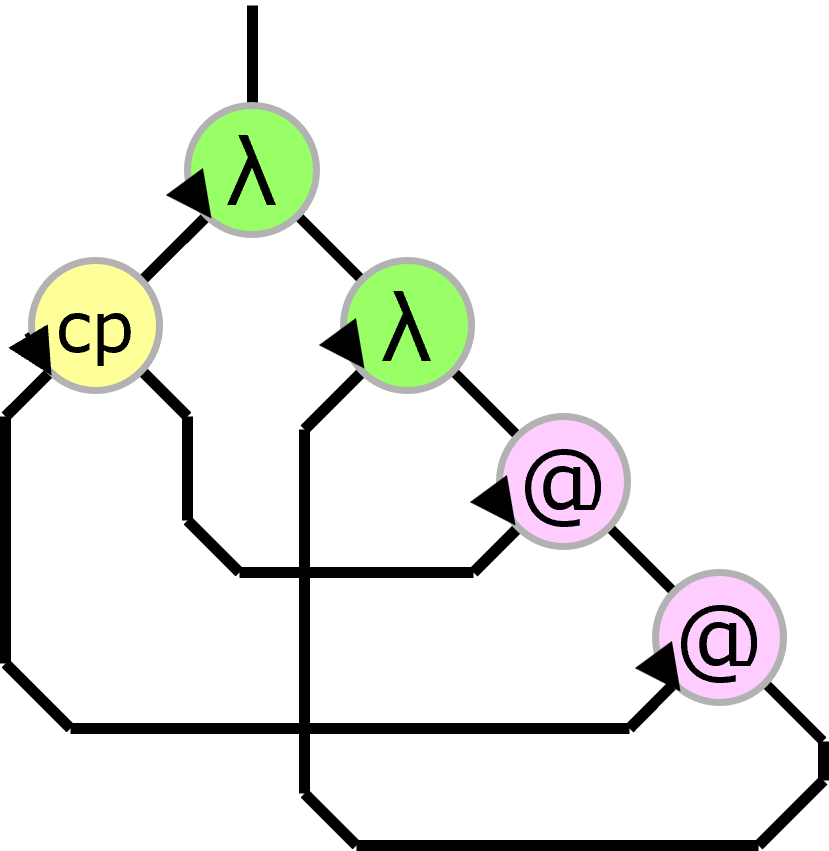}}
  \caption{Church numeral with explicit copying} 
  \end{subfigure}
  \hfill\quad\null
\caption{Hypergraphs, where blue or curved links represent hyperlinks
  and others represent regular links.  The Church numeral (d) uses
  both to represent term structure by regular links and binding
  structure by hyperlinks, while (e) uses only regular links, with
  explicit copying (\texttt{cp}) nodes.
  The \texttt{@}'s represent application.} 
\label{fig:hypergraphs}
\end{figure}

The most notable extension is the introduction of \textit{hyperlinks}
to represent multi-point connection \cite{HyperLMNtal} as illustrated
in \cref{fig:hypergraphs}.
This extension is now
incorporated as a standard feature of the LMNtal toolchain, but we
call this extension \textit{HyperLMNtal} when hyperlinks are to be
explicitly mentioned.

The direct motivation was the modeling of Constraint Handling Rules
(CHR) and pointer structures of imperative programs, where two or more
references may share the same data (in contrast to LMNtal's regular
links representing exclusive reference or ownership).
This construct, though important and useful, was introduced rather
late because, from the minimalist point of view, multi-point
connection could be modeled using membranes as shown in
\cref{fig:hypergraphs} (b).

Our design principle of hyperlinks is to handle them separately from
regular links because their handling can be quite different.  We
represent hyperlinks with link names prefixed by \texttt{!}, as in
\texttt{!H}.  Each occurrence of a hyperlink is sometimes referred to
as a \textit{sublink} of the hyperlink.

Operations provided for hyperlinks include
\begin{enumerate}
\item creation of a fresh hyperlink,
\item type checking (to check if the link is (a sublink of) a
      hyperlink),
\item traversing (to capture a hypergraph rooted at the given link;
      see \cref{sec:lambda}),
\item (in)equality checking (to check if the two sublinks belong to
  the same hyperlink),
\item fusion of two hyperlinks, and
\item accessing cardinality (the number of occurrences (i.e., sublinks)
      of a hyperlink).
\end{enumerate}
  
Another view of a hyperlink is to consider it as a collection of
regular links each attached to a unary atom with a private local
name created for this hyperlink.
% each of which is attached to a regular link.

Having started programming with HyperLMNtal, we soon realized that 
systems we want to model often come with two or more different sorts
of connectivity (relationship) between nodes, overlaid into a single
hypergraph.  To distinguish between hyperlinks with different roles, 
we decided to allow \textit{attributes} to be attached to hyperlinks,
where we standardly use natural numbers for the attributes.

HyperLMNtal was not a subject of formal study for years,
but recent attempts at
formalization can be found in \cite{Alim-Access} and
\cite{SanoBThesis,SanoPhD}.
The former \cite{Alim-Access} adds well-formedness conditions
to the standard syntax, while the latter 
\cite{SanoBThesis,SanoPhD} reformulates the standard syntax and
structural congruence by
introducing explicit quantifiers to represent
the creation of fresh hyperlinks.
The latter, syntax-directed formalization of hypergraphs with structural
congruence was applied to the design and implementation of 
$\lambda_{GT}$ \cite{JIP2023,lambdaGT,JIP2026,SanoPhD}, 
a language that integrates functional programming and
hypergraph transformation.

\subsection{Rule Extensions}

We briefly describe three extensions to rewrite rules
incorporated into the LMNtal distribution.

\subsubsection{One-shot rules}

In LMNtal, rewrite rules act as catalysts in the sense that they stay
intact in rewriting steps.  However, sometimes one wants to write
rewrite rules that act as resources, i.e., that disappear after use
(like linear implication of linear logic).  This is particularly
important in describing closure-type algorithms in which the RHS of a
rewrite rule is a super(multi)set of the LHS and the ordinary 
semantics would cause divergence.

Our extension is to allow rewrite rules with the \texttt{uniq} condition
\cite{HyperLMNtal},
\[
  T\react \texttt{uniq}\commit U,
\]
for which (R6) is modified to
\[
\textrm{(R6$''$)} \quad\displaystyle
T\blue{\theta}, (T\reactop \texttt{uniq}\commit U) \reduces U\blue{\theta}.%
\]

In general, a guard condition of the form 
$\atom{\texttt{uniq}}{\pcvar p_1, \dots, \pcvar p_n}$ succeeds if
each $\pcvar p_k$ stands for a ground structure (connected graph with
exactly one free link; see \cref{sec:guard}) and the rule has not been
applied to the tuple $(\pcvar p_1, \dots, \pcvar p_n)$ before.
A rule with $\atom{\texttt{uniq}}{\pcvar p_1, \dots, \pcvar p_n}$ 
% \texttt{uniq} with arguments 
can be considered as a rule
scheme expressing the instances obtained by instantiating the tuple of
$\pcvar p_i$'s to all possible ground graphs.

% uniq(+$g1,...,+$gn)
% uniqueness constraint; checks if the rule has not been applied to
% the tuple $g1[X1], ..., $gn[Xn] (n>=0). 

A typical application (that indeed motivated the \texttt{uniq}
condition) is the encoding of CHR's propagation rules.
%
% that encode,
% for instance, the calculation of all-pairs shortest paths of a
% directed graph (encoded as tuples of weighted edges).

\begin{example}
  The following rule generates a complete directed graph consisting
  of a given set of nodes.  The backslash \verb|\| in the LHS provides a
  shorthand (following CHR's simpagation rules) such that 
  $T_1 \backslash T_2 \react U$ is semantically equivalent to
  $T_1, T_2 \react T_1,U$.
% the process before  `\verb|\|' is kept upon reduction (while the
% process after `\verb|\|', here empty, is removed).
\begin{alltt}
  node($x), node($y) \textbackslash :- uniq($x,$y) | edge($x,$y).\smallskip
  node(a), node(b), node(c), node(d).\qedhere
\end{alltt}
\end{example}

\subsubsection{Zero-step rules}

In the modeling of state transition systems,
% state-space construction and model checking, 
one often needs to express a transition step by means of a sequence of
``microsteps'' whose intermediate states are to be abstracted away
from the state space for reasoning.

Different techniques for state-space reduction have been proposed
for LMNtal and other modeling languages and tools.
Implicit techniques include partial order reduction of model checking
that ignores local transitions.  In our LMNtal framework,
\cite{ICGT2019} proposes an abstraction method that ignores the
difference between graphs not relevant to the given verification claim.

Explicit methods include the \texttt{atomic} construct of 
SPIN to regard a sequence of microsteps as a single step.
LMNtal currently allows us to define a \texttt{zerostep} ruleset,
which is invoked whenever a new state is generated and runs
until quiescence in zero global steps.  This mechanism has been used in
many model-checking applications, but its design and the precise
formal semantics are yet to be finalized.

As a lightweight alternative, LaViT's stateviewer allows one to
visualize state-space diagrams consisting only of transitions made by
user-specified rewrite rules.

\subsubsection{First-class rules and meta-programming}

As with many other logic programming languages, rewrite rules of
LMNtal are not first-class:
% in the sense that, 
although they can be
written in the RHS of a rule for dynamic generation, and a ruleset can
be moved around using rule contexts, they cannot be constructed from an
LHS and an RHS or modified on the fly.

For user-specific language extension and the construction of a
domain-specific language, meta\-pro\-gramming techniques provide great
flexibility.  
%
% For this purpose, LMNtal has incorporated 
% first-class rewrite rules and the API for handling them, including:
%
For instance, if a model checker is implemented in the modeling
language itself, it should be easy to develop prototypes of various
model checkers without changing the base implementation of the model
checker.
% This approach is called metaprogramming which has been taken
% extensively in Lisp and Prolog communities.
%
% In this paper, 

We thus designed a framework for implementing extensible
model checkers \cite{JOT}.
First, we defined first-class rewrite rules for modeling
language extension. Second, we designed an API to operate on the states of 
programs as first-class objects.
These features enabled programmers to handle state transition
graphs as first-class objects and implement diverse variants of a model
checker without changing SLIM. 
We demonstrated this by implementing an LTL model checker in LMNtal
and then a CTL model checker. Furthermore, we showed how easy it is to
extend these model checkers in our framework by extending the CTL
model checker to handle fairness constraints.
The overhead of meta-interpretation was around an order of magnitude or less.
%
% All these results demonstrate the viability of the resulting
% framework based on meta-interpreters that handle explicit state
% space in a flexible manner. 
%
Other applications constructed using this meta-programming framework
include user-defined structural congruence, TCTL model checking of
timed systems, and a probabilistic extension of the LMNtal model checker that
constructs a probabilistic state transition diagram to be fed to the
external probabilistic model checker PRISM.

\subsection{Quantification}\label{sec:quantification}

A notable recent extension toward an expressive graph rewriting
language is to provide its syntax and semantics with the ability to
handle \textit{quantities} of graph elements.
We have designed and implemented \textit{\mbox{QLMNtal}}, LMNtal with
quantifiers, to allow graph matching and rewriting of an
arbitrary number of disconnected components \cite{LOPSTR2024}.
Those quantifiers allow us to express
\begin{itemize}
\item \textit{cardinality quantification} (that captures a specified number 
       (possibly given as a range) of subgraphs and rewrites them in a
      single step), 
\item \textit{non-existence} (to ensure that the specified subgraph does not
       exist in the redex or its surrounding context,
       referred to as NAC (negative application
       condition) in the graph transformation community), and
\item \textit{universal quantification}
       (that captures all subgraphs matching a given pattern and
       rewrites them in a single step)
\end{itemize}
in an integrated manner.  It is worth noting that
universal quantification is a derived construct that can be defined
using cardinality quantification (that can express ``arbitrarily many
but not necessarily all'') and non-existence quantification (that can
express ``no remaining ones'').
These quantifiers are specified using angle brackets as follows:

\begin{example}
``Wrap 2 or 3 binary \texttt{a}'s with membranes individually'' can be expressed as
\begin{alltt}
  <2,3>a(X,Y) :- <2,3>\{a(X,Y)\}. \qedhere
\end{alltt}
\end{example}

\begin{example}
``Add a unary \texttt{a} and a unary \texttt{b} connected together
 to a membrane that does not
  contain them'' can be expressed using a negation quantifier
  \verb|<^>| as
\begin{alltt}
  \{<^>(a(X),b(X)),$p\} :- \{$p,a(X),b(X)\}. \qedhere
\end{alltt}
\end{example}
\begin{example}
``Wrap all binary \texttt{a}'s with a single membrane'' can be expressed as
\begin{verbatim}
  <+>a(X,Y) :- {<+>a(X,Y)}.
\end{verbatim}
where \texttt{<+>} is a universal quantifier capturing one or more instances.
A ``zero or more'' variant, \texttt{<*>}, will be used in \cref{ex:ZX}.
\end{example}

Existing graph rewriting tools have proposed various methods to handle
quantities (e.g., \textit{all} $G$'s, \textit{no} $G$'s) 
\cite{Geraniums}, but our challenge
was to provide those features within the formal syntax and semantics of
programming languages.

% Unlike other
% attempts to introduce quantifiers into graph rewriting, 
% QLMNtal has
% term-based syntax, whose semantics is smoothly integrated into the
% small-step semantics of the base language LMNtal. 

A key difference between QLMNtal's quantifiers and quantifiers in
logic is that we may want to use more than one QLMNtal quantifier in a single
rule (e.g., one in the LHS and the other in the RHS) to express the
same quantity.  Another view is that we want to allow
each quantifier to have
two or more occurrences in a single rewrite rule.
%
% Unlike quantifiers in logic, 
% An important design requirement on QLMNtal's quantifiers is to be able
% to quantify subgraphs occurring 
%
QLMNtal's solution to this requirement is to 
% be able to 
relate different occurrences of quantification by labeling.

% “Wrap all a‘s connected to b's with a membrane and
% all a's connected to c's with another membrane.”
% M<+>a(X),N<+>a(Y),{M<+>b(X),N<+>c(Y)} :- {M<+>a(X)},{N<+>a(Y)},{M<+>b(X),N<+>c(Y)} 

The proposed constructs allow combined and nested use of quantifiers
within individual rewrite rules.
The following example shows a combined use of two quantifiers.

% “Add ok to all membranes that do not contain both a and b.”
% <+>{<^>(a(X),b(Y)),$p} :- <+>{$p,ok}
%
% 𝑙 ∗ 𝑇 ≡ 𝑙 0, ∞ 𝑇,𝑙 ^ 𝑇′

\begin{example}
The firing of place-transition Petri nets can be written as follows:
\begin{verbatim}
  M<+>p{token,s(X),$p}, t{M<+>t(X),N<+>s(Y)}, N<+>p{t(Y),$q} :-
    M<+>p{s(X),$p}, t{M<+>t(X),N<+>s(Y)}, N<+>p{token,t(Y),$q}.
\end{verbatim}
where the membranes named \texttt{p} stand for places and those named
\texttt{t} for 
transitions.  
\texttt{M<+>} and \texttt{N<+>} are two labeled quantifiers, each
occurring twice in the LHS and twice in the RHS.
An example transition is depicted in \cref{fig:petri}.
\texttt{M<+>} (\texttt{N<+>})
captures all input (output) places of the transition.
\begin{figure}
  \hfill
  \begin{subfigure}{0.42\linewidth}
  \raisebox{10pt}{\includegraphics[width=\linewidth]{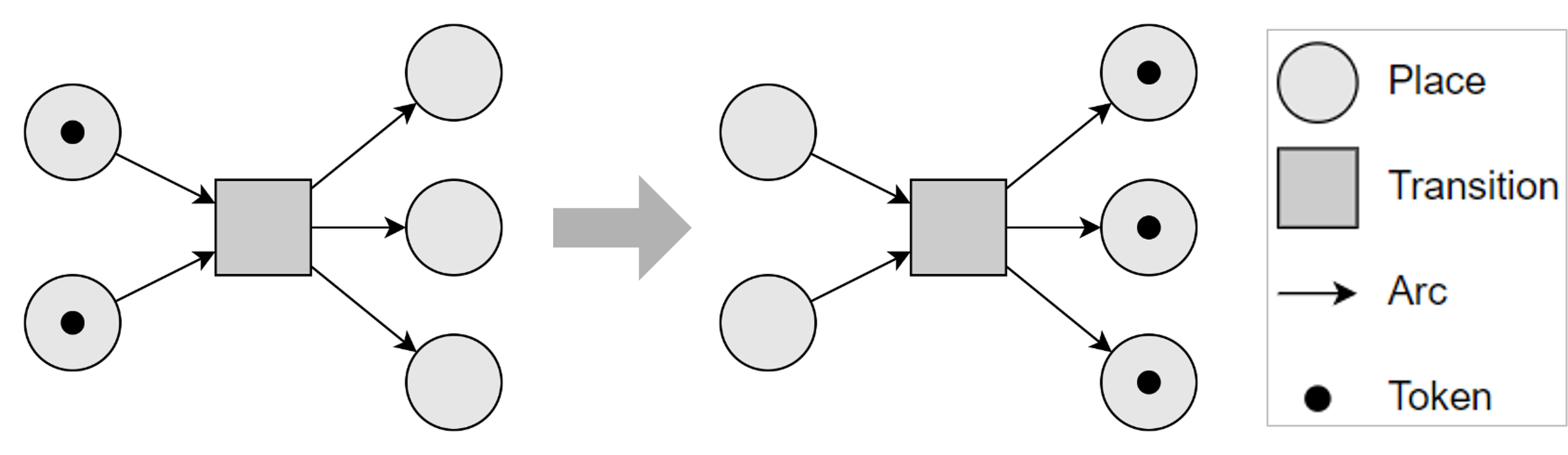}}
  \caption{Petri net transition}
  \end{subfigure}
  \hfill\hfill
  \begin{subfigure}{0.5\linewidth}
  \raisebox{0pt}{\includegraphics[width=\linewidth]{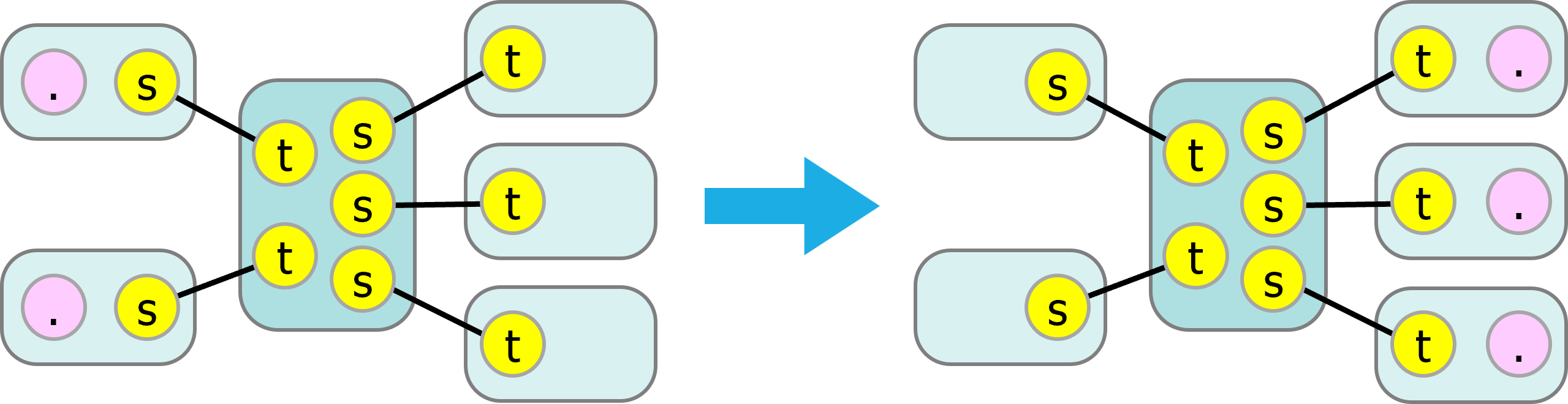}}
  \caption{LMNtal encoding of (a), where
    \texttt{s} and \texttt{t} stand for the source and the target of
    edges, respectively}
  \end{subfigure}
  \hfill\null
  \caption{Encoding of Petri nets.}
\label{fig:petri}
\end{figure}
\end{example}
% {t(X1),t(X2),s(Y1),s(Y2),s(Y3)}, {token,s(X1)}, {token,s(X2)}, 
% {t(Y1)}, {t(Y1)}, {t(Y1)}
% -->
% {t(X1),t(X2),s(Y1),s(Y2),s(Y3)}, {s(X1)}, {s(X2)},
% {t(Y1),token}, {t(Y1),token}, {t(Y1),token}

This extension led to the encoding of many of the rewrite rules of
the ZX-calculus, a graphical representation of quantum circuits and
its rewriting, which will be described in \cref{sec:ZX} with an
example of nested use of quantification.

% Another application 
% ZX rules \cite{PADL2026}

\subsection{Static Typing}\label{sec:typing}

So far, we have mentioned the notion of types for graph pattern matching
with built-in types and user-defined types.  The natural next question
concerns the notion of static types for LMNtal programs, since graph
rewriting should benefit from static typing
% strong support 
for the understanding,
analysis, and debugging of programs.  Also, static typing is expected
to play a key role in building a
significantly faster implementation covering a large
class of practical programs.

Whereas mainstream programming languages have benefited
from algebraic data types, types for graph structures seem unlikely to
fit well in the algebraic setting.

From a \textit{macroscopic} view, the shape of graphs generated and
manipulated by programs could be modeled using (graph) grammars more
general than algebraic data types.

From a \textit{microscopic} view, we are often interested in how 
each port (or argument)
of an atom is used; for example, when modeling
concurrency, some ports are used for message sending while others are for
message receiving; when modeling directed hyperlinks, one of the
attached ports stands for the referent while the others stand for referrers.

For the first, macroscopic view, we have developed two grammar-based
formalisms, LMNtal ShapeTypes \cite{Access}, partly inspired by
Structured Gamma \cite{structuredgamma}, 
and then LMNtalGG \cite{PPDP2024}.
Both define types as generative graph grammars,
where the conceptual advantage is that those grammars are essentially
LMNtal programs that generate elements of the types, and more
interestingly, inverse execution of those programs essentially works as a
graph type checker that succeeds if and only if a given graph can be
reduced to a start symbol.
Note here that \textit{swapping the LHS and the RHS of a rewrite
rule (without guards) results in a well-formed LMNtal rule}, 
a pleasant feature of LMNtal worth exploring.

LMNtal ShapeTypes pursues expressive power for rich graph
structures, which works well for the checking of graph shapes, but it
may involve exhaustive search for the type checking of rewrite rules.
LMNtalGG handles a more restricted class of graphs, but it allows
efficient, compositional analysis of rewrite rules.  The key idea 
of LMNtalGG is
the definition and use of \textit{difference types} that allow the typing
of graph segments including difference lists.

For the second, microscopic view, we have adapted our earlier work on
the capability types for concurrent logic programs \cite{Ueda01TACS}
to handle the fractional ``ownership'' of hyperlinks \cite{Ueda2014},
which was later carefully reviewed and implemented by Walter~\cite{Walter21}.
The key idea is to define the ownership (referred to as capability) of
multiple ports attached to a hyperlink to sum to zero, where the
ownership $+1$ stands for the sole owner/holder/receiver, a positive
fraction ($<1$) for a shared owner/holder/receiver, and $-1$ for the
sole ownee/resource/sender. 
We allow negative fractions as well to represent the negated ownership
given to ports occurring in the LHS of a rewrite rule.

\section{Encoding of Diverse Computational Models}

LMNtal and its extensions, HyperLMNtal and QLMNtal, have been used to
encode diverse computational models in a straightforward manner,
demonstrating the expressive power of LMNtal as a unifying platform.

This section summarizes typical examples not yet covered
(see \cref{sec:quantification} for the basic rule of Petri nets).

\subsection{Lambda Calculus}\label{sec:lambda}

For any modeling platform that purports to be unifying, the encoding
of the strong reduction of the $\lambda$-calculus (as opposed to weak
reduction that does not work on redexes under $\lambda$-abstractions)
would arguably be one of the most compelling challenges.

Fine-grained reformulation of the $\lambda$-calculus is expected to solve
several difficulties with the notion of 
% substitutions
sub\-sti\-tu\-tions---definition,
implementation and cost properties. However, previous attempts
including those using explicit substitutions and those using
Interaction Nets were not ideally simple when it came to the encoding
of the $\lambda$-calculus with strong $\beta$-reduction (henceforth
called the \textit{strong $\lambda$-calculus}).
We designed and implemented
a novel, fine-grained, and highly asynchronous encoding of the strong
$\lambda$-calculus using LMNtal.
% it is significantly simpler than previous encodings, making it
% promising as an alternative formulation, rather than just the
% encoding, of the pure lambda calculus.
%
Membranes play an essential role in encoding colored tokens 
(representing the copying and erasure of bound names)
going
through $\lambda$-terms and operating on them, where the colors for
scope management form a tree-structured partial order.
%
% , where
A token
acquires a new color (represented as a fresh membrane) when traversing
an abstraction, and that color is ``promoted'' to its parent color (by
fusing the two membranes in a parent-child relationship) when the
traversing of the abstraction finishes and the token escapes toward
non-local binders \cite{RTA2008}.

\begin{example}
\Cref{fig:church} (left) shows the encoding of Church numeral
exponentiation, and \cref{fig:church} (right) shows the state space
generated by the reduction of 
$(\lambda f\,.\, \lambda x\,.\,f(f x))
(\lambda f\,.\, \lambda x\,.\,f(f x))$ (representing $2^2$;
see \cref{fig:hypergraphs} (e) for a pictorial representation of $2$).
Note that it resulted 
in two final states, which both represent
$\lambda f\,.\, \lambda x\,.\,f (f (f (f x)))$
but differ in how the link representing $f$ is copied and attached
to the four occurrences.
\begin{figure}[t]
\begin{minipage}[t]{0.52\textwidth}
\small % \footnotesize
\vspace{0pt}
\hrule\medskip
\begin{alltt}
beta@@ H=apply(lambda(A, B), C) :- H=B, A=C.\smallskip
l_c@@  lambda(A,B)=cp(C,D,L), \{+L,$q\} :-
         C=lambda(E,F), D=lambda(G,H), 
         A=cp(E,G,L1), B=cp(F,H,L2),
         \{\{+L1\},+L2,sub(S)\}, \{super(S),$q\}.
a_c@@  apply(A,B)=cp(C,D,L), \{+L,$q\} :-
         C= apply(E,F), D= apply(G,H), 
         A=cp(E,G,L1), B=cp(F,H,L2), \{+L1,+L2,$q\}.\smallskip
c_c1@@ cp(A,B,L1)=cp(C,D,L2), \{\{+L1,$p\},+L2,$q\} :-
         A=C, B=D, \{\{$p\},$q\}.
c_c2@@ cp(A,B,L1)=cp(C,D,L2), 
       \{\{+L1,$p\},$q\}, \{+L2,top,$r\} :- 
         C=cp(E,F,L3), D=cp(G,H,L4), 
         A=cp(E,G,L5), B=cp(F,H,L6), 
         \{\{+L3,+L4,$p\},$q\}, \{+L5,+L6,top,$r\}.\smallskip
c_r2@@ cp(A,B,L)=rm, \{\{+L,$p\},$q\} :- 
         A=rm, B=rm, \{\{$p\},$q\}.\smallskip
promote@@ \{\{\},$p,sub(S)\}, \{$q,super(S)\} :- \{$p,$q\}.
c2c@@  A=cp(B,C) :- A=cp(B,C,L), \{+L,top\}.
gc@@   \{top\} :- .\smallskip
N=n(2)\,:-\,N=lambda(cp(F0,F1),
                  lambda(X,apply(F0,apply(F1,X)))).
r=apply(n(2),n(2)).
\end{alltt}
\vspace{-4pt}
\hrule
\end{minipage}
\hfill
\begin{minipage}[t]{0.478\textwidth}
\vspace{36pt}
\raisebox{0pt}{\includegraphics[width=\linewidth]{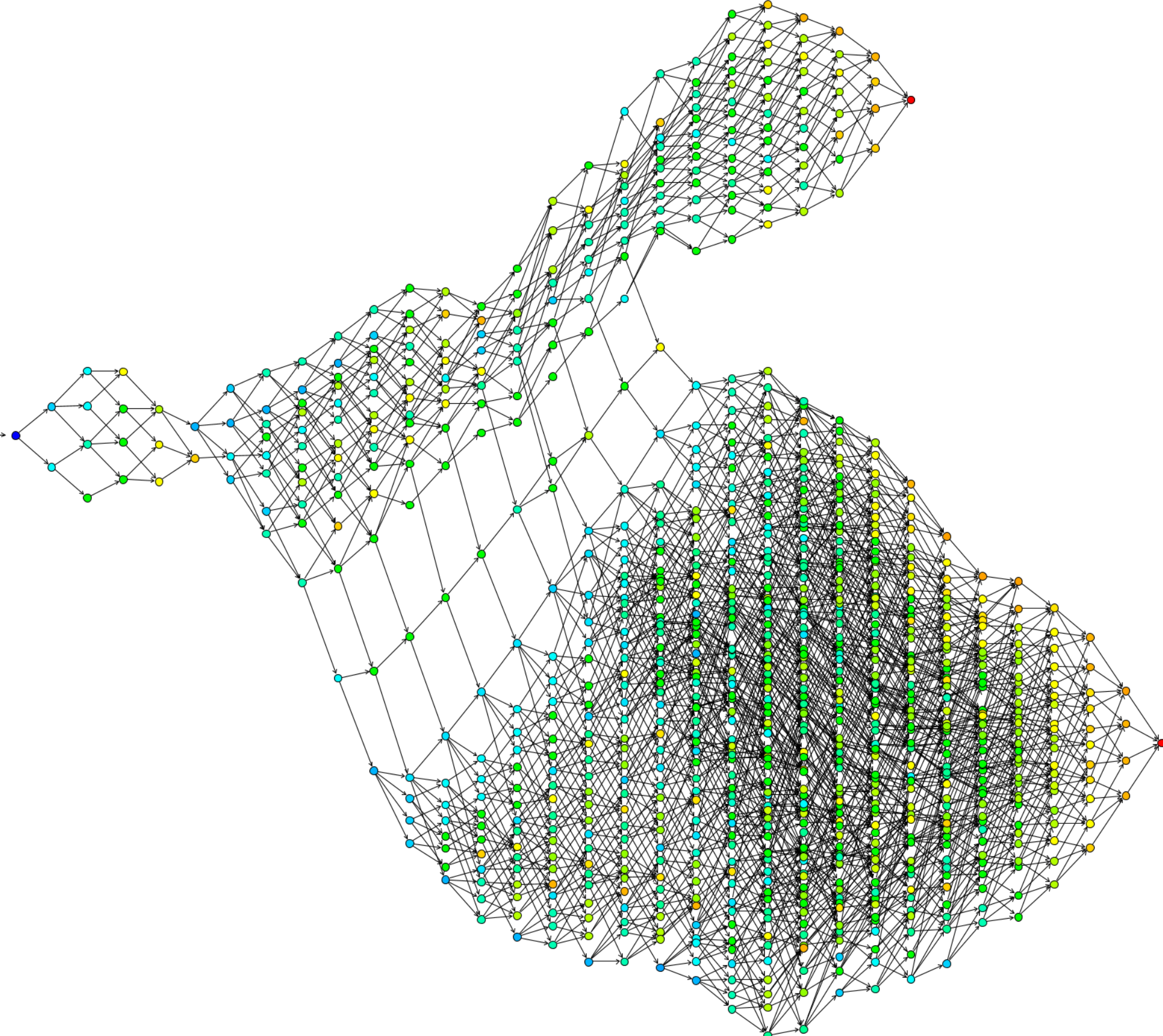}}
\end{minipage}
\vspace{-3pt}
\caption{Fine-grained encoding of Church numeral exponentiation ($2^2$)
         (left; some tidying-up rules not 
         essential for strong reduction are omitted),
         and its state space (right; 940 states).}
\label{fig:church}
\end{figure}
\end{example}

An alternative encoding based on the same basic idea
was done using HyperLMNtal, in which colors were represented using
hyperlinks that are freshly created and fused later
\cite {Ueda2014}.

An entirely different, coarse-grained encoding was also done in
HyperLMNtal \cite{Alim-Access} as follows.

\begin{example}
% \begin{figure}[h]
% \hrule
% \medskip
%% \begin{verbatim}
%% \begin{Verbatim}[commandchars=\\\{\},codes={\catcode`$=3\catcode`^=7}]
\Cref{fig:lambda} shows a HyperLMNtal encoding of 
the strong $\lambda$-calculus that retains 
% can be encoded into HyperLMNtal retaining
the original, textbook style.
Variable capture is automatically
avoided by the semantics of \texttt{ground} \cite{Alim-Access} that
freshly copies \textit{local hyperlinks} (i.e., hyperlinks whose
occurrences are all attached to the atoms reachable from the root by
following regular links) and shares non-local hyperlinks (i.e., hyperlinks
which are attached to the atoms unreachable from the root by regular
links).
\begin{figure}[t]
\hrule\medskip
\begin{flushleft}
% \small
\verb/ beta@@ R=app(abs(X,M),N)   :- R=sub(X,N,M).                  %/
  $(\lambda x.M)N\rightarrow M[x\subst N]$\\
\verb/ var1@@ R=sub($x,N,$x)      :- hlink($x) | R=N.               %/
  $x[x\subst N] \defeq  N$\\
\verb/ var2@@ R=sub($x,$n,$y)     :- $x\=$y, ground($n,1) | R=$y.   %/
  $y[x\subst N] \defeq y\ (x\ne y)$\\
\verb/ abs@@  R=sub(X,N,abs(Y,M)) :- R=abs(Y,sub(X,N,M)).           %/
  $(\lambda y.M)[x\subst N]\defeq(\lambda y.M[x\subst N])$\\
\verb/ app@@  R=sub($x,$n,app(M1,M2)) :- hlink($x), ground($n,1) |  %/
  $(M_1M_2)[x\subst N]$\\
\verb/            R=app(sub($x,$n,M1),sub($x,$n,M2)).               %/
                       $\qquad\defeq (M_1[x\subst N])(M_2[x\subst N])$
\end{flushleft}
\vspace{-4pt}
\hrule\medskip
\caption{Textbook-style
encoding of the untyped $\lambda$-calculus with explicit substitution.}
\label{fig:lambda} 
\end{figure}
Here, \verb|ground($n,1)| means handling hyperlinks with attribute
$1$ as above, while hyperlinks with other attributes are handled as
non-local.
\end{example}

Indeed, the design decision of how to extend the \texttt{ground} type
for HyperLMNtal was driven by the challenge of the above encoding.

The HyperLMNtal representation of $\lambda$-terms has been applied to
the modeling of a higher-order pattern unification algorithm for
$\lambda$-terms represented as hypergraphs \cite{AlimTTCS,AlimTPLP}.

We can also encode specific evaluation strategies of the
$\lambda$-calculus.  The idea is to simply follow the control token
technique for Interaction Nets \cite{TokenPassing} in LMNtal.
Indeed, the technique has already been used in encoding System $F_{<:}$,
a polymorphic $\lambda$-calculus with subtyping \cite{AlimIEICE}.

\subsection{Proof Nets}\label{sec:proofnets}

LMNtal provides language constructs for 
manipulating graphs enhanced with membrane (referred to as 
\textit{box} in this subsection) structures, but
% for representing hierarchies.
% Although
% it has provided the foundations of various graph-based modeling tools,
% 
a justification for our design of box manipulation constructs 
has long been awaited.
For a solid design choice, well-established formalisms with
backgrounds other than graph rewriting would provide useful
guidelines.

Proof nets of Multiplicative Exponential Linear Logic
(MELL) \cite{girard_linear_1987}
are such a framework because their original formulation of cut
elimination is essentially graph rewriting involving box structures,
where so-called \textit{promotion boxes} with an arbitrary number of non-local
edges used to protect inner items 
may be cloned, migrated and deleted. 

Having noticed this affinity between the two formalisms, 
we studied how LMNtal could be extended (if necessary)
to support the above operations on promotion boxes of MELL proof
nets.  LMNtal thus slightly extended (as mentioned at the end of
\cref{sec:membranes}) 
turns out to be a practical graph rewriting language that has strong
affinity with MELL proof nets. 
%
% The language features provided are general enough to encode other
% well-established models of concurrency. 
%
% Using the toolchain of LMNtal that provides state-space 
% search and model checking, 
%
We implemented cut elimination rules of MELL proof nets in extended
LMNtal and demonstrated that the platform could serve as a useful
workbench for proof nets.

\begin{example}
To get an intuitive idea of the encoding (leaving the details to
\cite{PADL2025}), 
\cref{fig:proof-net} (a) shows an example of an MELL proof net with
promotion boxes (rounded rectangles each with a single $!$ free link
and zero or more $?$ free links),
which can be rewritten by cut-elimination rules
including those that involve the nesting of boxes
(\cref{fig:proof-net} (b)) and the deletion of boxes
(\cref{fig:proof-net} (c)).
These two box-operation rules can be directly encoded as
\begin{alltt}
  promotion_promotion@@    % !-!
  \{'!'(X1,X2), $p[X1|*X]\}, cut\{+X2,+X3\}, \{$q[X3,X4|*Y], '!'(X4,X5)\} :-
    \{\{'!'(X1,X2), $p[X1|*X]\}, cut\{+X2,+X3\}, $q[X3,X4|*Y], '!'(X4,X5)\}.\medskip
  promotion_weakening@@    % !-?w
  \{'!'(X1,X2), $p[X1|*X]\}, cut\{+X2,+X3\}, '?w'(X3) :-
    mell.delete(X1,W), \{$p[X1|*X]\}, \{'?w'(W)\}.
\end{alltt}
where \texttt{mell.delete} stands for an API that 
uses aggregates internally to delete a membrane with bundles.\qedhere
%, and \texttt{trash} is for tidying up the link \texttt{A}
% using an auxiliary rule.
%
\begin{figure}[tb]
  \centering
  \begin{subfigure}[c]{0.495\linewidth}
    \centering
    \includegraphics[width=\linewidth]{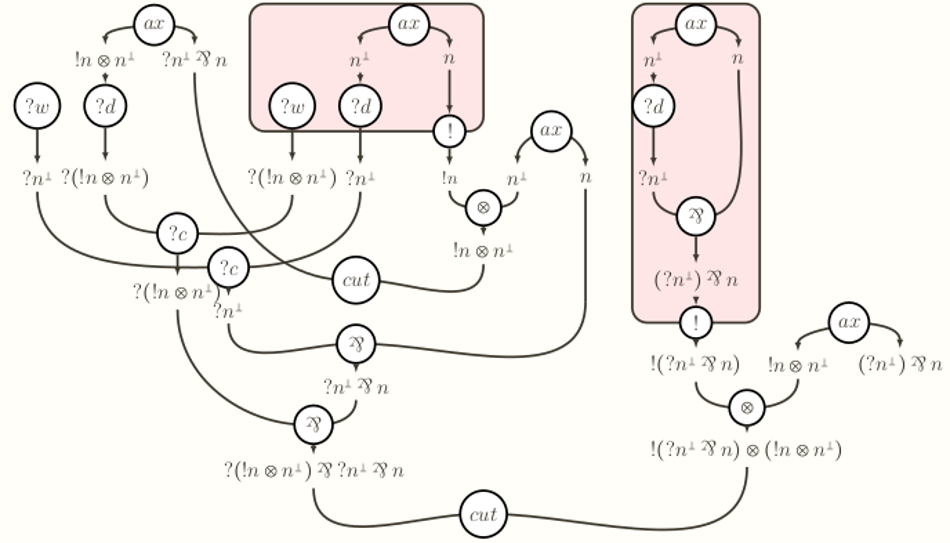}
    \caption{An example proof net.}
    \label{fig:PNleft}
  \end{subfigure}%
  \hfill
  \begin{minipage}[c]{0.495\linewidth}
    \begin{subfigure}{\linewidth}
      \centering
      \includegraphics[width=\linewidth,height=0.3\textheight,keepaspectratio]{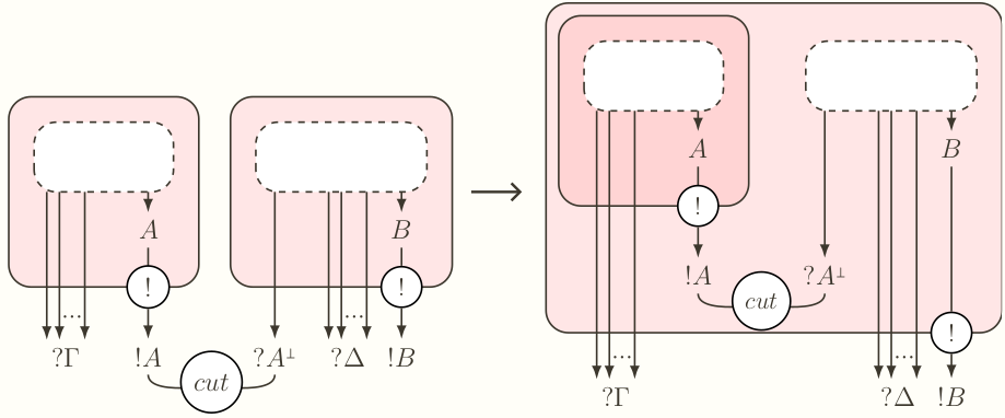}
      \caption{Cut elimination rule for nesting.}
      \label{fig:PNupper-right}
    \end{subfigure}

    \medskip
    \begin{subfigure}{\linewidth}
      \centering
      \includegraphics[width=0.6\linewidth,height=0.3\textheight,keepaspectratio]{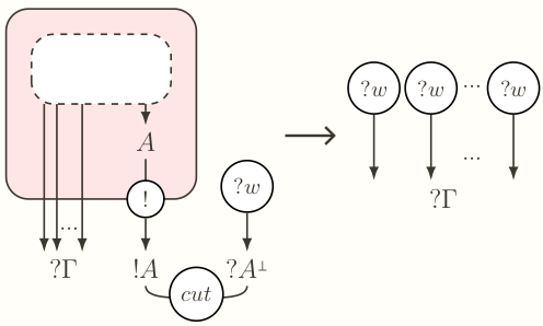}
      \caption{Cut elimination rule for weakening.}
      \label{fig:PNlower-right}
    \end{subfigure}
  \end{minipage}
  \caption{Proof net and some cut elimination rules.}
  \label{fig:proof-net}
\end{figure}
\end{example}

\subsection{ZX-calculus}\label{sec:ZX}

% Systematic discovery of optimization paths in quantum circuit
% simplification remains a challenge. 

\begin{figure}[t]
  \centering
  \begin{subfigure}[t]{0.49\linewidth}
    \centering
    \includegraphics[width=\linewidth]{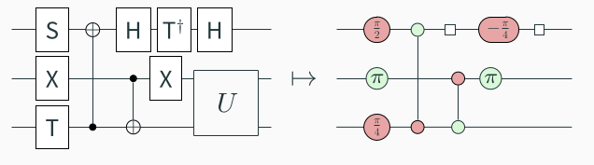}
    \caption{A quantum circuit and the corresponding ZX-diagram.}
    \label{fig:ZX-diagram}
  \end{subfigure}%
  \hfill
  \begin{subfigure}[t]{0.49\linewidth}
    \centering
    \raisebox{6pt}{\includegraphics[width=\linewidth]{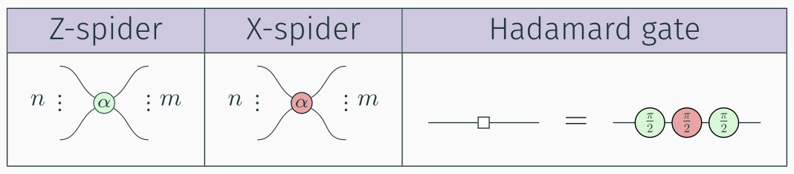}}
    \caption{Z- and X-spiders and Hadamard gates.}
    \label{fig:ZX-spiders}
  \end{subfigure}\par
  \medskip\smallskip
  \begin{subfigure}{0.8\linewidth}
    \centering
    \includegraphics[width=\linewidth]{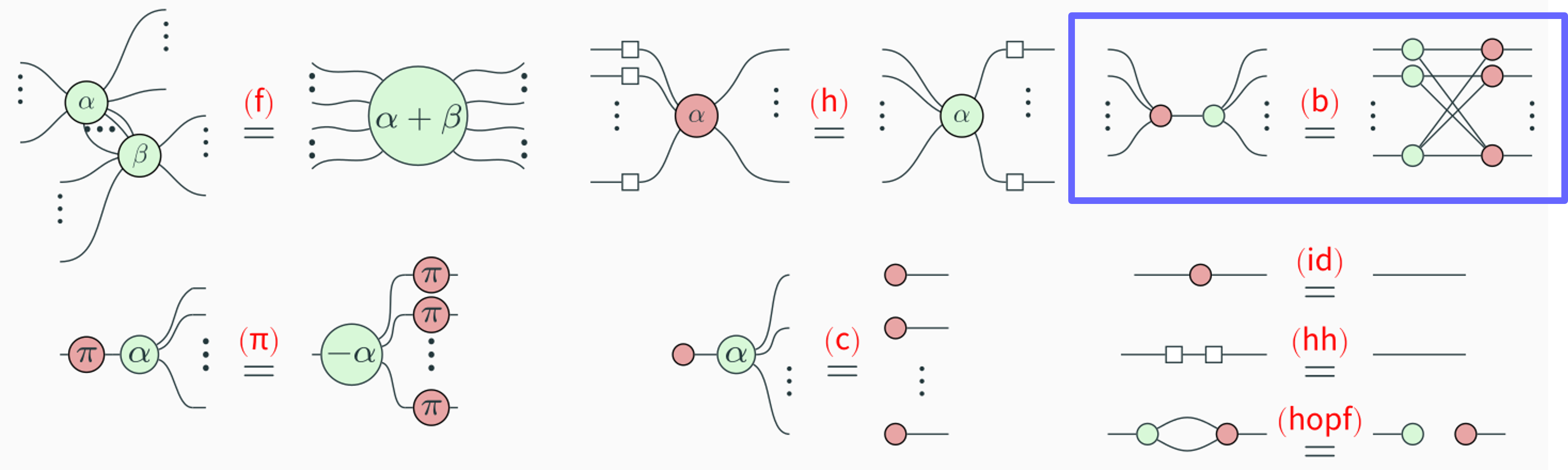}
    \caption{ZX-calculus equational rules, of which the upper right
      (in the blue box) is called the \textit{bialgebra rule}.}
    \label{fig:ZX-rules}
  \end{subfigure}
  \vspace*{-3pt}
  \caption{ZX-calculus and its equational rules.}
  \label{fig:ZX}
\end{figure}

As mentioned earlier, the ZX-calculus, a computational model for quantum
circuit transformation, is attracting attention for its highly
abstract graph-based approach \cite{ZX}.
\Cref{fig:ZX} (a) shows how a standard quantum circuit diagram is
translated to a ZX-diagram consisting of Z-spiders, X-spiders, and 
Hadamard gates that can be defined using the Z- and X-spiders as in
\cref{fig:ZX} (b).
\Cref{fig:ZX} (c) shows equational rules for transforming
ZX-diagrams for quantum circuit simplification.

Whereas existing tools such
as PyZX and Quantomatic offer domain-specific support for quantum
circuit optimization, visualization, and theorem-proving, 
we have been pursuing a complementary approach using LMNtal
% , a general-purpose hierarchical
% graph rewriting language, 
to establish a diagrammatic transformation
and verification platform with model checking. Our methodology offers
three advantages: (i) manipulation of ZX-diagrams through native graph
transformation rules, enabling direct implementation of basic ZX-rules;
(ii) quantified pattern matching with QLMNtal extensions, which greatly
simplifies rule specification; and (iii) interactive visualization and
validation of optimization paths through state-space
exploration. 

To illustrate the expressive power of QLMNtal, let us consider one key
example.

\begin{example}\label{ex:ZX}
Five of the eight ZX-rules in \cref{fig:ZX} (c) allow an arbitrary
number of wires, but the \textit{bialgebra rule} (in the blue box)
differs from the others in that, given an LHS subgraph with $n$ (left) and
$m$ (right) free wires, the RHS connects them using $n\times m$
internal wires.

QLMNtal allows us to express the rewriting from the LHS to the RHS
by nesting two quantifiers on the RHS of the rule as follows, where
\texttt{<*>} stands for the ``zero or more'' universal quantifier.
%
% \begin{alltt}
%   \{M<*>+L1,+L2,e^i(0),c(1)\}, \{+L2,N<*>+L3,e^i(0),c(-1)\} :-
%     M<*>\{+L1,N<*>+L2,e^i(0),c(-1)\}, N<*>\{M<*>+L2,+L3,e^i(0),c(1)\}.
% \end{alltt}
\begin{alltt}
  \{N<*>+L1,+L2,e^i(0),c(-1)\}, \{+L2,M<*>+L3,e^i(0),c(1)\} :-
    N<*>\{+L1,M<*>+L2,e^i(0),c(1)\}, M<*>\{N<*>+L2,+L3,e^i(0),c(-1)\}.
\end{alltt}
Here, the molecules \texttt{c(1)} and \texttt{c(-1)} stand for green and red
spiders, respectively, and the argument of \texttt{e\caret i} stands
for the phase of the spider.
\end{example}

Through case studies, we demonstrated how our framework
helps understand optimization paths and design new algorithms and
strategies \cite{PADL2026}.  
This suggests that the declarative language LMNtal and its
toolchain could serve as a new platform to investigate quantum circuit
transformation from a different perspective.

\subsection{Other Models}\label{sec:othermodels}

We briefly mention two other notable computational models that were
encoded in LMNtal:

\begin{enumerate}
\item \textit{Mobile ambients} \cite{Ambients}, a process calculus that handles
  the creation, migration (\textit{in} and \textit{out}), opening
  (\textit{open}), and replication ($!$) of membrane-like structures
  called \textit{ambients} that are referred to by \textit{names}.

  The technical crux is the distributed management of names in the
  presence of locality and mobility of ambient structures.  We cannot
  use atom names of LMNtal to encode freshly created ambient names.
  We have designed and implemented a self-adjusting
  management technique of names represented as a network of membranes
  expressing name reference structures, where the name management and
  mobility operations are performed concurrently \cite{LIX,PADL2025}.

\item \textit{Bigraphs and Bigraphical Reactive Systems} \cite{BRS}
  were proposed as a meta-calculus for representing diverse
  computational models in a unified setting.  A bigraph consists of
  two graphs: (i) a \textit{place graph} representing hierarchical
  (tree or nest) structure of nodes and locality, and (ii) a \textit{link
  graph} representing connection structure of nodes using (hyper)edges.

  We encoded bigraph structures in two ways, one using membranes
  for hierarchy and hyperlinks for connectivity, the other using
  hyperlinks for both hierarchy and connectivity \cite{MeguroJSSST}.
  Of these, the latter provides more flexible encoding because a
  rewrite rule can access any nodes regardless of where they are located
  (while nodes represented as membranes and placed inside another
  membrane cannot be accessed without mentioning the outer membrane).

% hlground
\end{enumerate}

\section{Conclusion}\label{sec:conclusion}

This paper has surveyed LMNtal, a language for modeling and
programming based on hierarchical port hypergraph rewriting, developed
over two decades in pursuit of a unifying structure for declarative
languages.  We have covered its core calculus (syntax, structural
congruence, and the reduction relation), language constructs for
high-level graph operations, the toolchain featuring state-space
construction and model checking, and extensions including HyperLMNtal
and QLMNtal. We have also shown how diverse computational models, from
the strong $\lambda$-calculus to Petri nets, MELL proof nets and the
ZX-calculus, can be encoded concisely and executed, visualized, and
analyzed on the LMNtal toolchain.  Furthermore, we have demonstrated that
the graph-based modeling contributes both to concise description 
on the part of programmers and to reduced state space on the part of 
the implementation, which exploits inherent symmetry in state-space
construction and exploration.

We conclude by outlining the directions we are going to pursue next
toward a unifying language and implementation.

\paragraph{Theoretical foundations}
The semantics of LMNtal, defined by structural congruence
(\cref{sec:SC}) and the reduction relation (\cref{sec:RR}), has provided a
stable basis for research and development.  Still, two refinements are
desirable.  The first is a notion of program equivalence, which gives a
theoretical basis for program optimization and program transformation.  It
requires a suitable notion of \textit{observation} for graph rewriting.
The second is a notion of abstraction that relates graphs that carry
additional embedded information, such as control tokens, to the
original graphs.
On static typing, we want to make difference types (\cref{sec:typing}) more
expressive, particularly with indexed types derived from formal
grammars. We also want to formulate types for the infinite graphs that
arise from non-terminating concurrent programs.
Finally, a cost model for graph rewriting is needed for evaluating
algorithms and optimizing implementations. It has so far been hindered
by its dependence on implementation (e.g., how multisets of atoms are
represented) and by the search for redexes that may involve backtracking.

\paragraph{Control by tokens}
Graphs can represent data and control in a uniform setting, including
function calls, message passing and embedded control tokens.
Control tokens are the most general of these and have already been
used, e.g., to express evaluation strategies of the $\lambda$-calculus
(\cref{sec:lambda}). We aim to establish a general paradigm in which
tokens move around a graph, rewriting it and collecting information as
they go. We will start from function calls and loops, then proceed to the
computations expressed by algebraic effects, and then to multiple
interacting tokens for multithreading.
% A further goal is to turn
% state-space construction into token-controlled programs.

\paragraph{Extracting control from pattern matching}
Finding redexes in graphs is much harder than matching tree patterns.
We plan to recast the existing matching algorithms in terms of simpler
matching primitives and then derive token-controlled matching programs
from them. The three kinds of patterns we plan to address are (i)
patterns with quantifiers (\cref{sec:quantification}), (ii) patterns
specified by user-defined graph types given as context-free graph grammars
(\cref{sec:pattern}), and (iii) disconnected patterns, where the
search strategy is crucial.

\paragraph{Implementation by stepwise transformation}
The above lines of work will enable us to transform graph rewriting
with complex pattern matching and non-determinism into graph rewriting
with simpler matching and control tokens. 
If the transformation can be decomposed into steps of simple
transformations, general graph rewriting programs can be brought
step by step into a core fragment of the language.
% stereotyped forms. 
%
Following the transformation-based compilation of functional
languages, we aim to identify normal forms of graph rewriting
programs. We then aim to derive programs that perform well beyond a
proof-of-concept level.  Finally, the derived programs should 
integrate smoothly into the model checking framework, which has already
proved to be an essential component of the toolchain.

% , using the output of the LMNtal-to-C translator
% L2C~\cite{L2C} as an initial guide. 
%
% Our overall goal is a systematic methodology to derive 
% implementations that perform well beyond proof-of-concept level. 
%
% The guiding idea is to embed the execution control of
% high-level modeling languages within the graph framework itself.

\section*{Acknowledgments}
The author is deeply indebted to the many students, from undergraduates to
PhD candidates, who joined his laboratory over the two decades,
contributed many great
ideas both in theory and practice, developed and maintained the
implementation, and authored publications.
They are too many to name here, but their names can
be found in the references.  This work was partially supported by
JSPS KAKENHI Grant Number 26K14785 and a number of earlier grants.

\iffalse
Future work:

Firstly,
1. establish tighter connection with related formalisms and languages

   translation to/from other languages

   most notably to imperative languages

Secondly,
2. types and applications

Static typing for graph rewriting languages seems to be a rather
unexplored area both in theory and practice, and many challenges remain.
%
One reason in our project was that a view of LMNtal as a modeling 
(as opposed to programming) language emerged as soon as we implemented
a model checker, where the flexibility of modeling of the language is
quite important and efficient management of state space is more
important than static analysis.
%
Nevertheless, types also help understanding and analyzing programs 

Many challenges

challenges remain:
-- more expressive grammars for rule type checking

-- control e.g., effects and concurrent operations
   expressed by hypertokens (extensions of token passing)

-- L2C and parallel L2C

3. reversible computing (cf. reversible rules)
\fi

% \appendix


%% References


\bibliographystyle{elsarticle-num-names-sorted}
\bibliography{ref}

\begin{thebibliography}{88}
\expandafter\ifx\csname natexlab\endcsname\relax\def\natexlab#1{#1}\fi
\providecommand{\url}[1]{\texttt{#1}}
\providecommand{\href}[2]{#2}
\providecommand{\path}[1]{#1}
\providecommand{\DOIprefix}{doi:}
\providecommand{\ArXivprefix}{arXiv:}
\providecommand{\URLprefix}{URL: }
\providecommand{\Pubmedprefix}{pmid:}
\providecommand{\doi}[1]{\href{http://dx.doi.org/#1}{\path{#1}}}
\providecommand{\Pubmed}[1]{\href{pmid:#1}{\path{#1}}}
\providecommand{\bibinfo}[2]{#2}
\ifx\xfnm\relax \def\xfnm[#1]{\unskip,\space#1}\fi
%Type = Inproceedings
\bibitem[{Abramsky(2005)}]{Abramsky05CALCO}
\bibinfo{author}{S.~Abramsky},
\newblock \bibinfo{title}{Abstract scalars, loops, and free traced and strongly
  compact closed categories},
\newblock in: \bibinfo{booktitle}{International Conference on Algebra and
  Coalgebra in Computer Science ({CALCO} 2005)}, volume \bibinfo{volume}{3629}
  of \textit{\bibinfo{series}{Lecture Notes in Computer Science}},
  \bibinfo{publisher}{Springer}, \bibinfo{address}{Berlin, Heidelberg},
  \bibinfo{year}{2005}, pp. \bibinfo{pages}{1--29}.
  \DOIprefix\doi{10.1007/11548133_1}.
%Type = Article
\bibitem[{Ayano et~al.(2010)Ayano, Hori, Iwasawa, Ogawa, and Ueda}]{AyanoJSSST}
\bibinfo{author}{T.~Ayano}, \bibinfo{author}{T.~Hori},
  \bibinfo{author}{H.~Iwasawa}, \bibinfo{author}{S.~Ogawa},
  \bibinfo{author}{K.~Ueda},
\newblock \bibinfo{title}{{LMNtal} model checking using an integrated
  development environment},
\newblock \bibinfo{journal}{Computer Software} \bibinfo{volume}{27}
  (\bibinfo{year}{2010}) \bibinfo{pages}{197--214}.
  \DOIprefix\doi{10.11309/jssst.27.4_197}, \bibinfo{note}{(in Japanese; English
  translation to appear in arXiv)}.
%Type = Article
\bibitem[{Backens(2015)}]{Backens_2015}
\bibinfo{author}{M.~Backens},
\newblock \bibinfo{title}{Making the stabilizer {ZX}-calculus complete for
  scalars},
\newblock \bibinfo{journal}{Electronic Proceedings in Theoretical Computer
  Science} \bibinfo{volume}{195} (\bibinfo{year}{2015})
  \bibinfo{pages}{17–32}. \DOIprefix\doi{10.4204/eptcs.195.2}.
%Type = Article
\bibitem[{Ban\^{a}tre and Le~M\'{e}tayer(1993)}]{Gamma}
\bibinfo{author}{J.-P. Ban\^{a}tre}, \bibinfo{author}{D.~Le~M\'{e}tayer},
\newblock \bibinfo{title}{Programming by multiset transformation},
\newblock \bibinfo{journal}{Commun. ACM} \bibinfo{volume}{36}
  (\bibinfo{year}{1993}) \bibinfo{pages}{98--111}.
  \DOIprefix\doi{10.1145/151233.151242}.
%Type = Article
\bibitem[{Berry and Boudol(1992)}]{CHAM}
\bibinfo{author}{G.~Berry}, \bibinfo{author}{G.~Boudol},
\newblock \bibinfo{title}{The chemical abstract machine},
\newblock \bibinfo{journal}{Theoretical Computer Science} \bibinfo{volume}{96}
  (\bibinfo{year}{1992}) \bibinfo{pages}{217--248}.
  \DOIprefix\doi{10.1016/0304-3975(92)90185-I}.
%Type = Inproceedings
\bibitem[{Cardelli(2005)}]{Brane}
\bibinfo{author}{L.~Cardelli},
\newblock \bibinfo{title}{Brane calculi: Interactions of biological membranes},
\newblock in: \bibinfo{booktitle}{Computational Methods in Systems Biology
  (CMSB 2004)}, volume \bibinfo{volume}{3082} of
  \textit{\bibinfo{series}{Lecture Notes in Computer Science}},
  \bibinfo{publisher}{Springer}, \bibinfo{address}{Berlin, Heidelberg},
  \bibinfo{year}{2005}, pp. \bibinfo{pages}{257--278}.
  \DOIprefix\doi{10.1007/978-3-540-25974-9_24}.
%Type = Article
\bibitem[{Cardelli and Gordon(2000)}]{Ambients}
\bibinfo{author}{L.~Cardelli}, \bibinfo{author}{A.~D. Gordon},
\newblock \bibinfo{title}{Mobile ambients},
\newblock \bibinfo{journal}{Theoretical Computer Science} \bibinfo{volume}{240}
  (\bibinfo{year}{2000}) \bibinfo{pages}{177--213}.
  \DOIprefix\doi{10.1016/S0304-3975(99)00231-5}.
%Type = Article
\bibitem[{Castagna et~al.(2005)Castagna, Vitek, and {Zappa Nardelli}}]{Seal}
\bibinfo{author}{G.~Castagna}, \bibinfo{author}{J.~Vitek},
  \bibinfo{author}{F.~{Zappa Nardelli}},
\newblock \bibinfo{title}{The {Seal} calculus},
\newblock \bibinfo{journal}{Information and Computation} \bibinfo{volume}{201}
  (\bibinfo{year}{2005}) \bibinfo{pages}{1--54}.
  \DOIprefix\doi{10.1016/j.ic.2004.11.005}.
%Type = Book
\bibitem[{Clavel et~al.(2007)Clavel, Dur{\'a}n, Eker, Lincoln,
  Mart{\'\i}-Oliet, Meseguer, and Talcott}]{Maude}
\bibinfo{author}{M.~Clavel}, \bibinfo{author}{F.~Dur{\'a}n},
  \bibinfo{author}{S.~Eker}, \bibinfo{author}{P.~Lincoln},
  \bibinfo{author}{N.~Mart{\'\i}-Oliet}, \bibinfo{author}{J.~Meseguer},
  \bibinfo{author}{C.~L. Talcott}, \bibinfo{title}{All About {Maude} -- A
  High-Performance Logical Framework: How to Specify, Program and Verify
  Systems in Rewriting Logic}, volume \bibinfo{volume}{4350} of
  \textit{\bibinfo{series}{Lecture Notes in Computer Science}},
  \bibinfo{publisher}{Springer}, \bibinfo{address}{Berlin, Heidelberg},
  \bibinfo{year}{2007}. \DOIprefix\doi{10.1007/978-3-540-71999-1}.
%Type = Book
\bibitem[{Coecke and Kissinger(2017)}]{ZX}
\bibinfo{author}{B.~Coecke}, \bibinfo{author}{A.~Kissinger},
  \bibinfo{title}{Picturing Quantum Processes: A First Course in Quantum Theory
  and Diagrammatic Reasoning}, \bibinfo{publisher}{Cambridge University Press},
  \bibinfo{year}{2017}.
%Type = Inproceedings
\bibitem[{Corradini et~al.(2006)Corradini, Heindel, Hermann, and
  König}]{corradini_sesqui-pushout_2006}
\bibinfo{author}{A.~Corradini}, \bibinfo{author}{T.~Heindel},
  \bibinfo{author}{F.~Hermann}, \bibinfo{author}{B.~König},
\newblock \bibinfo{title}{Sesqui-{Pushout} {Rewriting}},
\newblock in: \bibinfo{booktitle}{International Conference on Graph
  Transformation ({ICGT} 2006)}, volume \bibinfo{volume}{4178} of
  \textit{\bibinfo{series}{Lecture Notes in Computer Science}},
  \bibinfo{publisher}{Springer}, \bibinfo{address}{Berlin, Heidelberg},
  \bibinfo{year}{2006}, pp. \bibinfo{pages}{30--45}.
  \DOIprefix\doi{10.1007/11841883_4}.
%Type = Article
\bibitem[{Danos and Laneve(2004)}]{Kappa}
\bibinfo{author}{V.~Danos}, \bibinfo{author}{C.~Laneve},
\newblock \bibinfo{title}{Formal molecular biology},
\newblock \bibinfo{journal}{Theoretical Computer Science} \bibinfo{volume}{325}
  (\bibinfo{year}{2004}) \bibinfo{pages}{69--110}.
  \DOIprefix\doi{10.1016/j.tcs.2004.03.065}.
%Type = Incollection
\bibitem[{Desel and Reisig(1998)}]{PetriNet}
\bibinfo{author}{J.~Desel}, \bibinfo{author}{W.~Reisig},
\newblock \bibinfo{title}{Place/transition {Petri} nets},
\newblock in: \bibinfo{booktitle}{Lectures on Petri Nets I: Basic Models:
  Advances in Petri Nets}, volume \bibinfo{volume}{1491} of
  \textit{\bibinfo{series}{Lecture Notes in Computer Science}},
  \bibinfo{publisher}{Springer}, \bibinfo{address}{Berlin, Heidelberg},
  \bibinfo{year}{1998}, pp. \bibinfo{pages}{122--173}.
  \DOIprefix\doi{10.1007/3-540-65306-6_15}.
%Type = Article
\bibitem[{Drewes et~al.(2002)Drewes, Hoffmann, and Plump}]{DREWES2002249}
\bibinfo{author}{F.~Drewes}, \bibinfo{author}{B.~Hoffmann},
  \bibinfo{author}{D.~Plump},
\newblock \bibinfo{title}{Hierarchical graph transformation},
\newblock \bibinfo{journal}{Journal of Computer and System Sciences}
  \bibinfo{volume}{64} (\bibinfo{year}{2002}) \bibinfo{pages}{249--283}.
  \DOIprefix\doi{https://doi.org/10.1006/jcss.2001.1790}.
%Type = Inproceedings
\bibitem[{Ene et~al.(2018)Ene, Fern{\'a}ndez, and Pinaud}]{AHP-WPTE2017}
\bibinfo{author}{N.~C. Ene}, \bibinfo{author}{M.~Fern{\'a}ndez},
  \bibinfo{author}{B.~Pinaud},
\newblock \bibinfo{title}{Attributed hierarchical port graphs and
  applications},
\newblock in: \bibinfo{editor}{H.~Cirstea}, \bibinfo{editor}{D.~Sabel} (Eds.),
  \bibinfo{booktitle}{4th International Workshop on Rewriting Techniques for
  Program Transformations and Evaluation (WPTE 2017)}, volume
  \bibinfo{volume}{265} of \textit{\bibinfo{series}{Electronic Proceedings in
  Theoretical Computer Science}}, \bibinfo{publisher}{Open Publishing
  Association}, \bibinfo{year}{2018}, pp. \bibinfo{pages}{2--19}.
  \DOIprefix\doi{10.4204/EPTCS.265.2}.
%Type = Inproceedings
\bibitem[{Fern{\'a}ndez and Mackie(2024)}]{10.1145/3678232.3678238}
\bibinfo{author}{M.~Fern{\'a}ndez}, \bibinfo{author}{I.~Mackie},
\newblock \bibinfo{title}{Hierarchical higher-order port-graphs: A
  rewriting-based modelling language},
\newblock in: \bibinfo{booktitle}{26th International Symposium on Principles
  and Practice of Declarative Programming}, PPDP '24,
  \bibinfo{publisher}{Association for Computing Machinery},
  \bibinfo{address}{New York, NY, USA}, \bibinfo{year}{2024}, pp.
  \bibinfo{pages}{8:1--8:14}. \DOIprefix\doi{10.1145/3678232.3678238}.
%Type = Article
\bibitem[{Forgy(1982)}]{RETE}
\bibinfo{author}{C.~L. Forgy},
\newblock \bibinfo{title}{Rete: A fast algorithm for the many pattern/many
  object pattern match problem},
\newblock \bibinfo{journal}{Artificial Intelligence} \bibinfo{volume}{19}
  (\bibinfo{year}{1982}) \bibinfo{pages}{17--37}.
  \DOIprefix\doi{10.1016/0004-3702(82)90020-0}.
%Type = Inproceedings
\bibitem[{Fournet and Gonthier(1996)}]{Join}
\bibinfo{author}{C.~Fournet}, \bibinfo{author}{G.~Gonthier},
\newblock \bibinfo{title}{The reflexive {CHAM} and the join-calculus},
\newblock in: \bibinfo{booktitle}{23rd ACM SIGPLAN-SIGACT Symposium on
  Principles of Programming Languages (POPL '96)}, \bibinfo{publisher}{ACM},
  \bibinfo{year}{1996}, pp. \bibinfo{pages}{372--385}.
  \DOIprefix\doi{10.1145/237721.237805}.
%Type = Article
\bibitem[{Fradet and M{\'e}tayer(1998)}]{structuredgamma}
\bibinfo{author}{P.~Fradet}, \bibinfo{author}{D.~L. M{\'e}tayer},
\newblock \bibinfo{title}{Structured {Gamma}},
\newblock \bibinfo{journal}{Science of Computer Programming}
  \bibinfo{volume}{31} (\bibinfo{year}{1998}) \bibinfo{pages}{263--289}.
  \DOIprefix\doi{10.1016/S0167-6423(97)00023-3}.
%Type = Article
\bibitem[{Fr{\"u}hwirth(1998)}]{CHR}
\bibinfo{author}{T.~Fr{\"u}hwirth},
\newblock \bibinfo{title}{Theory and practice of constraint handling rules},
\newblock \bibinfo{journal}{J. Logic Program.} \bibinfo{volume}{37}
  (\bibinfo{year}{1998}) \bibinfo{pages}{95--138}.
  \DOIprefix\doi{10.1016/S0743-1066(98)10005-5}.
%Type = Inproceedings
\bibitem[{Gardner and Wischik(2000)}]{GardnerWischik00}
\bibinfo{author}{P.~Gardner}, \bibinfo{author}{L.~Wischik},
\newblock \bibinfo{title}{Explicit fusions},
\newblock in: \bibinfo{booktitle}{International Symposium on Mathematical
  Foundations of Computer Science ({MFCS} 2000)}, volume \bibinfo{volume}{1893}
  of \textit{\bibinfo{series}{Lecture Notes in Computer Science}},
  \bibinfo{publisher}{Springer}, \bibinfo{address}{Berlin, Heidelberg},
  \bibinfo{year}{2000}, pp. \bibinfo{pages}{373--382}.
%Type = Article
\bibitem[{Ghamarian et~al.(2012)Ghamarian, {de Mol}, Rensink, Zambon, and
  Zimakova}]{GROOVE}
\bibinfo{author}{A.~Ghamarian}, \bibinfo{author}{M.~{de Mol}},
  \bibinfo{author}{A.~Rensink}, \bibinfo{author}{E.~Zambon},
  \bibinfo{author}{M.~Zimakova},
\newblock \bibinfo{title}{Modelling and analysis using {GROOVE}},
\newblock \bibinfo{journal}{International journal on software tools for
  technology transfer} \bibinfo{volume}{14} (\bibinfo{year}{2012})
  \bibinfo{pages}{15--40}. \DOIprefix\doi{10.1007/s10009-011-0186-x}.
%Type = Article
\bibitem[{Girard(1987)}]{girard_linear_1987}
\bibinfo{author}{J.-Y. Girard},
\newblock \bibinfo{title}{Linear logic},
\newblock \bibinfo{journal}{Theoretical Computer Science} \bibinfo{volume}{50}
  (\bibinfo{year}{1987}) \bibinfo{pages}{1--101}.
  \DOIprefix\doi{10.1016/0304-3975(87)90045-4}.
%Type = Article
\bibitem[{Gocho et~al.(2011)Gocho, Hori, and Ueda}]{Gocho2011}
\bibinfo{author}{M.~Gocho}, \bibinfo{author}{T.~Hori},
  \bibinfo{author}{K.~Ueda},
\newblock \bibinfo{title}{Evolution of the {LMNtal} runtime to a parallel model
  checker},
\newblock \bibinfo{journal}{Computer Software} \bibinfo{volume}{28}
  (\bibinfo{year}{2011}) \bibinfo{pages}{4\_137--4\_157}.
  \DOIprefix\doi{10.11309/jssst.28.4_137}, \bibinfo{note}{(in Japanese; English
  translation to appear in arXiv)}.
%Type = Article
\bibitem[{Harel(1987)}]{Statecharts}
\bibinfo{author}{D.~Harel},
\newblock \bibinfo{title}{Statecharts: A visual formalism for complex systems},
\newblock \bibinfo{journal}{Science of Computer Programming}
  \bibinfo{volume}{8} (\bibinfo{year}{1987}) \bibinfo{pages}{231--274}.
  \DOIprefix\doi{10.1016/0167-6423(87)90035-9}.
%Type = Misc
\bibitem[{{ICOT} and {AITEC}(2005)}]{ICOTArchives}
\bibinfo{author}{{ICOT}}, \bibinfo{author}{{AITEC}},
  \bibinfo{title}{{AITEC/ICOT} archives: {FGCS} museum},
  \bibinfo{howpublished}{\url{https://www.uedalab.jp/AITEC_ICOT_ARCHIVES/ICOT/HomePage.html}},
  \bibinfo{year}{2005}. \bibinfo{note}{Archive of the Fifth Generation Computer
  Systems project, hosted at Ueda Laboratory, Waseda University. Accessed
  2026-11-24}.
%Type = Article
\bibitem[{Inui et~al.(2008)Inui, Kudo, Hara, Mizuno, Kato, and
  Ueda}]{InuiJSSST}
\bibinfo{author}{A.~Inui}, \bibinfo{author}{S.~Kudo},
  \bibinfo{author}{K.~Hara}, \bibinfo{author}{K.~Mizuno},
  \bibinfo{author}{N.~Kato}, \bibinfo{author}{K.~Ueda},
\newblock \bibinfo{title}{{LMNtal}: The unifying programming language based on
  hierarchical graph rewriting},
\newblock \bibinfo{journal}{Computer Software} \bibinfo{volume}{25}
  (\bibinfo{year}{2008}) \bibinfo{pages}{124--150}.
  \DOIprefix\doi{10.11309/jssst.25.1_124}, \bibinfo{note}{(in Japanese; English
  translation to appear in arXiv)}.
%Type = Inproceedings
\bibitem[{Ishikawa et~al.(2008)Ishikawa, Hori, Murayama, Okabe, and
  Ueda}]{ishikawa2008slim}
\bibinfo{author}{R.~Ishikawa}, \bibinfo{author}{T.~Hori},
  \bibinfo{author}{K.~Murayama}, \bibinfo{author}{R.~Okabe},
  \bibinfo{author}{K.~Ueda},
\newblock \bibinfo{title}{Design and implementation of {SLIM}: a lightweight
  runtime of {LMNtal}},
\newblock in: \bibinfo{booktitle}{70th National Convention of IPSJ},
  \bibinfo{year}{2008}, pp. \bibinfo{pages}{5\--153--5\--154}. \URLprefix
  \url{https://ipsj.ixsq.nii.ac.jp/record/138172/files/KJ00005005154.pdf},
  \bibinfo{note}{(in Japanese)}.
%Type = Incollection
\bibitem[{K{\"o}nig et~al.(2018)K{\"o}nig, Nolte, Padberg, and
  Rensink}]{KoenigNPR18}
\bibinfo{author}{B.~K{\"o}nig}, \bibinfo{author}{D.~Nolte},
  \bibinfo{author}{J.~Padberg}, \bibinfo{author}{A.~Rensink},
\newblock \bibinfo{title}{A tutorial on graph transformation},
\newblock in: \bibinfo{booktitle}{Graph Transformation, Specifications, and
  Nets: In Memory of Hartmut Ehrig}, volume \bibinfo{volume}{10800} of
  \textit{\bibinfo{series}{Lecture Notes in Computer Science}},
  \bibinfo{publisher}{Springer}, \bibinfo{address}{Cham}, \bibinfo{year}{2018},
  pp. \bibinfo{pages}{83--104}. \DOIprefix\doi{10.1007/978-3-319-75396-6_5}.
%Type = Article
\bibitem[{Kudo et~al.(2005)Kudo, Kato, and Ueda}]{LMNtal-Kudo}
\bibinfo{author}{S.~Kudo}, \bibinfo{author}{N.~Kato},
  \bibinfo{author}{K.~Ueda},
\newblock \bibinfo{title}{{Design and Implementation of Operation Constructs of
  Graph Structures in the LMNtal System}},
\newblock \bibinfo{journal}{Information Technology Letters} \bibinfo{volume}{4}
  (\bibinfo{year}{2005}) \bibinfo{pages}{9--12}. \URLprefix
  \url{https://ipsj.ixsq.nii.ac.jp/records/147849}.
%Type = Inproceedings
\bibitem[{Laarman et~al.(2011)Laarman, {van de Pol}, and Weber}]{LaarmanPW11}
\bibinfo{author}{A.~Laarman}, \bibinfo{author}{J.~{van de Pol}},
  \bibinfo{author}{M.~Weber},
\newblock \bibinfo{title}{Parallel recursive state compression for free},
\newblock in: \bibinfo{booktitle}{International {SPIN} Workshop on Model
  Checking Software ({SPIN} 2011)}, volume \bibinfo{volume}{6823} of
  \textit{\bibinfo{series}{Lecture Notes in Computer Science}},
  \bibinfo{publisher}{Springer}, \bibinfo{address}{Berlin, Heidelberg},
  \bibinfo{year}{2011}, pp. \bibinfo{pages}{38--56}.
  \DOIprefix\doi{10.1007/978-3-642-22306-8_4}.
%Type = Inproceedings
\bibitem[{Lafont(1989)}]{IN}
\bibinfo{author}{Y.~Lafont},
\newblock \bibinfo{title}{Interaction nets},
\newblock in: \bibinfo{booktitle}{17th ACM SIGPLAN-SIGACT Symposium on
  Principles of Programming Languages}, POPL '90,
  \bibinfo{publisher}{Association for Computing Machinery},
  \bibinfo{address}{New York, NY, USA}, \bibinfo{year}{1989}, pp.
  \bibinfo{pages}{95--108}. \DOIprefix\doi{10.1145/96709.96718}.
%Type = Inproceedings
\bibitem[{Meguro et~al.(2012)Meguro, Yaguchi, and Ueda}]{MeguroJSSST}
\bibinfo{author}{M.~Meguro}, \bibinfo{author}{N.~Yaguchi},
  \bibinfo{author}{K.~Ueda},
\newblock \bibinfo{title}{Model checker for multiple models of computation},
\newblock in: \bibinfo{booktitle}{29th Annual Conference of Japan Society for
  Software Science and Technology (JSSST)}, \bibinfo{year}{2012}. \URLprefix
  \url{https://www.uedalab.jp/pub/jssst2012_meguro.pdf}, \bibinfo{note}{13
  pages}.
%Type = Incollection
\bibitem[{Miller(2004)}]{LinearLogicLang}
\bibinfo{author}{D.~Miller},
\newblock \bibinfo{title}{An overview of linear logic programming},
\newblock in: \bibinfo{editor}{T.~Ehrhard}, \bibinfo{editor}{J.-Y. Girard},
  \bibinfo{editor}{P.~Ruet}, \bibinfo{editor}{P.~Scott} (Eds.),
  \bibinfo{booktitle}{Linear Logic in Computer Science}, volume
  \bibinfo{volume}{316} of \textit{\bibinfo{series}{London Mathematical Society
  Lecture Note Series}}, \bibinfo{publisher}{Cambridge University Press},
  \bibinfo{year}{2004}, pp. \bibinfo{pages}{119--150}.
  \DOIprefix\doi{10.1017/CBO9780511550850.013}.
%Type = Inproceedings
\bibitem[{Milner(2001)}]{BRS}
\bibinfo{author}{R.~Milner},
\newblock \bibinfo{title}{Bigraphical {Reactive} {Systems}},
\newblock in: \bibinfo{booktitle}{International Conference on Concurrency
  Theory ({CONCUR} 2001)}, volume \bibinfo{volume}{2154} of
  \textit{\bibinfo{series}{Lecture Notes in Computer Science}},
  \bibinfo{publisher}{Springer}, \bibinfo{address}{Berlin, Heidelberg},
  \bibinfo{year}{2001}, pp. \bibinfo{pages}{16--35}.
  \DOIprefix\doi{10.1007/3-540-44685-0_2}.
%Type = Inproceedings
\bibitem[{Mishina and Ueda(2024)}]{LOPSTR2024}
\bibinfo{author}{H.~Mishina}, \bibinfo{author}{K.~Ueda},
\newblock \bibinfo{title}{Introducing {Quantification} into a {Hierarchical}
  {Graph} {Rewriting} {Language}},
\newblock in: \bibinfo{booktitle}{International Symposium on Logic-Based
  Program Synthesis and Transformation ({LOPSTR} 2024)}, volume
  \bibinfo{volume}{14919} of \textit{\bibinfo{series}{Lecture Notes in Computer
  Science}}, \bibinfo{publisher}{Springer}, \bibinfo{address}{Cham},
  \bibinfo{year}{2024}, pp. \bibinfo{pages}{220--239}.
  \DOIprefix\doi{10.1007/978-3-031-71294-4_13}, \bibinfo{note}{extended version
  available at https://doi.org/10.48550/arXiv.2409.11015}.
%Type = Article
\bibitem[{Miyahara and Ueda(2016)}]{MiyaharaJSSST}
\bibinfo{author}{K.~Miyahara}, \bibinfo{author}{K.~Ueda},
\newblock \bibinfo{title}{Optimized canonical labeling algorithm for graph
  rewriting systems},
\newblock \bibinfo{journal}{Computer Software} \bibinfo{volume}{33}
  (\bibinfo{year}{2016}) \bibinfo{pages}{126--149}.
  \DOIprefix\doi{10.11309/jssst.33.1_126}, \bibinfo{note}{(in Japanese)}.
%Type = Article
\bibitem[{Murayama et~al.(2008)Murayama, Kudo, Sakurai, Mizuno, Kato, and
  Ueda}]{MurayamaJSSST}
\bibinfo{author}{K.~Murayama}, \bibinfo{author}{S.~Kudo},
  \bibinfo{author}{K.~Sakurai}, \bibinfo{author}{K.~Mizuno},
  \bibinfo{author}{N.~Kato}, \bibinfo{author}{K.~Ueda},
\newblock \bibinfo{title}{Implementation of the hierarchical graph rewriting
  language {LMNtal}},
\newblock \bibinfo{journal}{Computer Software} \bibinfo{volume}{25}
  (\bibinfo{year}{2008}) \bibinfo{pages}{47--77}.
  \DOIprefix\doi{10.11309/jssst.25.2_47}, \bibinfo{note}{(in Japanese; English
  translation to appear in arXiv)}.
%Type = Inproceedings
\bibitem[{Nara and Ueda(2014)}]{Nara2014}
\bibinfo{author}{K.~Nara}, \bibinfo{author}{K.~Ueda},
\newblock \bibinfo{title}{A graph rewriting system and its implementation with
  matching via pattern definitions},
\newblock in: \bibinfo{booktitle}{31st Conference of Japan Society for Software
  Science and Technology (JSSST)}, \bibinfo{year}{2014}. \URLprefix
  \url{https://jssst.or.jp/files/user/taikai/2014/PPL/PPL3-3.pdf},
  \bibinfo{note}{11 pages}.
%Type = Inproceedings
\bibitem[{Overbeek et~al.(2021)Overbeek, Endrullis, and
  Rosset}]{overbeek_graph_2021}
\bibinfo{author}{R.~Overbeek}, \bibinfo{author}{J.~Endrullis},
  \bibinfo{author}{A.~Rosset},
\newblock \bibinfo{title}{Graph {Rewriting} and {Relabeling} with {PBPO+}},
\newblock in: \bibinfo{booktitle}{International Conference on Graph
  Transformation ({ICGT} 2021)}, volume \bibinfo{volume}{12741} of
  \textit{\bibinfo{series}{Lecture Notes in Computer Science}},
  \bibinfo{publisher}{Springer}, \bibinfo{address}{Cham}, \bibinfo{year}{2021},
  pp. \bibinfo{pages}{60--80}. \DOIprefix\doi{10.1007/978-3-030-78946-6_4}.
%Type = Inproceedings
\bibitem[{Parrow and Victor(1998)}]{ParrowVictor98}
\bibinfo{author}{J.~Parrow}, \bibinfo{author}{B.~Victor},
\newblock \bibinfo{title}{The fusion calculus: Expressiveness and symmetry in
  mobile processes},
\newblock in: \bibinfo{booktitle}{13th Annual {IEEE} Symposium on Logic in
  Computer Science ({LICS} '98)}, \bibinfo{publisher}{IEEE Computer Society},
  \bibinfo{year}{1998}, pp. \bibinfo{pages}{176--185}.
%Type = Book
\bibitem[{Piedeleu and Zanasi(2025)}]{string-diagrams}
\bibinfo{author}{R.~Piedeleu}, \bibinfo{author}{F.~Zanasi}, \bibinfo{title}{An
  Introduction to String Diagrams for Computer Scientists}, Elements in Applied
  Category Theory, \bibinfo{publisher}{Cambridge University Press},
  \bibinfo{year}{2025}. \DOIprefix\doi{10.1017/9781009625715}.
  \href{http://arxiv.org/abs/2305.08768}{{\tt arXiv:2305.08768}}.
%Type = Article
\bibitem[{Pinaud et~al.(2012)Pinaud, Melançon, and Dubois}]{PORGY}
\bibinfo{author}{B.~Pinaud}, \bibinfo{author}{G.~Melançon},
  \bibinfo{author}{J.~Dubois},
\newblock \bibinfo{title}{{PORGY}: {A} {Visual} {Graph} {Rewriting}
  {Environment} for {Complex} {Systems}},
\newblock \bibinfo{journal}{Computer Graphics Forum} \bibinfo{volume}{31}
  (\bibinfo{year}{2012}) \bibinfo{pages}{1265--1274}.
  \DOIprefix\doi{10.1111/j.1467-8659.2012.03119.x}.
%Type = Article
\bibitem[{Plump(2012)}]{GP2}
\bibinfo{author}{D.~Plump},
\newblock \bibinfo{title}{The design of {GP} 2},
\newblock \bibinfo{journal}{Electronic Proceedings in Theoretical Computer
  Science} \bibinfo{volume}{82} (\bibinfo{year}{2012}) \bibinfo{pages}{1--16}.
  \DOIprefix\doi{10.4204/eptcs.82.1}.
%Type = Article
\bibitem[{Păun(2000)}]{PSystem}
\bibinfo{author}{G.~Păun},
\newblock \bibinfo{title}{Computing with {Membranes}},
\newblock \bibinfo{journal}{Journal of Computer and System Sciences}
  \bibinfo{volume}{61} (\bibinfo{year}{2000}) \bibinfo{pages}{108--143}.
  \DOIprefix\doi{10.1006/jcss.1999.1693}.
%Type = Article
\bibitem[{Rensink and Kuperus(2009)}]{Geraniums}
\bibinfo{author}{A.~Rensink}, \bibinfo{author}{J.-H. Kuperus},
\newblock \bibinfo{title}{Repotting the geraniums: On nested graph
  transformation rules},
\newblock \bibinfo{journal}{Electronic Communications of the EASST}
  \bibinfo{volume}{18} (\bibinfo{year}{2009}).
  \DOIprefix\doi{10.14279/tuj.eceasst.18.260.262}.
%Type = Book
\bibitem[{Rozenberg(1997)}]{GTHandbook}
\bibinfo{author}{G.~Rozenberg}, \bibinfo{title}{Handbook of Graph Grammars and
  Computing by Graph Transformation, Volume 1: Foundations},
  \bibinfo{publisher}{World Scientific}, \bibinfo{year}{1997}.
  \DOIprefix\doi{10.1142/3303}.
%Type = Masterthesis
\bibitem[{Sano(2021)}]{SanoBThesis}
\bibinfo{author}{J.~Sano}, \bibinfo{title}{Implementing {G-Machine} in
  {HyperLMNtal}}, \bibinfo{type}{Bachelor's thesis}, Waseda University,
  \bibinfo{year}{2021}. \DOIprefix\doi{10.48550/arXiv.2103.14698}.
%Type = Phdthesis
\bibitem[{Sano(2026)}]{SanoPhD}
\bibinfo{author}{J.~Sano}, \bibinfo{title}{Functional Programming with
  Hypergraph Transformation}, Ph.D. thesis, Waseda University,
  \bibinfo{address}{Tokyo, Japan}, \bibinfo{year}{2026}.
  \DOIprefix\doi{10.48550/arXiv.2611.31858}.
%Type = Inproceedings
\bibitem[{Sano and Ueda(2023)}]{lambdaGT}
\bibinfo{author}{J.~Sano}, \bibinfo{author}{K.~Ueda},
\newblock \bibinfo{title}{Implementing the $\lambda_{GT}$ language: A
  functional language with graphs as first-class data},
\newblock in: \bibinfo{booktitle}{International Conference on Graph
  Transformation ({ICGT} 2023)}, volume \bibinfo{volume}{13961} of
  \textit{\bibinfo{series}{Lecture Notes in Computer Science}},
  \bibinfo{publisher}{Springer}, \bibinfo{address}{Cham}, \bibinfo{year}{2023},
  pp. \bibinfo{pages}{263--277}. \DOIprefix\doi{10.1007/978-3-031-36709-0_14}.
%Type = Article
\bibitem[{Sano et~al.(2023)Sano, Yamamoto, and Ueda}]{JIP2023}
\bibinfo{author}{J.~Sano}, \bibinfo{author}{N.~Yamamoto},
  \bibinfo{author}{K.~Ueda},
\newblock \bibinfo{title}{Type checking data structures more complex than
  trees},
\newblock \bibinfo{journal}{Journal of Information Processing}
  \bibinfo{volume}{31} (\bibinfo{year}{2023}) \bibinfo{pages}{112--130}.
  \DOIprefix\doi{10.2197/ipsjjip.31.112}.
%Type = Article
\bibitem[{Sano et~al.(2026)Sano, Yamamoto, and Ueda}]{JIP2026}
\bibinfo{author}{J.~Sano}, \bibinfo{author}{N.~Yamamoto},
  \bibinfo{author}{K.~Ueda},
\newblock \bibinfo{title}{Introducing linear implication types to
  $\lambda_{GT}$ for computing with incomplete graphs},
\newblock \bibinfo{journal}{Journal of Information Processing}
  \bibinfo{volume}{34} (\bibinfo{year}{2026}) \bibinfo{pages}{469--492}.
  \DOIprefix\doi{10.2197/ipsjjip.34.469}.
%Type = Book
\bibitem[{Saraswat(1993)}]{Saraswat93}
\bibinfo{author}{V.~A. Saraswat}, \bibinfo{title}{Concurrent Constraint
  Programming}, ACM Doctoral Dissertation Awards, \bibinfo{publisher}{MIT
  Press}, \bibinfo{address}{Cambridge, MA}, \bibinfo{year}{1993}.
%Type = Inproceedings
\bibitem[{Schmitt and Stefani(2005)}]{Kell}
\bibinfo{author}{A.~Schmitt}, \bibinfo{author}{J.-B. Stefani},
\newblock \bibinfo{title}{The {Kell} calculus: A family of higher-order
  distributed process calculi},
\newblock in: \bibinfo{booktitle}{IST/FET International Workshop on Global
  Computing (GC 2004)}, volume \bibinfo{volume}{3267} of
  \textit{\bibinfo{series}{Lecture Notes in Computer Science}},
  \bibinfo{publisher}{Springer}, \bibinfo{address}{Berlin, Heidelberg},
  \bibinfo{year}{2005}, pp. \bibinfo{pages}{146--178}.
  \DOIprefix\doi{10.1007/978-3-540-31794-4_9}.
%Type = Inproceedings
\bibitem[{Shirai et~al.(2023)Shirai, Imagawa, Yamamoto, and Ueda}]{Shirai2023}
\bibinfo{author}{R.~Shirai}, \bibinfo{author}{R.~Imagawa},
  \bibinfo{author}{N.~Yamamoto}, \bibinfo{author}{K.~Ueda},
\newblock \bibinfo{title}{Optimization methods for iterative pattern matching
  based on recursive graph patterns},
\newblock in: \bibinfo{booktitle}{40th Conference of Japan Society for Software
  Science and Technology (JSSST)}, \bibinfo{year}{2023}. \URLprefix
  \url{https://jssst.or.jp/files/user/taikai/2023/papers/14-R-S.pdf},
  \bibinfo{note}{19 pages}.
%Type = Inproceedings
\bibitem[{Sinot(2005)}]{TokenPassing}
\bibinfo{author}{F.-R. Sinot},
\newblock \bibinfo{title}{Call-by-name and call-by-value as token-passing
  interaction nets},
\newblock in: \bibinfo{booktitle}{International Conference on Typed Lambda
  Calculi and Applications ({TLCA} 2005)}, volume \bibinfo{volume}{3461} of
  \textit{\bibinfo{series}{Lecture Notes in Computer Science}},
  \bibinfo{publisher}{Springer}, \bibinfo{address}{Berlin, Heidelberg},
  \bibinfo{year}{2005}, pp. \bibinfo{pages}{386--400}.
  \DOIprefix\doi{10.1007/11417170_28}.
%Type = Inproceedings
\bibitem[{Takyu and Ueda(2025)}]{PADL2025}
\bibinfo{author}{K.~Takyu}, \bibinfo{author}{K.~Ueda},
\newblock \bibinfo{title}{Enhancing a hierarchical graph rewriting language
  based on {MELL} {Cut} {Elimination}},
\newblock in: \bibinfo{booktitle}{International Symposium on Practical Aspects
  of Declarative Languages ({PADL} 2025)}, volume \bibinfo{volume}{15537} of
  \textit{\bibinfo{series}{Lecture Notes in Computer Science}},
  \bibinfo{publisher}{Springer}, \bibinfo{address}{Cham}, \bibinfo{year}{2025},
  pp. \bibinfo{pages}{196--214}. \DOIprefix\doi{10.1007/978-3-031-84924-4_13},
  \bibinfo{note}{extended version available at
  https://doi.org/10.48550/arXiv.2411.14802}.
%Type = Inproceedings
\bibitem[{Tei et~al.(2026)Tei, Mishina, Yamamoto, and Ueda}]{PADL2026}
\bibinfo{author}{K.~Tei}, \bibinfo{author}{H.~Mishina},
  \bibinfo{author}{N.~Yamamoto}, \bibinfo{author}{K.~Ueda},
\newblock \bibinfo{title}{Graph rewriting language as a platform for quantum
  diagrammatic calculi},
\newblock in: \bibinfo{booktitle}{International Symposium on Practical Aspects
  of Declarative Languages ({PADL} 2026)}, volume \bibinfo{volume}{16401} of
  \textit{\bibinfo{series}{Lecture Notes in Computer Science}},
  \bibinfo{publisher}{Springer}, \bibinfo{address}{Cham}, \bibinfo{year}{2026},
  pp. \bibinfo{pages}{57--76}. \DOIprefix\doi{10.1007/978-3-032-15981-6_4},
  \bibinfo{note}{extended version available at
  https://doi.org/10.48550/arXiv.2511.15581}.
%Type = Inproceedings
\bibitem[{Tomioka et~al.(2019)Tomioka, Tsunekawa, and Ueda}]{ICGT2019}
\bibinfo{author}{T.~Tomioka}, \bibinfo{author}{Y.~Tsunekawa},
  \bibinfo{author}{K.~Ueda},
\newblock \bibinfo{title}{Introducing symmetry to graph rewriting systems with
  process abstraction},
\newblock in: \bibinfo{booktitle}{International Conference on Graph
  Transformation ({ICGT} 2019)}, volume \bibinfo{volume}{11629} of
  \textit{\bibinfo{series}{Lecture Notes in Computer Science}},
  \bibinfo{publisher}{Springer}, \bibinfo{address}{Cham}, \bibinfo{year}{2019},
  pp. \bibinfo{pages}{3--20}. \DOIprefix\doi{10.1007/978-3-030-23611-3_1}.
%Type = Inproceedings
\bibitem[{Tomioka and Ueda(2017)}]{L2C}
\bibinfo{author}{T.~Tomioka}, \bibinfo{author}{K.~Ueda},
\newblock \bibinfo{title}{Automatic generation of {C} programs from graph
  rewriting language {LMNtal}},
\newblock in: \bibinfo{booktitle}{29th Annual Conference of Japan Society for
  Software Science and Technology (JSSST)}, \bibinfo{year}{2017}. \URLprefix
  \url{https://jssst.or.jp/files/user/taikai/2017/PPL/ppl3-3.pdf},
  \bibinfo{note}{13 pages}.
%Type = Article
\bibitem[{Traldi(2010)}]{Traldi10}
\bibinfo{author}{L.~Traldi},
\newblock \bibinfo{title}{A bracket polynomial for graphs, {II}: Links, {Euler}
  circuits and marked graphs},
\newblock \bibinfo{journal}{Journal of Knot Theory and Its Ramifications}
  \bibinfo{volume}{19} (\bibinfo{year}{2010}) \bibinfo{pages}{547--586}.
  \DOIprefix\doi{10.1142/S0218216510007978}.
  \href{http://arxiv.org/abs/0901.1451}{{\tt arXiv:0901.1451}}.
%Type = Article
\bibitem[{Tsunekawa et~al.(2018)Tsunekawa, Tomioka, and Ueda}]{JOT}
\bibinfo{author}{Y.~Tsunekawa}, \bibinfo{author}{T.~Tomioka},
  \bibinfo{author}{K.~Ueda},
\newblock \bibinfo{title}{Implementation of {LMNtal} model checkers: A
  metaprogramming approach},
\newblock \bibinfo{journal}{Journal of Object Technology} \bibinfo{volume}{17}
  (\bibinfo{year}{2018}). \DOIprefix\doi{10.5381/jot.2018.17.1.a1}.
%Type = Article
\bibitem[{Ueda(1993)}]{Ueda93CACM}
\bibinfo{author}{K.~Ueda},
\newblock \bibinfo{title}{The {Fifth Generation Project}: Personal
  perspectives},
\newblock \bibinfo{journal}{Communications of the {ACM}} \bibinfo{volume}{36}
  (\bibinfo{year}{1993}) \bibinfo{pages}{65--76}. \bibinfo{note}{Part of
  K.~Fuchi, R.~Kowalski, K.~Furukawa, K.~Ueda, K.~Kahn, T.~Chikayama and
  E.~Tick, ``Launching the New Era'', Commun. ACM 36(3):49--100}.
%Type = Incollection
\bibitem[{Ueda(1999)}]{Ueda99LP25}
\bibinfo{author}{K.~Ueda},
\newblock \bibinfo{title}{Concurrent logic/constraint programming: The next 10
  years},
\newblock in: \bibinfo{editor}{K.~R. Apt}, \bibinfo{editor}{V.~W. Marek},
  \bibinfo{editor}{M.~Truszczy{\'n}ski}, \bibinfo{editor}{D.~S. Warren} (Eds.),
  \bibinfo{booktitle}{The Logic Programming Paradigm: A 25-Year Perspective},
  \bibinfo{publisher}{Springer}, \bibinfo{address}{Berlin, Heidelberg},
  \bibinfo{year}{1999}, pp. \bibinfo{pages}{53--71}.
%Type = Inproceedings
\bibitem[{Ueda(2001)}]{Ueda01TACS}
\bibinfo{author}{K.~Ueda},
\newblock \bibinfo{title}{Resource-passing concurrent programming},
\newblock in: \bibinfo{booktitle}{International Symposium on Theoretical
  Aspects of Computer Software ({TACS} 2001)}, volume \bibinfo{volume}{2215} of
  \textit{\bibinfo{series}{Lecture Notes in Computer Science}},
  \bibinfo{publisher}{Springer}, \bibinfo{address}{Berlin, Heidelberg},
  \bibinfo{year}{2001}, pp. \bibinfo{pages}{95--126}.
  \DOIprefix\doi{10.1007/3-540-45500-0_5}.
%Type = Article
\bibitem[{Ueda(2006)}]{Ueda06ALPNL}
\bibinfo{author}{K.~Ueda},
\newblock \bibinfo{title}{Logic programming and concurrency: A personal
  perspective},
\newblock \bibinfo{journal}{The {ALP} Newsletter} \bibinfo{volume}{19}
  (\bibinfo{year}{2006}). \URLprefix
  \url{https://dtai.cs.kuleuven.be/projects/ALP/newsletter/may06/nav/articles/ueda/article.html}.
%Type = Article
\bibitem[{Ueda(2008{\natexlab{a}})}]{LIX}
\bibinfo{author}{K.~Ueda},
\newblock \bibinfo{title}{Encoding distributed process calculi into {LMNtal}},
\newblock \bibinfo{journal}{Electronic Notes in Theoretical Computer Science}
  \bibinfo{volume}{209} (\bibinfo{year}{2008}{\natexlab{a}})
  \bibinfo{pages}{187--200}. \DOIprefix\doi{10.1016/j.entcs.2008.04.012}.
%Type = Inproceedings
\bibitem[{Ueda(2008{\natexlab{b}})}]{RTA2008}
\bibinfo{author}{K.~Ueda},
\newblock \bibinfo{title}{Encoding the pure lambda calculus into hierarchical
  graph rewriting},
\newblock in: \bibinfo{booktitle}{International Conference on Rewriting
  Techniques and Applications ({RTA} 2008)}, volume \bibinfo{volume}{5117} of
  \textit{\bibinfo{series}{Lecture Notes in Computer Science}},
  \bibinfo{publisher}{Springer}, \bibinfo{address}{Berlin, Heidelberg},
  \bibinfo{year}{2008}{\natexlab{b}}, pp. \bibinfo{pages}{392--408}.
  \DOIprefix\doi{10.1007/978-3-540-70590-1_27}.
%Type = Article
\bibitem[{Ueda(2009)}]{LMNtal}
\bibinfo{author}{K.~Ueda},
\newblock \bibinfo{title}{{LMNtal} as a hierarchical logic programming
  language},
\newblock \bibinfo{journal}{Theoretical Computer Science} \bibinfo{volume}{410}
  (\bibinfo{year}{2009}) \bibinfo{pages}{4784--4800}.
  \DOIprefix\doi{10.1016/j.tcs.2009.07.043}.
%Type = Incollection
\bibitem[{Ueda(2014)}]{Ueda2014}
\bibinfo{author}{K.~Ueda},
\newblock \bibinfo{title}{Towards a substrate framework of computation},
\newblock in: \bibinfo{booktitle}{Concurrent Objects and Beyond}, volume
  \bibinfo{volume}{8665} of \textit{\bibinfo{series}{Lecture Notes in Computer
  Science}}, \bibinfo{publisher}{Springer}, \bibinfo{address}{Berlin,
  Heidelberg}, \bibinfo{year}{2014}, pp. \bibinfo{pages}{341--366}.
  \DOIprefix\doi{10.1007/978-3-662-44471-9_15}.
%Type = Article
\bibitem[{Ueda(2018)}]{FGCS-SCP}
\bibinfo{author}{K.~Ueda},
\newblock \bibinfo{title}{Logic/constraint programming and concurrency: The
  hard-won lessons of the {Fifth Generation Computer Project}},
\newblock \bibinfo{journal}{Science of Computer Programming}
  \bibinfo{volume}{164} (\bibinfo{year}{2018}) \bibinfo{pages}{3--17}.
  \DOIprefix\doi{10.1016/j.scico.2017.06.002}.
%Type = Misc
\bibitem[{Ueda(2024)}]{ICGT2024-tutorial}
\bibinfo{author}{K.~Ueda}, \bibinfo{title}{Gentle introduction to {LMNtal}:
  Language design and implementation}, \bibinfo{howpublished}{Tutorial
  presented at the 17th International Conference on Graph Transformation (ICGT
  2024), Enschede, the Netherlands}, \bibinfo{year}{2024}. \URLprefix
  \url{https://conf.researchr.org/details/icgt-2024/icgt-2024-research-papers/17/Gentle-Introduction-to-LMNtal-Language-Design-and-Implementation},
  \bibinfo{note}{slides available at the URL}.
%Type = Inproceedings
\bibitem[{Ueda(2026)}]{FLOPS2026-keynote}
\bibinfo{author}{K.~Ueda},
\newblock \bibinfo{title}{Hierarchical port hypergraphs: Two decades toward a
  unifying structure for declarative languages},
\newblock in: \bibinfo{booktitle}{International Symposium on Functional and
  Logic Programming ({FLOPS} 2026)}, volume \bibinfo{volume}{16533} of
  \textit{\bibinfo{series}{Lecture Notes in Computer Science}},
  \bibinfo{publisher}{Springer}, \bibinfo{address}{Singapore},
  \bibinfo{year}{2026}, pp. \bibinfo{pages}{xiii--xiv}.
  \DOIprefix\doi{10.1007/978-981-92-0184-6}, \bibinfo{note}{invited talk
  abstract (in front matter)}.
%Type = Inproceedings
\bibitem[{Ueda et~al.(2009)Ueda, Ayano, Hori, Iwasawa, and Ogawa}]{ICTAC}
\bibinfo{author}{K.~Ueda}, \bibinfo{author}{T.~Ayano},
  \bibinfo{author}{T.~Hori}, \bibinfo{author}{H.~Iwasawa},
  \bibinfo{author}{S.~Ogawa},
\newblock \bibinfo{title}{Hierarchical graph rewriting as a unifying tool for
  analyzing and understanding nondeterministic systems},
\newblock in: \bibinfo{booktitle}{International Colloquium on Theoretical
  Aspects of Computing ({ICTAC} 2009)}, volume \bibinfo{volume}{5684} of
  \textit{\bibinfo{series}{Lecture Notes in Computer Science}},
  \bibinfo{publisher}{Springer}, \bibinfo{address}{Berlin, Heidelberg},
  \bibinfo{year}{2009}, pp. \bibinfo{pages}{349--355}.
  \DOIprefix\doi{10.1007/978-3-642-03466-4_24}.
%Type = Article
\bibitem[{Ueda and Kato(2004)}]{LMNtal-orig}
\bibinfo{author}{K.~Ueda}, \bibinfo{author}{N.~Kato},
\newblock \bibinfo{title}{The language model {LMNtal}},
\newblock \bibinfo{journal}{Computer Software} \bibinfo{volume}{21}
  (\bibinfo{year}{2004}) \bibinfo{pages}{126--142}.
  \DOIprefix\doi{10.11309/jssst.21.126}.
%Type = Article
\bibitem[{Ueda and Ogawa(2012)}]{HyperLMNtal}
\bibinfo{author}{K.~Ueda}, \bibinfo{author}{S.~Ogawa},
\newblock \bibinfo{title}{{HyperLMNtal}: An extension of a hierarchical graph
  rewriting model},
\newblock \bibinfo{journal}{KI - K{\"u}nstliche Intelligenz}
  \bibinfo{volume}{26} (\bibinfo{year}{2012}) \bibinfo{pages}{27--36}.
  \DOIprefix\doi{10.1007/s13218-011-0162-3}.
%Type = Article
\bibitem[{Ueda et~al.(2026{\natexlab{b}})}]{portal}
\bibinfo{author}{K.~Ueda}, et~al.,
\newblock \bibinfo{title}{{LMNtal} portal site (including pointers to {GitHub}
  pages and publications)}  (\bibinfo{year}{2003--2026}{\natexlab{b}}).
  \URLprefix \url{https://uedalab.jp/lmntal/}.
%Type = Misc
\bibitem[{Ueda et~al.(2026{\natexlab{a}})}]{GitHub}
\bibinfo{author}{K.~Ueda}, et~al., \bibinfo{title}{{LMNtal}: a unifying
  language and model checking tools}, \bibinfo{year}{2014--2026}{\natexlab{a}}.
  \URLprefix \url{https://github.com/lmntal/}.
%Type = Masterthesis
\bibitem[{Walter(2021)}]{Walter21}
\bibinfo{author}{S.~Walter}, \bibinfo{title}{Capability Typing for
  {HyperLMNtal}}, \bibinfo{type}{Master's thesis}, Institute of Computer
  Science, Leipzig University, \bibinfo{address}{Leipzig, Germany},
  \bibinfo{year}{2021}. \bibinfo{note}{Supervised by Kazunori Ueda (Waseda
  University) and Andreas Maletti (Leipzig University)}.
%Type = Article
\bibitem[{Wolfram(2020)}]{Wolfram}
\bibinfo{author}{S.~Wolfram},
\newblock \bibinfo{title}{A class of models with the potential to represent
  fundamental physics},
\newblock \bibinfo{journal}{Complex Systems} \bibinfo{volume}{29}
  (\bibinfo{year}{2020}) \bibinfo{pages}{107--536}.
  \DOIprefix\doi{10.25088/ComplexSystems.29.2.107}.
%Type = Article
\bibitem[{Yamamoto and Ueda(2022)}]{Access}
\bibinfo{author}{N.~Yamamoto}, \bibinfo{author}{K.~Ueda},
\newblock \bibinfo{title}{Engineering grammar-based type checking for graph
  rewriting languages},
\newblock \bibinfo{journal}{IEEE Access} \bibinfo{volume}{10}
  (\bibinfo{year}{2022}) \bibinfo{pages}{114612--114628}.
  \DOIprefix\doi{10.1109/ACCESS.2022.3217913}.
%Type = Inproceedings
\bibitem[{Yamamoto and Ueda(2024)}]{PPDP2024}
\bibinfo{author}{N.~Yamamoto}, \bibinfo{author}{K.~Ueda},
\newblock \bibinfo{title}{Grammar-based pattern matching and type checking for
  difference data structures},
\newblock in: \bibinfo{booktitle}{26th International Symposium on Principles
  and Practice of Declarative Programming (PPDP '24)},
  \bibinfo{publisher}{Association for Computing Machinery},
  \bibinfo{address}{New York, NY}, \bibinfo{year}{2024}, pp.
  \bibinfo{pages}{13:1--13:13}. \DOIprefix\doi{10.1145/3678232.3678243}.
%Type = Misc
\bibitem[{Yamamoto and Ueda(2026)}]{yamamoto2026}
\bibinfo{author}{N.~Yamamoto}, \bibinfo{author}{K.~Ueda},
  \bibinfo{title}{Formalizing a syntax-directed graph rewriting language in
  rocq}, \bibinfo{year}{2026}. \URLprefix
  \url{https://arxiv.org/abs/2611.37927}.
  \href{http://arxiv.org/abs/2611.37927}{{\tt arXiv:2611.37927}}.
%Type = Misc
\bibitem[{Yamamoto and Ueda(2027)}]{RocqPL}
\bibinfo{author}{N.~Yamamoto}, \bibinfo{author}{K.~Ueda},
  \bibinfo{title}{Formalizing a syntax-directed graph rewriting language in
  {Rocq}}, \bibinfo{howpublished}{Presentation at the {RocqPL} 2027 Workshop,
  co-located with {POPL} 2027}, \bibinfo{year}{2027}. \bibinfo{note}{To be
  presented. \url{https://popl27.sigplan.org/home/rocqpl-2027}}.
%Type = Inproceedings
\bibitem[{Yasen and Ueda(2017)}]{AlimTTCS}
\bibinfo{author}{A.~Yasen}, \bibinfo{author}{K.~Ueda},
\newblock \bibinfo{title}{Unification of hypergraph $\lambda$-terms},
\newblock in: \bibinfo{booktitle}{International Conference on Topics in
  Theoretical Computer Science ({TTCS} 2017)}, volume \bibinfo{volume}{10608}
  of \textit{\bibinfo{series}{Lecture Notes in Computer Science}},
  \bibinfo{publisher}{Springer}, \bibinfo{address}{Cham}, \bibinfo{year}{2017},
  pp. \bibinfo{pages}{106--124}. \DOIprefix\doi{10.1007/978-3-319-68953-1_9}.
%Type = Article
\bibitem[{Yasen and Ueda(2018)}]{AlimIEICE}
\bibinfo{author}{A.~Yasen}, \bibinfo{author}{K.~Ueda},
\newblock \bibinfo{title}{Name binding is easy with hypergraphs},
\newblock \bibinfo{journal}{IEICE Transactions on Information and Systems}
  \bibinfo{volume}{E101-D} (\bibinfo{year}{2018}) \bibinfo{pages}{1126--1140}.
  \DOIprefix\doi{10.1587/transinf.2017EDP7257}.
%Type = Article
\bibitem[{Yasen and Ueda(2021)}]{Alim-Access}
\bibinfo{author}{A.~Yasen}, \bibinfo{author}{K.~Ueda},
\newblock \bibinfo{title}{Revisiting graph types in {HyperLMNtal}: A modeling
  language for hypergraph rewriting},
\newblock \bibinfo{journal}{IEEE Access} \bibinfo{volume}{9}
  (\bibinfo{year}{2021}) \bibinfo{pages}{133449--133460}.
  \DOIprefix\doi{10.1109/ACCESS.2021.3112903}.
%Type = Article
\bibitem[{Yasen and Ueda(2027)}]{AlimTPLP}
\bibinfo{author}{A.~Yasen}, \bibinfo{author}{K.~Ueda},
\newblock \bibinfo{title}{Unification of hypergraph $\lambda$-terms},
\newblock \bibinfo{journal}{Theory and Practice of Logic Programming}
  (\bibinfo{year}{2027}). \bibinfo{note}{Accepted for publication.}

\end{thebibliography}






% \end{thebibliography}

\end{document}